\documentclass[twocolumn]{aastex702}

\usepackage{subcaption}
\usepackage{amsmath}
\usepackage{amsbsy}

\newcommand{\teff}{\ensuremath{T_{\mathrm{eff}}}}
\newcommand{\ebv}{\ensuremath{E(B - V)}}

\shorttitle{Hierarchical Calibration \& Unresolved Binarity}
\shortauthors{An}

\begin{document}

\title{Hierarchical Calibration for Bayesian Inference of Stellar Metallicities and Unresolved Binarity across Heterogeneous Photometric Surveys}

\author[orcid=0000-0002-8072-7511]{Deokkeun An}
\affiliation{Department of Science Education, Ewha Womans University, 52 Ewhayeodae-gil, Seodaemun-gu, Seoul, 03760, Republic of Korea}
\affiliation{Korea Astronomy and Space Science Institute, 776 Daedeok-daero, Yuseong-gu, Daejeon, 34055, Republic of Korea}
\email[show]{deokkeun@ewha.ac.kr}

\begin{abstract}

Modern photometric surveys produce vast stellar data sets, but combining their metallicity estimates requires placing them on a common, internally consistent scale and accounting for unresolved companion light. We present a hierarchical empirical calibration framework for stellar models and use it in a Bayesian analysis of main-sequence stars that jointly infers metallicity and unresolved-binary mass ratio. We apply the framework to Gaia DR3 XP spectrophotometry and photometry from S-PLUS DR4 and LSST Early Data Preview 2. The framework refines the model spectra on progressively finer wavelength scales using Gaia XP, while additional survey-specific corrections are needed to improve the agreement between model predictions and observations in S-PLUS and LSST. The corrections reduce systematic metallicity offsets relative to the adopted spectroscopic reference scales for both likely single stars and likely binaries. However, likely binaries retain a larger dispersion in metallicity residuals than likely single stars, even after calibration. Neglecting companion light can also alter the inferred metallicity distribution, depending on the adopted distance constraints, and may exaggerate the contribution of a metal-rich population. Among stars with Gaia DR3 $\mathrm{RUWE}<1.4$, approximately 12\% of the GALAH sample and 25\% of the SDSS spectroscopic sample are classified as likely binaries with inferred mass ratios $q\geq0.4$. This shows that the commonly adopted RUWE criterion for selecting single stars does not remove all systems with appreciable companion light. Together, these results provide a methodological basis for connecting heterogeneous surveys and assessing the robustness of inferred metallicity distributions in Milky Way stellar-population studies.

\end{abstract}

\keywords{Stellar abundances; Metallicity; Stellar photometry; Stellar populations; Binary stars; Astronomy data analysis; Bayesian statistics; Surveys; Trigonometric parallax; Stellar effective temperatures}

\section{Introduction}

The chemical structure of the Milky Way preserves a record of its enrichment and assembly history. Stellar metallicity distribution functions (MDFs) provide a means of tracing this record across Galactic populations, and large surveys now make it possible to study these distributions over an increasingly broad range of environments \citep[e.g.,][]{Rix2013}. Spectroscopy provides detailed abundance measurements for selected stars, while low-resolution spectrophotometry and multiband imaging extend metallicity estimates to much larger samples \citep[e.g.,][]{Ivezic2008,Andrae2023b,Zhang2023}. Interpreting these observations requires understanding how measurement uncertainties and systematic errors shape the inferred distributions. Effects that shift, broaden, or distort a MDF can complicate the identification of populations and the interpretation of their chemical histories.

These uncertainties arise in part because metallicity is inferred from observables that also depend on other stellar properties. Recovering metallicity from low-resolution spectra or photometry requires separating its effects on the spectral energy distribution (SED) from those of effective temperature ($\teff$), reddening, and unresolved multiplicity. Distance information provides an additional constraint by connecting apparent flux to stellar luminosity, but its interpretation also depends on the adopted relationships among stellar properties \citep[e.g.,][]{BailerJones2011}. The inferred metallicity therefore reflects both the information contained in the observations and the accuracy of the models used to interpret them. Discrepancies in the predicted fluxes or stellar properties can produce systematic metallicity errors even when the measurements themselves are precise, and their dependence on stellar parameters can affect comparisons among populations.

Unresolved companions are particularly relevant because the observed light need not originate from a single star. A companion increases the combined luminosity and, when the component spectra differ, changes the shape of the SED. Fitting such composite spectra with single-star models can bias the inferred stellar parameters and abundances \citep{ElBadry2018}. In analyses that also use luminosity information, the resulting parameter shifts depend on the available distance constraints. \citet{An2013} explicitly examined these effects through artificial-star tests when reconstructing the Galactic halo MDF from SDSS photometry. Under the metal-poor conditions and photometric uncertainties considered in that study, the effects of unresolved binaries were largely masked by broadening from photometric errors. This finding motivates reassessing their influence when the available spectral information, measurement precision, and distance constraints differ.

Gaia \citep{GaiaCollaboration2016} provides the renormalized unit weight error (RUWE), which measures the quality of the single-source astrometric fit and can help identify candidate binaries \citep{Belokurov2020}. However, it does not directly measure the contribution of companion light. The sensitivity of RUWE to binarity depends on the orbital configuration and observing conditions, and systems with substantial companion light can retain acceptable single-source astrometric fits \citep{CastroGinard2024}. Spectral modeling provides a complementary diagnostic of companion light. \citet{Li2025} identified main-sequence binary candidates using Gaia XP spectra and parallaxes, combining a learned spectral model with stellar-evolution constraints and comparing single-star and binary fits. For open-cluster members, \citet{Malhotra2026} combine multi-band photometry with parallaxes from Gaia DR3 \citep{GaiaCollaboration2023a} to infer stellar masses and binary mass ratios through simulation-based inference. Here, we examine how empirical calibration across Gaia XP, S-PLUS, and LSST, together with the treatment of companion light and distance constraints, affects metallicity recovery and the interpretation of stellar MDFs.

Stellar models provide a way to account for companion light and the other factors governing the observed flux within a common inference framework. Stellar evolution models and synthetic spectra specify the intrinsic properties of the primary and secondary stars. Their fluxes can then be combined and transformed into predicted observables using distance, extinction, and the response of the observational system. Bayesian inference allows external constraints to be incorporated while describing the correlations and uncertainties among the fitted parameters \citep[e.g.,][]{BailerJones2011,Widmark2018,Andrae2023a}. The accuracy of the resulting estimates nevertheless depends on how well the models reproduce observed stars.

The empirical calibration adopted here builds on earlier efforts to refine stellar models through successive observational tests. \citet{Lejeune1997,Lejeune1998} applied empirical corrections to synthetic spectra to bring their predicted broadband colors into agreement with observed color--$\teff$ relations. Building on tests of stellar models using nearby cluster stars \citep{Pinsonneault2003}, \citet{Pinsonneault2004} found that isochrones constructed with these calibrated relations still exhibited systematic discrepancies with the Hyades main sequence. They therefore introduced additional empirical color corrections that improved the agreement with the Hyades sequence in multiple color--magnitude diagrams. \citet{An2007} assessed these corrections across several nearby open clusters, demonstrating that they substantially improved the consistency and precision of main-sequence fitting. This progression illustrates how empirical calibration can benefit from successive observational tests, with new constraints guiding further refinements to previously calibrated models.

Our subsequent work extended the calibration from corrections in individual photometric bands to adjustments of the underlying synthetic spectra, providing a common spectral library for different filter systems \citep{An2023}. This library was subsequently applied to Gaia XP spectra to infer stellar metallicities and interstellar extinction \citep{An2024}. This common spectral basis makes calibration transferable, but its accuracy must still be assessed in each observational system. Broadband measurements constrain fluxes integrated over passbands without fully determining the spectral structure within them. Gaia XP spectrophotometry \citep{Montegriffo2023} provides finer wavelength information with which to identify and refine residual discrepancies in the calibrated spectra. Applying the refined spectra to imaging surveys may nevertheless reveal further differences. Possible contributions include residual errors in the stellar spectra, uncertainties in the adopted passband responses and photometric calibration \citep[e.g.,][]{Burke2018}, and differences in the spectroscopic parameter scales used as calibration references. These contributions can be difficult to separate, so agreement in one observational system does not establish the accuracy of metallicity inference in another.

In this work, we develop a hierarchical empirical calibration framework based on a common set of stellar models. The existing broadband calibration from observed stellar sequences forms Level 1 \citep{An2023}. At Level 2, Gaia XP measurements refine the spectra, with spectroscopic $\teff$ and metallicities from GALAH DR4 \citep{Buder2025} providing reference constraints and SDSS supplying an external assessment of the inferred parameters. Level 3 introduces additional corrections for the Southern Photometric Local Universe Survey (S-PLUS) DR4 \citep{Herpich2024} and the Vera C. Rubin Observatory Legacy Survey of Space and Time (LSST) Early Data Preview 2 \citep{NSFDOEVeraCRubinObservatory2026}. Throughout this hierarchy, the corrections modify the predicted spectra while retaining the stellar interior models and their relationships among mass, luminosity, $\teff$, and metallicity. This approach allows us to assess how calibration established with one set of observations supports inference in another and where further corrections are required.

We apply the calibrated models within a Bayesian framework that jointly infers metallicity, primary-star mass, distance, reddening, and binary mass ratio, with the latter serving as a diagnostic of unresolved companion light. Focusing on main-sequence stars, we address two related questions: how empirical calibration affects metallicity recovery across heterogeneous surveys, and how companion-light inference helps assess samples used for metallicity-distribution studies. Cluster and field-star color--magnitude diagrams (CMDs) provide checks on the correspondence between inferred companion contributions and observed binary sequences. Comparisons with RUWE then assess whether astrometric-quality cuts alone select systems with negligible companion light. Finally, fits under different binary and distance assumptions examine how these choices affect the inferred MDFs. Together, these analyses evaluate the calibrated models as a basis for estimating stellar parameters and assessing the robustness of inferred population features.

Section~\ref{sec:data} describes the observations and sample selections, and Section~\ref{sec:method} presents the stellar models and Bayesian inference framework. Section~\ref{sec:level1} examines the binary diagnostics obtained with the Level 1 models. Section~\ref{sec:level2} develops the Gaia XP calibration and investigates the effects of binarity and distance constraints, while Section~\ref{sec:level3} presents the S-PLUS and LSST applications. Section~\ref{sec:discussion} discusses the implications and limitations, and Section~\ref{sec:summary} summarizes the conclusions.

\section{Data Sets}\label{sec:data}

Our analysis is organized as an information hierarchy in which the same physical forward model is applied to different survey data sets. This hierarchy is not intended to compare survey performance in an engineering sense, but to assess how the recoverability of stellar parameters depends on the information available from the observations.

\subsection{Gaia DR3 XP}\label{sec:xp}

Gaia DR3 \citep{GaiaCollaboration2023a} provides low-resolution spectrophotometry \citep[XP spectra;][]{DeAngeli2023} that retains substantially more spectral information than broadband photometry, while remaining well below the resolving power of conventional medium- or high-resolution spectroscopy. In this work, we therefore adopt XP as the primary reference regime for establishing the range over which the forward model can reliably reproduce observed stellar SEDs and recover the underlying stellar parameters.

We use GaiaXPy\footnote{Version~1.2.1, \url{https://doi.org/10.5281/zenodo.7244380}.} to transform the coefficients of the Gaia DR3 continuous mean XP spectra \citep{DeAngeli2023} into externally calibrated fluxes sampled on a uniform wavelength grid with a spacing of $9~\mathrm{nm}$ \citep{Montegriffo2023}. This wavelength spacing is chosen to match the sampling of the synthetic spectra used in the forward modeling. We exclude data at $336$--$354~{\rm nm}$, and at $1011$--$1020~{\rm nm}$, because of their comparatively large uncertainties. We also exclude the channels at 633 and 642~nm near the BP/RP transition. The final data vector therefore contains 70 wavelength channels, covering $363$--$624~{\rm nm}$ and $651$--$1002~{\rm nm}$ at $9~{\rm nm}$ intervals.

For the forward modeling of the XP spectra, wavelength-dependent extinction is applied to the theoretical flux at each wavelength using the extinction prescription of \citet{Fitzpatrick1999}. We assume $R_V=3.1$ throughout the analysis.

\subsection{S-PLUS DR4}

The Southern Photometric Local Universe Survey (S-PLUS; \citealt{MendesDeOliveira2019,Herpich2024}) is a 12-band optical imaging survey conducted with the T80-South telescope at Cerro Tololo. Its photometric system combines the five broad $ugriz$ bands with seven narrow bands centered on prominent spectral features, including Ca H+K, H$\delta$, the G band, the Mg $b$ triplet, H$\alpha$, and the Ca triplet. DR4 covers approximately $3000~{\rm deg}^2$ of the southern sky. S-PLUS therefore provides an intermediate level of spectral information between conventional broadband photometry and the low-resolution Gaia XP spectra, allowing us to test how the inferred stellar parameters and their systematic behavior change as the available spectral information is reduced relative to Gaia XP. S-PLUS photometry has previously been used to estimate stellar metallicities and carbon abundances and to investigate Galactic MDFs \citep{Whitten2021}. More recently, stellar parameters and chemical abundances have been estimated for millions of stars using S-PLUS DR4 photometry \citep{FerreiraLopes2025,Huang2026}.

We use the S-PLUS DR4 dual-mode $\mathtt{PStotal}$ photometry. In the dual-mode catalogs, sources are detected in a common image constructed from the coadded $g$, $r$, $i$, and $z$ images, and photometry is subsequently measured at the corresponding source positions in all 12 filters. The $\mathtt{PStotal}$ measurements are based on aperture photometry with an aperture correction appropriate for point sources. We select sources with $\mathtt{CLASS\_STAR}>0.8$ to retain objects with stellar morphology and require $\mathtt{SEX\_FLAGS\_DET}=0$ to exclude detections affected by extraction problems. To ensure adequate photometric precision at the blue end, we further require $\sigma_u<0.1$~mag and valid $\mathtt{PStotal}$ measurements in all 12 filters. We use the catalog magnitudes and account for reddening consistently in the forward model (see below). We restrict the sample to fields in the S-PLUS Main survey region, excluding the Magellanic Clouds and Galactic disk fields to improve photometric homogeneity and minimize field-dependent systematic effects associated with crowded regions.

\subsection{LSST EDP2}

We use photometry from the Rubin Observatory Legacy Survey of Space and Time (LSST) Early Data Preview~2 \citep[EDP2;][]{NSFDOEVeraCRubinObservatory2026,VeraCRubinObservatoryTeam2026}, which is based on LSSTCam observations obtained during commissioning and science-validation activities from 2025 April through 2026 January and processed with the Rubin Science Pipelines v30. The early EDP2 release provides deep coadded images and the associated catalog products over approximately $3000~{\rm deg}^2$. For this analysis, we query the \texttt{dp2.Object} table for point-spread-function (PSF) magnitudes and their uncertainties in the six LSST $ugrizy$ bands, together with the photometric-quality and source-morphology measurements described below.

We initially require $i_{\rm PSF}<23$ and $\sigma_{u}<0.10$~mag, with finite PSF magnitudes in all six bands. To construct a high-quality stellar sample and reduce the number of sources carried into the subsequent Gaia cross-match and Bayesian analysis, we reject measurements flagged for failed PSF-flux measurements, saturation, image-edge effects, or cosmic rays in any of the six bands. We further require $\texttt{refExtendedness}<0.5$ and a valid $i$-band Kron flux, and impose $i_{\rm Kron}-i_{\rm PSF}>-0.05$ to reduce contamination from extended sources. The resulting sample contains approximately 18.8 million objects.

EDP2 provides an early demonstration of LSSTCam observations rather than a uniform representation of the final LSST survey. Its footprint, depth, and observing history reflect the commissioning and science-validation observations included in the preview and therefore vary substantially across the surveyed regions. Here, we use EDP2 photometry to demonstrate the application of our empirically calibrated stellar models and Bayesian inference framework to LSST $ugrizy$ data, and to assess the constraints on stellar metallicity that can be obtained from these early observations.

\subsection{Spectroscopic Samples}\label{sec:spec_sample}

We use spectroscopic samples from GALAH Data Release 4 (DR4)  and SDSS to provide external leverage for both calibrating and testing the empirical stellar models. Their primary role is to reveal systematic discrepancies between the model predictions and independently measured stellar parameters across $\teff$ and metallicity. These spectroscopic constraints are used to identify and correct residual trends in the model calibration, while also providing an external reference against which the resulting photometric and spectrophotometric parameter estimates can be evaluated. The combination of GALAH and SDSS is particularly useful because GALAH provides a dense sample of the metal-rich disk population at higher spectral resolution, whereas SDSS probes the metal-poor regime at lower spectral resolution.

We adopt GALAH as the principal spectroscopic reference sample. We require a signal-to-noise ratio per pixel greater than 30 in GALAH CCD3 and retain only sources satisfying $\texttt{flag\_sp}=0$, $\texttt{flag\_sp\_fit}=0$, and $\texttt{flag\_red}=0$. We additionally require a reported metallicity uncertainty of $\sigma_{\mathrm{[Fe/H]}}<0.30~\mathrm{dex}$. The sample is restricted to stars with a fractional parallax uncertainty of $\sigma_{\varpi}/\varpi<0.10$ and $E(B-V)<0.20$. For the primary validation sample, we further require $4000<T_{\rm eff}\leq7000~\mathrm{K}$ and $4.0<\log g\leq5.0$, thereby selecting predominantly main-sequence stars. Giant stars are excluded from the analysis. Additional color--magnitude and parameter cuts specific to individual comparisons are described in the corresponding sections.

In addition to GALAH, we use medium-resolution spectra from SDSS to extend the spectroscopic validation to lower metallicities. We adopt stellar-parameter estimates for the SDSS sample analyzed by \citet{Lee2023}, kindly provided by Y.\ S.\ Lee (private communication). In that analysis, low-resolution spectra from the main SDSS survey and its SEGUE, BOSS, and eBOSS sub-surveys were processed with a recent version of the SEGUE Stellar Parameter Pipeline (SSPP; \citealt{Lee2008a,Lee2008b,AllendePrieto2008}). We require a spectral signal-to-noise ratio greater than 10, $\sigma_{\varpi}/\varpi<0.10$, $E(B-V)<0.20$, and a reported spectroscopic metallicity uncertainty of $\sigma_{\mathrm{[Fe/H]}}<0.30~\mathrm{dex}$. We further restrict the sample to $4000<T_{\rm eff}\leq7000~\mathrm{K}$ and $4.0<\log g\leq5.0$, consistent with the limits adopted for the GALAH sample. For both GALAH and SDSS, sources are matched to Gaia within a radius of $1\arcsec$, with the nearest positional counterpart retained.

The SDSS sample complements GALAH by extending the coverage in apparent magnitude and metallicity. GALAH primarily provides relatively bright, nearby main-sequence stars with metallicities concentrated toward the metal-rich disk population. By contrast, the SDSS targets are generally fainter and include a substantial population of metal-poor stars with $\mathrm{[Fe/H]}\la-1$, with the sample extending to approximately $\mathrm{[Fe/H]}\simeq-2.5$ and below. The SDSS comparison therefore provides the principal external test of the inferred metallicity scale in the metal-poor regime, where the number of suitable GALAH stars is limited.

Hereafter, we use $A\cap B$ to denote the cross-matched sample common to data sets $A$ and $B$. For example, XP $\cap$ GALAH and XP $\cap$ SDSS refer to Gaia XP sources matched to the GALAH and SDSS catalogs, respectively.

\section{Bayesian Inference Framework}\label{sec:method}

\begin{figure*}
\centering
\begin{subfigure}{\columnwidth}
    \centering
    \includegraphics[width=0.9\columnwidth]{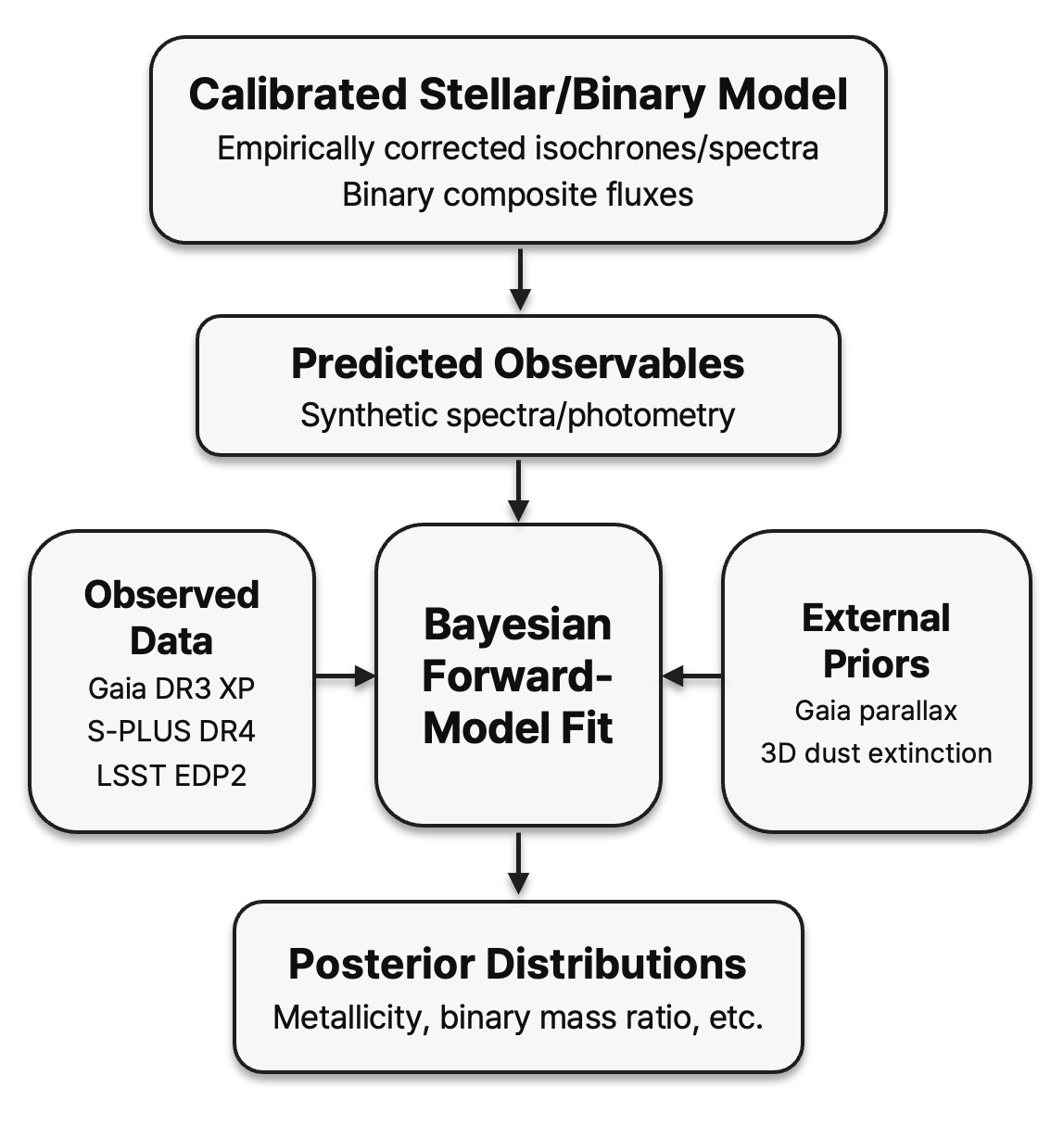}
    \caption{Bayesian forward-modeling framework}
\end{subfigure}
\begin{subfigure}{\columnwidth}
    \centering
    \includegraphics[width=0.9\columnwidth]{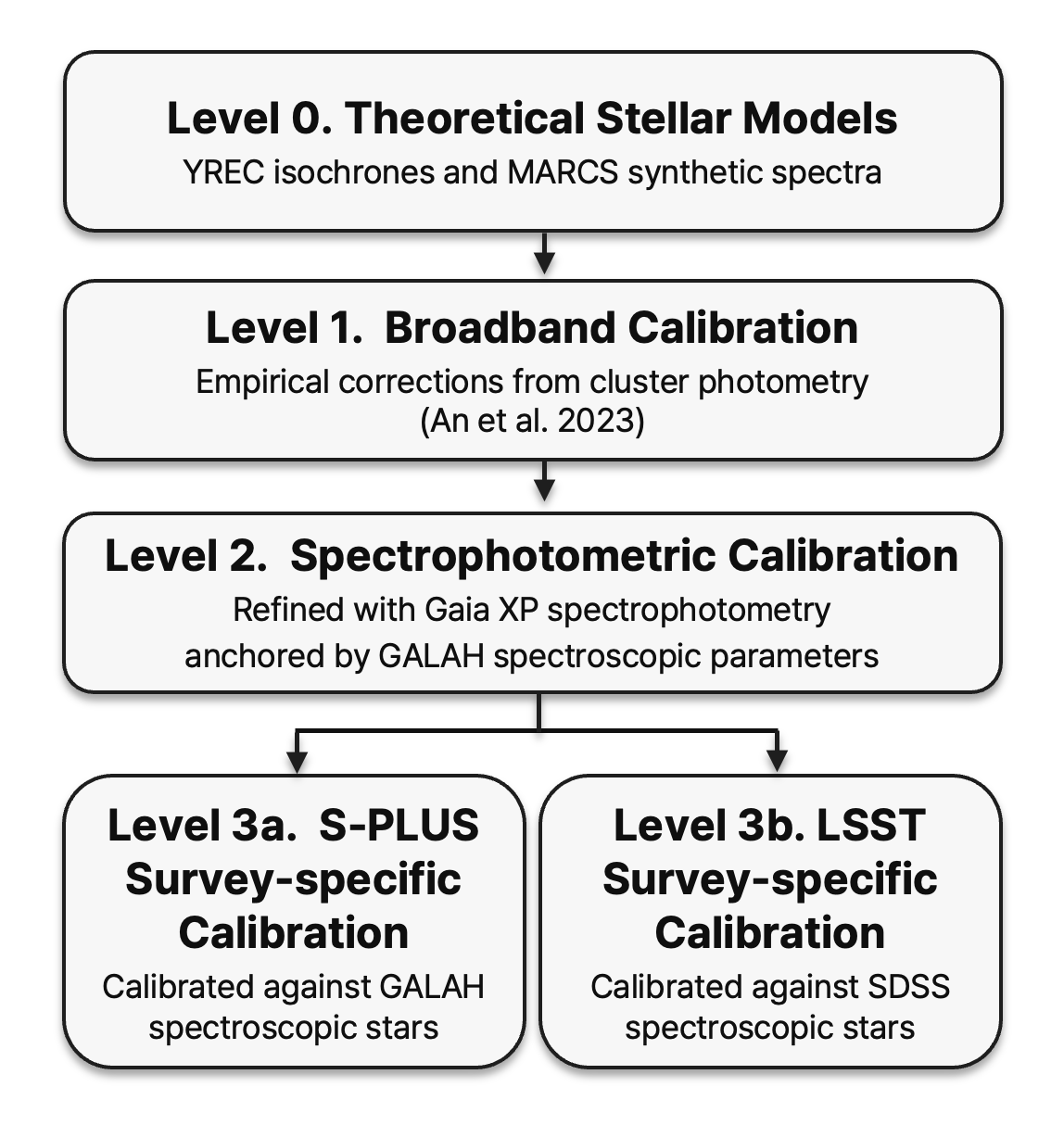}
    \caption{Hierarchical calibration procedure}
\end{subfigure}
\caption{Schematic overview of the modeling and calibration framework. (a) Bayesian forward-modeling framework. Empirically calibrated stellar models, including corrected isochrones/spectra and binary composite fluxes, are used to predict observables in Gaia XP, S-PLUS, and LSST. The model predictions are fit to the observed data together with external priors from the dust extinction model and Gaia parallaxes to infer posterior distributions for metallicity, distance, and binary mass ratio. (b) Hierarchical calibration procedure used to construct the stellar models adopted in the forward modeling. The initial theoretical models are first corrected using broadband photometry of star clusters, providing the large-scale calibration of the model SEDs. The resulting models are then refined using Gaia XP spectrophotometry anchored by spectroscopic stellar parameters. Finally, survey-specific corrections are derived separately for S-PLUS and LSST by comparing the calibrated model predictions with stars having spectroscopic constraints.}
\label{fig:schematic}
\end{figure*}

Figure~\ref{fig:schematic} summarizes the Bayesian inference framework adopted in this work and the hierarchical calibration developed to support its application across surveys. The left panel shows how empirically calibrated stellar isochrones define the intrinsic properties of single stars and unresolved binaries, which are transformed into survey-specific spectrophotometric or photometric observables. These predictions are compared with the observed data while incorporating external constraints on distance and reddening when available. The resulting posterior distributions provide estimates of the primary-star mass, metallicity, distance, reddening, and unresolved-binary mass ratio. The right panel illustrates how empirical calibrations derived from stellar sequences and spectrophotometric data are used to construct stellar models for application to different survey systems. The stellar-model grid, binary prescription, reddening prior, and Bayesian implementation are described below.

\subsection{Empirically Calibrated Stellar Isochrones}\label{sec:isochrone}

We employ empirically calibrated stellar isochrones to generate the intrinsic spectra and synthetic magnitudes used in the forward modeling. The model grid is organized in the two-dimensional plane of primary-star mass, $M_\star$, and metallicity, $\mathrm{[Fe/H]}$, with the remaining stellar properties specified by the adopted isochrones. For each survey, the corresponding observables are computed from the calibrated model spectra using the appropriate wavelength sampling or filter transmission curves.

The stellar models combine YREC isochrones \citep{Demarque2008} with MARCS synthetic spectra \citep{Gustafsson2008}. Although these models reproduce the general properties of main-sequence stars, systematic differences remain between the predicted and observed magnitudes, particularly at lower $T_{\rm eff}$ and as a function of metallicity. We therefore apply empirical corrections to the synthetic spectra while retaining the stellar interior models and their mapping among stellar mass, luminosity, $T_{\rm eff}$, and $\log g$ \citep[e.g.,][]{An2007,An2013,An2023}.

The empirical calibration is based on differences between observed and synthetic fluxes measured over a broad set of optical passbands. In the spectrum calibration developed by \citet{An2023}, these differences are characterized as functions of $T_{\rm eff}$, $\mathrm{[Fe/H]}$, and wavelength and combined into a continuous correction cube. The corrections are applied directly to the synthetic spectra, while the stellar interior calculations remain unchanged. The calibrated spectra can therefore be integrated through different survey transmission curves without requiring separate empirical corrections for individual filter systems.

For the present analysis, we adopt the calibration based solely on observed stellar sequences, including those of Galactic globular and open clusters and the double main sequences observed by Gaia (the ``case~B'' calibration of \citealt{An2023}). We use this calibration because the SDSS and GALAH spectroscopic samples provide comparisons for the inferred metallicities; including these stars in the calibration (the ``case~A'' calibration of \citealt{An2023}) would couple the calibration and comparison steps. The cluster-based calibration therefore provides an independent basis for assessing the metallicity scale recovered by the Bayesian framework, while the spectroscopic field stars are reserved for comparison.

We retained the original empirical calibration framework, but revised the treatment of the wavelength-dependent corrections. In the previous implementation, a moving-average scheme was applied across neighboring photometric constraints. At the shortest wavelengths, however, the cluster calibration is sparsely sampled, so this averaging can dilute the independently inferred corrections, particularly between the $u$ and $g$ bands. In the revised calibration, we therefore omit this moving-average step and retain the original cluster-based corrections before applying the global wavelength-dependent smoothing. We also exclude APASS photometry because of its comparatively large uncertainties and possible zero-point systematics. These changes preserve the overall calibration methodology while improving the agreement with the observed M67 main sequence at low $T_{\rm eff}$ (see below).

Our base isochrone grid spans $-3.0 \leq \mathrm{[Fe/H]} \leq 0.4$, although the available stellar mass range varies with metallicity. At $\mathrm{[Fe/H]}\simeq-3$, the grid covers approximately $0.46 \lesssim M_\star/M_\odot \lesssim 0.76$, whereas near solar metallicity it extends to approximately $0.65 \lesssim M_\star/M_\odot \lesssim 1.2$. The resulting coverage broadly encompasses the main-sequence loci of the globular and open clusters used in the empirical calibration. The inference is therefore restricted to the region of the $(M_\star,\mathrm{[Fe/H]})$ plane represented by the grid, without extrapolation beyond its boundaries.

Because $\mathrm{[Fe/H]}$ is the only chemical abundance parameter varied in the fitting, the $\alpha$-element abundance is fixed as a function of metallicity. We adopt a piecewise linear relation defined by $\mathrm{[\alpha/Fe]}=(0.40,0.30,0.30,0.25,0.20,0.00)$ at $\mathrm{[Fe/H]}=(-3.0,-2.0,-1.0,-0.75,-0.5,-0.3)$, respectively, with linear interpolation between these points. The relation is held constant at $\mathrm{[\alpha/Fe]}=0.00$ above $\mathrm{[Fe/H]}=-0.3$. Thus, the inferred metallicity should be interpreted within this adopted one-parameter abundance sequence rather than as an estimate independent of $\mathrm{[\alpha/Fe]}$.

Because age is not treated as an independent fitting parameter, we assign a metallicity dependent age to each isochrone. The adopted age is $13\, \mathrm{Gyr}$ for $\mathrm{[Fe/H]}\leq-1.2$, decreases linearly from $13$ to $4\, \mathrm{Gyr}$ over $-1.2<\mathrm{[Fe/H]}<-0.3$, and is fixed at $4\, \mathrm{Gyr}$ for $\mathrm{[Fe/H]}\geq-0.3$. Since age has its strongest effect near the main-sequence turnoff and along the upper main sequence, we exclude the turnoff region from the analysis and restrict the fitting to portions of the main sequence for which the inferred parameters are comparatively insensitive to the adopted age--metallicity relation.

\subsection{Unresolved Binary Model}\label{sec:binary}

\begin{figure*}
\centering
\includegraphics[width=0.9\textwidth]{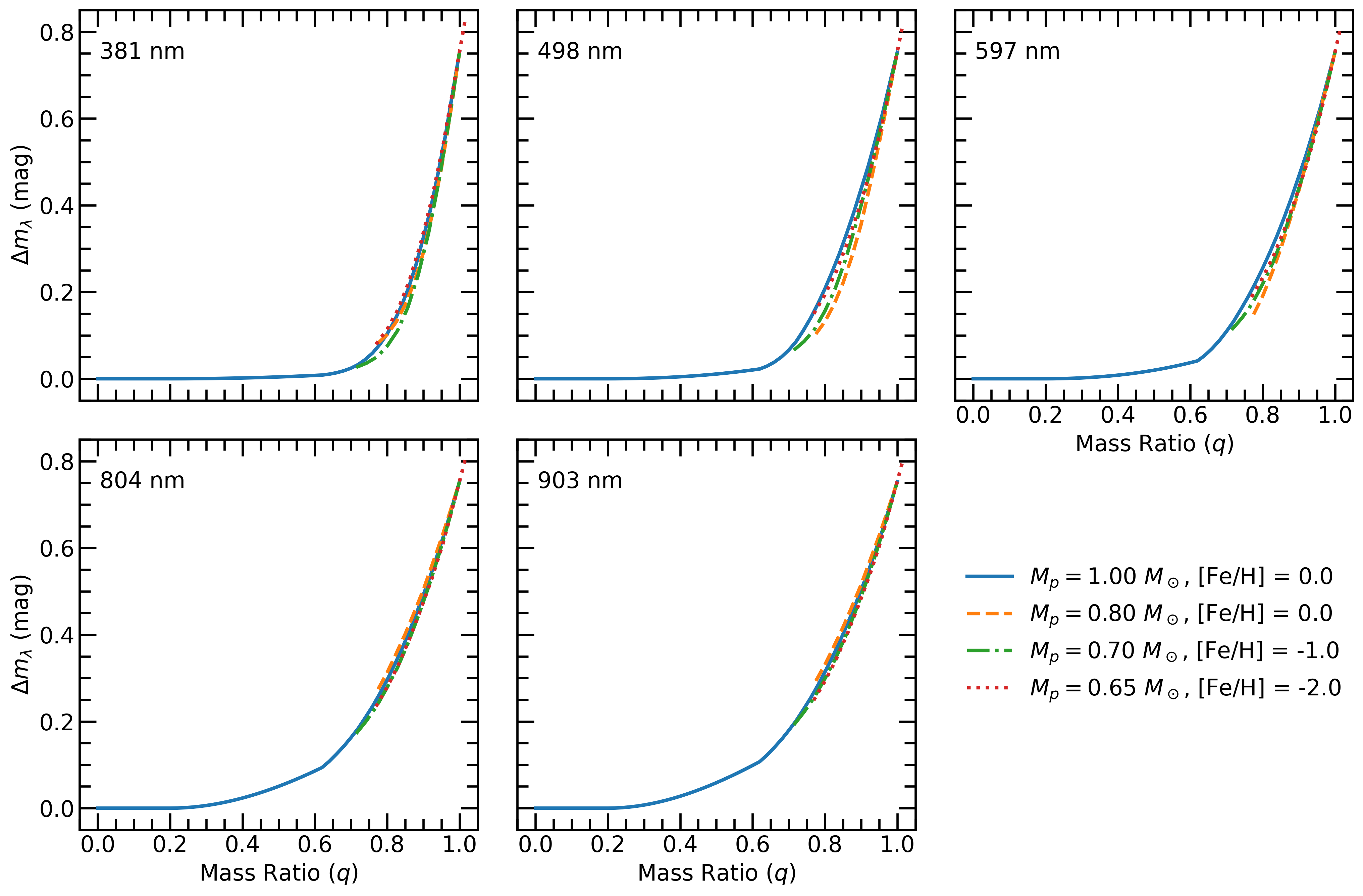}
\caption{Binary-induced magnitude offsets, $\Delta m_j$, as a function of mass ratio, $q$, for five representative wavelength channels. The solid blue curve shows the fiducial correction adopted in the analysis for $M_1=1.0\,M_\odot$ and $\mathrm{[Fe/H]}=0.0$. The dashed orange, dash-dotted green, and dotted red curves show comparison cases with different primary masses and metallicities, as indicated in the legend. The comparison curves are shown only over the range for which valid secondary-star models are available. The fiducial curve is extended to lower $q$ using shape-preserving piecewise cubic interpolation between its value at the lowest $q$ for which a valid secondary-star model is available and zero at $q=0.2$; the offset is set to zero for $q\leq0.2$.}
\label{fig:binary_bias}
\end{figure*}

We include the flux contribution of an unresolved companion directly in the forward model and treat the binary mass ratio, $q\equiv M_2/M_1$, as a free parameter. For a system with primary mass $M_1$ and secondary mass $M_2=qM_1$, the intrinsic flux in channel $j$ is
\begin{equation}
F_{{\rm bin},j}=F_j(M_1,\mathrm{[Fe/H]})+F_j(qM_1,\mathrm{[Fe/H]}),
\end{equation}
where both components are assumed to lie on the same isochrone and therefore share the same age and chemical composition.

For computational efficiency, the companion contribution is represented by a precomputed, wavelength-dependent magnitude correction, $\Delta m_j(q)$. The fiducial correction grid is constructed for a primary with $M_1=1\,M_\odot$ and $\mathrm{[Fe/H]}=0$ by explicitly summing the primary and secondary fluxes in each wavelength channel or filter bandpass. The correction is tabulated over $0\leq q\leq1$ with a spacing of 0.02 and interpolated during posterior sampling.

The available isochrone grid does not extend to arbitrarily low secondary masses. For the fiducial model, the lowest directly available secondary mass is $0.64\,M_\odot$ ($q=0.64$). Below this limit, the binary correction is not directly constrained by the stellar grid. We therefore set the companion contribution to zero for $q\leq0.2$ and use a shape-preserving piecewise cubic interpolation between this effective single-star regime and the lowest directly computed secondary-star model. This prescription provides a broad, nearly flat region in the binary correction at low $q$, allowing the posterior distribution to span a range of small mass ratios when observational uncertainties make the data consistent with a single-star model. Accordingly, inferred values at $q\lesssim0.2$ are not precise physical mass-ratio measurements; they indicate that the observed fluxes are consistent with a single star or with a companion contributing negligible light.

Figure~\ref{fig:binary_bias} compares the resulting corrections for representative primary masses, metallicities, and XP wavelengths. Where valid secondary-star models are available, the curves show similar behavior, supporting the use of the fiducial correction grid. Below the directly computed range, the interpolation approximates the diminishing contribution of the companion, which approaches zero toward small $q$. Our primary objective is to identify systems with appreciable unresolved companion light and account for its contribution to the inferred stellar parameters. The fitted $q$ therefore serves as a diagnostic of the companion contribution, while individual mass ratios, particularly in the interpolated regime, should not be interpreted as precise physical measurements.

The adopted binary-induced magnitude correction remains small for $q \lesssim 0.4$ over most of the XP wavelength range, particularly at shorter wavelengths, suggesting that companions in this regime contribute relatively little light and are expected to have only a small effect on the inferred stellar parameters. The cluster and field-star color--magnitude tests below assess whether the inferred mass ratios identify the observed binary sequences and inform the operational division between likely single stars and likely binaries.

\subsection{Bayesian Forward Model}\label{sec:bayesian}

We infer the stellar parameters using a Bayesian forward model that predicts the observed spectrophotometric or photometric fluxes from calibrated stellar isochrones. The sampled parameter vector is
\begin{equation}
\boldsymbol{\theta} = \left(M_\star, \mathrm{[Fe/H]}, \varpi, E(B-V), q \right),
\end{equation}
where $M_\star$ is the primary-star mass, $[Fe/H]$ is the metallicity of the adopted isochrone grid, $\varpi$ is the parallax, $E(B-V)$ is the reddening, and $q$ is the unresolved binary mass ratio. Quantities such as $T_{\rm eff}$ and $\log g$ are not treated as independent parameters, but are specified by the location of the primary star on the adopted isochrone grid.

For a given $M_\star$ and $\mathrm{[Fe/H]}$, the intrinsic flux in channel $j$ is obtained by bilinear interpolation over the mass--metallicity isochrone grid. The predicted logarithmic flux is then given by
\begin{equation}
\begin{aligned}
\log f_{{\rm mod},j}(\boldsymbol{\theta})
={} & \log f_{{\rm iso},j}(M_\star,\mathrm{[Fe/H]}) \\
&-0.4\,(m-M)_0(\varpi) - 0.4\,k_j\,E(B-V) \\
&+0.4\,\Delta m_j(q),
\end{aligned}
\end{equation}
where $f_{{\rm iso},j}$ is the intrinsic flux from the calibrated isochrone for channel $j$, $(m-M)_0(\varpi)$ is the distance modulus inferred from the parallax $\varpi$, $k_j$ is the extinction coefficient, and $\Delta m_j(q)$ is the binary-induced magnitude correction interpolated from a precomputed table as a function of mass ratio.

Assuming independent Gaussian uncertainties among the retained wavelength channels or photometric bandpasses, the log-likelihood is
\begin{equation}
\ln \mathcal{L}(\boldsymbol{\theta})
= -\frac{1}{2} \sum_{j}
\left[
\frac{{\log f_{{\rm obs},j}} - {\log f_{{\rm mod},j}(\boldsymbol{\theta})}}
{\widetilde{\sigma}_{j}}
\right]^{2},
\end{equation}
where $j$ denotes a wavelength channel or photometric bandpass. The fitting is performed in logarithmic flux space, and the uncertainty in each logarithmic flux measurement is combined in quadrature with a survey-specific uncertainty floor, $\sigma_{\rm floor}$,
\begin{equation}
\widetilde{\sigma}_{j}^{\,2} = \sigma(\log f_j)^{2} + \sigma_{\rm floor,j}^{2}.
\end{equation}
The uncertainty floor $\sigma_{\rm floor}$ prevents the likelihood from becoming unrealistically restrictive and approximately accounts for residual systematic differences between the calibrated models and the observations. Such mismatches are expected for Gaia XP because the underlying synthetic spectra were calibrated primarily against broadband photometry and may not reproduce Gaia XP spectrophotometry at its finer wavelength resolution. Photometric zero-point uncertainties in the individual surveys may also contribute to these differences. We therefore adopt an uncertainty floor of $0.010$ in logarithmic flux for Gaia XP. For S-PLUS, we adopt magnitude-error floors of $0.040$~mag in the seven narrow bands, $0.030$~mag in $u$, and $0.020$~mag in $griz$. For LSST, we adopt magnitude-error floors of $0.030$~mag in $u$, $0.020$~mag in $griz$, and $0.040$~mag in $y$.

The posterior distribution is
\begin{equation}
p(\boldsymbol{\theta}\mid\boldsymbol{f}_{\rm obs})
\propto
\mathcal{L}(\boldsymbol{\theta})\,p(\boldsymbol{\theta}),
\end{equation}
where $p(\boldsymbol{\theta})$ represents the joint prior on $M_\star$, $\mathrm{[Fe/H]}$, $\varpi$, $\ebv$, and $q$. We adopt a uniform prior on the primary-star mass over the range covered by the calibrated isochrones (Section~\ref{sec:isochrone}). To restrict metallicity to the available model grid, we introduce an unconstrained auxiliary variable, $x_{\rm [Fe/H]}$, with a Gaussian prior $x_{\rm [Fe/H]}\sim\mathcal{N}(0,2^2)$, and define
\begin{equation}
\mathrm{[Fe/H]}=-3.0+3.4\,S(x_{\rm [Fe/H]}),
\end{equation}
where $S(x)=(1+e^{-x})^{-1}$. The logistic function $S(x)$ maps any real-valued auxiliary variable onto the interval $(0,1)$, thereby confining metallicity to $-3.0<\mathrm{[Fe/H]}<0.4$. The adopted Gaussian width allows broad coverage of the permitted metallicity range, with the transformation inducing a bounded, nonuniform prior on metallicity. Similarly, when binary fitting is enabled, the mass ratio is parameterized as
\begin{equation}
q=S(x_q),
\qquad
x_q\sim\mathcal{N}(0,2^2),
\end{equation}
which restricts it to $0<q<1$. For runs in which unresolved binarity is not included, $q$ is fixed to zero.

For the default solution, we adopt a Gaussian prior on parallax centered on the Gaia measurement after applying the zero-point correction of \citet{Lindegren2021}, with a standard deviation equal to the reported parallax uncertainty. To assess stellar-parameter inference without this informative parallax constraint, we also derive an alternative solution using a flat prior on parallax, as described in Section~\ref{sec:alternative}.

To improve sampling convergence, we first perform a grid search over primary-star mass and metallicity, neglecting the flux contribution from a secondary star. For the solution with a Gaia parallax prior, we use the Gaia parallax to initialize the distance modulus and adopt an initial reddening estimate; we then search the mass--metallicity grid for the point that minimizes $\chi^{2}$. For the solution without a Gaia parallax prior, we optimize the distance modulus at each mass--metallicity grid point during the initial search and identify the point with the minimum $\chi^{2}$. The resulting estimates of mass, metallicity, and, where applicable, distance modulus are used to initialize the Markov chains, with small independent random perturbations applied to the initial parameter values.

Posterior sampling is performed with the differential-evolution Metropolis algorithm \citep{terBraak2008}, implemented as \texttt{DEMetropolisZ} in \texttt{PyMC} \citep{AbrilPla2023}. We run four independently initialized chains using an adaptive three-stage sampling procedure. All stars are initially sampled with 5,000 tuning steps followed by 5,000 posterior draws per chain. Fits that do not satisfy our convergence criteria are repeated with 10,000 tuning steps and 10,000 posterior draws per chain, and remaining unsuccessful fits are sampled a final time with 25,000 tuning steps and 25,000 posterior draws per chain. The proposal scale is adapted during the tuning phase, and all tuning samples are discarded. For each fitted parameter, we retain the posterior mean and standard deviation and evaluate convergence using the rank-normalized split-$\widehat{R}$ statistic and the bulk effective sample size, $N_{\rm eff}$ \citep{Vehtari2021}. At each stage, we apply the acceptance criteria adopted for this analysis, $\widehat{R}\leq1.05$ and $N_{\rm eff}\geq100$, to every fitted parameter. Fits that do not satisfy the convergence criteria after the final stage are excluded from the final catalog.

Several practical approximations are adopted to make the inference tractable for large stellar samples. The isochrone fluxes are evaluated through bilinear interpolation in mass and metallicity, while the binary correction is linearly interpolated in mass ratio. Extinction is applied using a fixed channel-dependent extinction vector multiplied by $E(B-V)$. The observational channels are treated as statistically independent, and covariance between Gaia XP samples or photometric bands is not included. The adopted model therefore propagates the reported channel uncertainties and the imposed systematic error floor, but does not attempt to represent the complete survey-level covariance structure.

\subsection{Three-dimensional (3D) Reddening Prior}\label{sec:ebv}

For the reddening prior, we adopt the all-sky 3D reddening map of \citet{An2024}, constructed from Gaia DR3 XP spectra of main-sequence stars using empirically calibrated stellar models. The map describes the cumulative foreground $\ebv$ as a function of distance along each line of sight using a one- or two-component logistic model and extends to approximately $3\, \mathrm{kpc}$ from the Sun on average, although the maximum reliable distance varies with stellar density, foreground extinction, and Gaia parallax precision. To accommodate the strongly nonuniform density of usable XP sources, the map employs an adaptive HEALPix grid \citep{Gorski2005} with $N_{\rm side}=16$--128, corresponding to angular areas of $13.4$--$0.2\, \mathrm{deg}^{2}$; each cell typically contains several hundred stars. The map agrees well with the reddening scales of \citet{Schlegel1998} and \citet{Green2019} outside the densest cloud regions, with differences from the rescaled SFD map \citep{Schlafly2011} below approximately $0.01\, \mathrm{mag}$ at high Galactic latitudes ($|b|\gtrsim30^\circ$). Its principal limitations arise in highly extinguished regions, where the magnitude-limited main-sequence sample yields coarser angular resolution and a shallower distance range, and from the simplified functional representation of potentially complex dust structures along individual sightlines.

Most main-sequence stars analyzed in this work lie within the reliable distance range of the 3D reddening map. For these stars, we define a Gaussian extinction prior using the reddening and its uncertainty from the distance-dependent profile. For solutions with Gaia parallax priors, these quantities are evaluated at the parallax-based distance, and we retain only stars within the valid distance range of the 3D map. For solutions without Gaia parallax priors, we first use the corrected SFD reddening to estimate an initial photometric distance. We then evaluate the 3D reddening map at this distance and iteratively update the distance and reddening estimates. If the inferred distance lies beyond the valid range of the 3D map, we set the prior mean to the average of the reddening at the farthest valid map distance and the rescaled SFD value \citep{Schlafly2011}, and set its standard deviation to half the absolute difference between these values. This prescription accounts for the increasing uncertainty beyond the distance range directly constrained by the 3D reddening map. In all cases, we add an uncertainty floor of $\sigma_{\ebv}=0.02\,\mathrm{mag}$ in quadrature to the prior standard deviation.

\begin{deluxetable}{lccc}
\tablecaption{Adopted Photometric Extinction Coefficients\label{tab:extcoeff}}
\tablehead{
\colhead{Survey} &
\colhead{Filter} &
\colhead{$A_\lambda/E(B-V)$} &
\colhead{$\Delta[A_\lambda/E(B-V)]$}
}
\startdata
S-PLUS & $J0378$ & 4.623 & 0.004 \\
& $J0395$ & 4.459 & 0.004 \\
& $J0410$ & 4.328 & 0.001 \\
& $J0430$ & 4.143 & 0.006 \\
& $J0515$ & 3.349 & 0.003 \\
& $J0660$ & 2.326 & 0.001 \\
& $J0861$ & 1.506 & $<0.001$ \\
& $u$ & 4.836 & 0.003 \\
& $g$ & 3.574 & 0.027 \\
& $r$ & 2.520 & 0.015 \\
& $i$ & 1.836 & 0.016 \\
& $z$ & 1.417 & 0.004 \\
\tableline
LSST & $u$ & 4.558 & 0.120 \\
& $g$ & 3.561 & 0.033 \\
& $r$ & 2.546 & 0.016 \\
& $i$ & 1.883 & 0.016 \\
& $z$ & 1.488 & 0.002 \\
& $y$ & 1.217 & 0.001 \\
\tableline
Gaia & $G$ & 2.352 & 0.152 \\
& $G_{\rm BP}$ & 3.069 & 0.076 \\
& $G_{\rm RP}$ & 1.812 & 0.052 \\
\enddata
\tablecomments{The coefficients are computed from the mean Galactic extinction curve of \citet{Fitzpatrick1999} for $R_V=3.1$, using a MARCS reference spectrum with $T_{\rm eff}=4500~{\rm K}$, $\log g=4.5$, $\mathrm{[Fe/H]}=0.0$, and $\mathrm{[\alpha/Fe]}=0.0$. The final column gives the maximum absolute deviation from the fiducial extinction coefficient across the alternative stellar spectra and reddening values considered (see text).}
\end{deluxetable}

For all three data sets, we adopt the mean Galactic extinction curve of \citet{Fitzpatrick1999} with $R_V=3.1$ throughout to preserve a common extinction scale across Gaia XP, S-PLUS, and LSST. This choice also maintains consistency with the 3D reddening map used to define the Bayesian reddening prior, which was constructed using the same extinction prescription. For Gaia XP, the extinction coefficient is evaluated directly at each sampled wavelength. For the S-PLUS and LSST photometry, the bandpass coefficients are computed by applying the same extinction curve to a MARCS reference spectrum with $T_{\rm eff}=4500~{\rm K}$, $\log g=4.5$, $\mathrm{[Fe/H]}=0.0$, and $\mathrm{[\alpha/Fe]}=0.0$, and integrating the reddened and unreddened spectra over the full filter transmission curves. We adopt $E(B-V)=0.10$ as the fiducial reddening. The resulting coefficients are listed in Table~\ref{tab:extcoeff}. The final column gives, for each filter, the maximum absolute deviation from the fiducial coefficient among the alternative stellar spectra and reddening values considered: $E(B-V)=0.02$ and $0.20$, models spanning $4000\leq T_{\rm eff}\leq5000~{\rm K}$, and a metal-poor spectrum with $\mathrm{[Fe/H]}=-1.5$ and $\mathrm{[\alpha/Fe]}=0.4$. The S-PLUS narrow-band coefficients are nearly insensitive to these choices, while the largest variations occur in the broadband filters, particularly LSST $u$, for which the maximum change in $A_u/E(B-V)$ is 0.120. The final rows also list coefficients for the Gaia EDR3/DR3 $G$, $G_{\rm BP}$, and $G_{\rm RP}$ passbands \citep{Riello2021}.

The adopted S-PLUS coefficients differ from those provided by the S-PLUS project\footnote{\url{https://splus.cloud/documentation/DR4}} by less than $3\%$ in most filters. The adopted LSST coefficients are lower than those implemented in \texttt{rubin\_sim.phot\_utils} by approximately $3\%$--$8\%$ across the $ugrizy$ passbands. The latter are based on the \citet{Cardelli1989} extinction law and a flat SED, so the differences reflect both the adopted extinction prescription and the source spectrum used in the bandpass integration.

\section{Level 1: Broadband Calibration and Cluster Validation}\label{sec:level1}

\subsection{Cluster CMD Validation}\label{sec:clusters}

\begin{figure*}
\centering
\includegraphics[width=\textwidth]{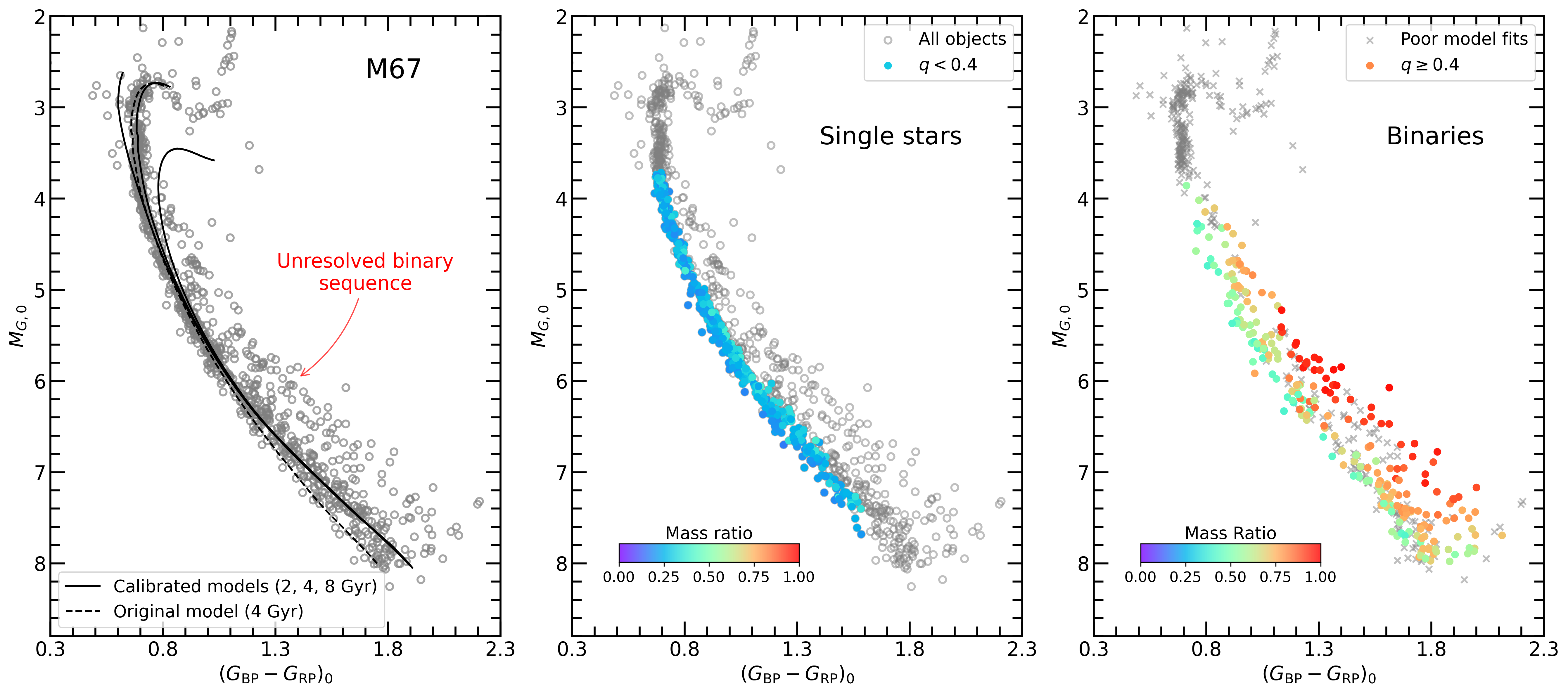}
\caption{Color--magnitude diagrams of M67 illustrating Bayesian stellar-parameter inference in the presence of unresolved binaries. \textit{Left:} M67 members selected by parallax and proper motion, shown together with the stellar isochrones used in the parameter inference. The solid lines show solar-metallicity isochrones at ages of $2$, $4$, and $8$~Gyr from the empirically calibrated Level~1 models, which were calibrated using broadband photometry of several open clusters, including M67 itself \citep{An2023}. The dashed line shows the uncorrected synthetic stellar model (Level~0). \textit{Middle:} Stars satisfying the MCMC convergence criteria and reduced-$\chi^2$ quality cut, with posterior mass ratios $q<0.4$, color-coded by inferred mass ratio. \textit{Right:} Same as the middle panel, but for systems with $q\geq0.4$.}
\label{fig:m67}
\end{figure*}

The Bayesian inference framework is first tested using M44 and M67, two nearby open clusters with well-established fundamental parameters and prominent binary sequences in their CMDs \citep[e.g.,][]{An2007}. Their narrow cluster sequences provide a controlled setting in which to examine whether stars displaced above the single-star main sequence are assigned systematically larger binary mass ratios, while also assessing whether the inferred metallicities and reddening values remain consistent with the known cluster properties. The cluster tests are also used to establish the practical stellar range adopted for the subsequent field-star analysis.

For both clusters, Gaia XP sources are first selected within $100^{\prime}$ of an approximate cluster center. Sources are then selected within circular regions in the $(\mu_{\alpha^\ast},\mu_\delta)$ plane centered on the approximate cluster proper motions. For M44, $(\mu_{\alpha^\ast},\mu_\delta)=(-35.9,-12.7)~{\rm mas~yr^{-1}}$ is adopted with a selection radius of $4~{\rm mas~yr^{-1}}$. For M67, $(\mu_{\alpha^\ast},\mu_\delta)=(-10.98,-2.94)~{\rm mas~yr^{-1}}$ is adopted with a radius of $1~{\rm mas~yr^{-1}}$. Additional relaxed cuts in distance modulus and color--magnitude space are applied to retain plausible cluster members, including a requirement that individual distance moduli lie within $\pm0.1$~mag of the adopted cluster value.

Figure~\ref{fig:m67} shows the CMD of M67 used as the primary benchmark test of the Bayesian inference framework. The left panel compares the observed cluster sequence with the calibrated Level~1 isochrones at ages of $2$, $4$, and $8$~Gyr and the uncalibrated Level~0 model at $4$~Gyr. Although the empirical calibration was not performed using the Gaia $G$, $G_{\rm BP}$, and $G_{\rm RP}$ passbands shown here, the calibrated isochrones provide a substantially improved description of the observed Gaia CMD relative to the original stellar models.

The middle and right panels show the accepted solutions with $q<0.4$ and $q\geq0.4$, respectively, color-coded by inferred mass ratio. Stars on the narrow single-star main sequence are preferentially assigned small values of $q$, whereas stars along the elevated binary sequence generally have larger inferred values, approaching unity near the equal-mass binary sequence. This correspondence supports adopting $q=0.4$ as a practical division between likely single stars and systems with a significant unresolved companion contribution. The threshold is not intended to separate all physical binaries from single stars; rather, it identifies systems for which the companion contribution is sufficiently large to affect the inferred stellar parameters.

In addition to the posterior-based quality assessment described in Section~\ref{sec:bayesian}, each fit is evaluated using the reduced $\chi^2$ statistic. We adopt effective degrees of freedom $\nu=N-3$ for binary fits with informative parallax priors, treating parallax and reddening as effectively fixed by their priors. Adopting a flat parallax prior decreases $\nu$ by one, while omitting the binary component increases it by one.

Among the 652 objects in the M67 field that satisfy the MCMC convergence criteria and have metallicity uncertainties smaller than $0.3$~dex, the resulting reduced-$\chi^2$ distribution has a median of $0.88$ and a normalized median absolute deviations (nMADs)\footnote{For residuals $\Delta$, the nMAD is defined as $1.4826\,\mathrm{median}(|\Delta-\mathrm{median}(\Delta)|)$.} of $0.39$. These values indicate that the adopted uncertainty model provides a broadly appropriate, although slightly conservative, description of the observed residuals. Only solutions with reduced $\chi^2<3$ are therefore retained, thereby excluding fits with substantial discrepancies between the observed and modeled fluxes. For the corresponding sample of 174 objects in the M44 field, the median reduced $\chi^2$ is $0.67$, with a nMAD of $0.38$.

The cluster CMDs provide empirical checks of parameter recovery across the main sequence and of whether the $q<0.4$ subsample traces the observed single-star sequence. The accepted solutions generally recover the observed CMD loci, with larger values of $q$ preferentially assigned to stars along the elevated binary sequence. Toward the lower main sequence, however, the assignment of $q$ becomes less reliable: in the faintest and coolest part of the cluster sequence, some stars near the apparent single-star locus are assigned moderately elevated values of $q$. This behavior may reflect limitations of the binary-flux prescription, residual errors in the empirical calibration of the cool main sequence, increasing XP measurement uncertainties, or stronger degeneracies among temperature, metallicity, distance, and unresolved companion flux. Considering the parameter recovery and the representation of the single-star sequence across the cluster CMDs, we conservatively restrict the subsequent field-star analysis to $4.0<M_{G,0}\leq7.2$, where $M_{G,0}$ denotes the extinction-corrected absolute Gaia $G$ magnitude.

\subsection{Comparison with Gaia RUWE}\label{sec:ruwe}

\begin{figure*}
\centering
\includegraphics[width=0.9\textwidth]{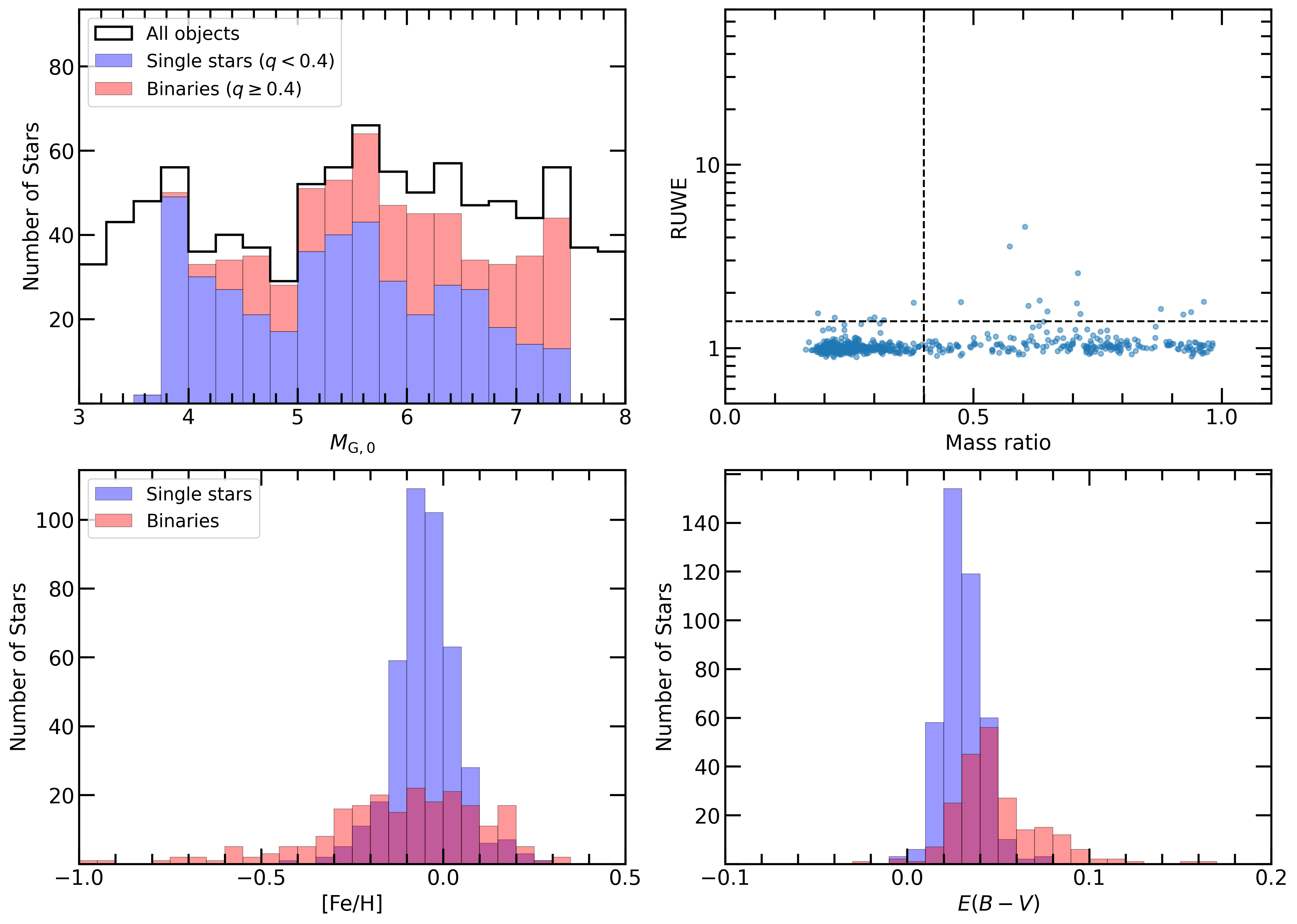}
\caption{Validation of the Bayesian binary mass-ratio estimates for stars in the M67 field shown in Figure~\ref{fig:m67}. \textit{Upper left:} Distribution of extinction-corrected absolute $G$ magnitude, $M_{G,0}$, for all selected sources and for the subsamples classified as likely single stars ($q<0.4$) and unresolved binaries ($q\geq0.4$). \textit{Upper right:} Comparison of the inferred photometric mass ratios with the Gaia renormalized unit weight error (RUWE). The vertical dashed line at $q=0.4$ marks the adopted division between the likely single-star and unresolved-binary subsamples, while the horizontal dashed line at $\mathrm{RUWE}=1.4$ indicates the threshold commonly used to identify sources with potentially non-single astrometric solutions. \textit{Lower left:} Distributions of the inferred metallicity for the likely single-star and unresolved-binary subsamples. \textit{Lower right:} Corresponding distributions of the inferred reddening.}
\label{fig:m67hist}
\end{figure*}

\begin{figure*}
\centering
\includegraphics[width=0.9\textwidth]{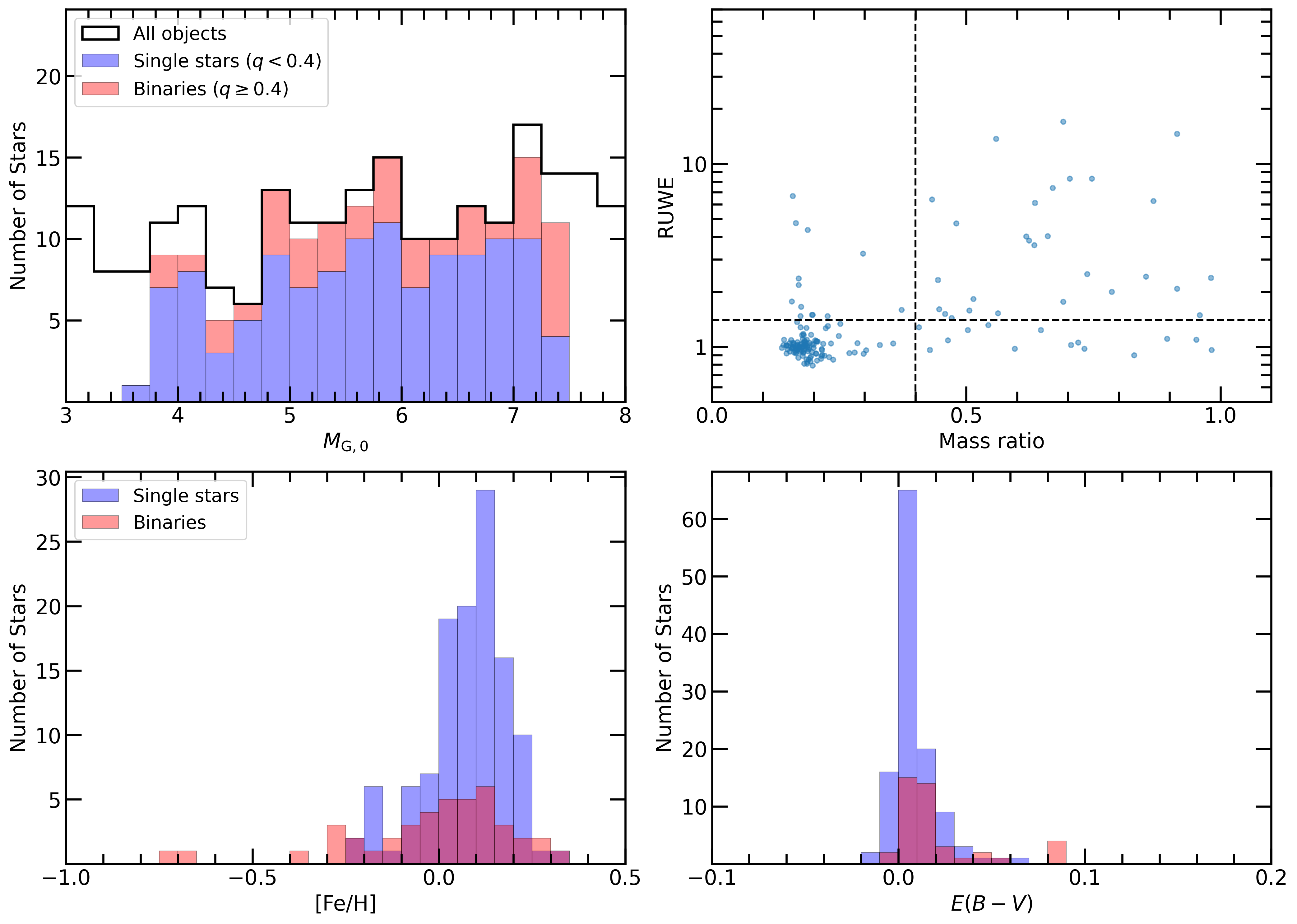}
\caption{Same as Figure~\ref{fig:m67hist}, but for M44 (Praesepe).}
\label{fig:m44hist}
\end{figure*}

Figure~\ref{fig:m67hist} summarizes the properties of the stars in the M67 field shown in Figure~\ref{fig:m67}. The sample is divided into likely single stars with posterior binary mass ratio $q<0.4$ and likely unresolved binaries with $q\geq0.4$. In the upper-left panel, the unfilled histogram represents all selected sources, whereas the shaded histograms include only stars that satisfy the MCMC convergence and reduced-$\chi^2$ quality criteria. The difference between these distributions therefore traces the fraction of rejected solutions as a function of extinction-corrected absolute $G$ magnitude. The accepted fraction remains high over most of the cluster main sequence but decreases toward the regions where the stellar models and inferred parameters become less reliable. Together with the behavior of the cluster CMD discussed in the preceding subsection, this provides the empirical basis for restricting the subsequent analysis to the practical range $4.0<M_{G,0}\leq7.2$.

We also compare the inferred mass ratios with Gaia's RUWE, a measure of the goodness of fit of a single-source astrometric solution that is commonly used as an empirical indicator of unresolved multiplicity. The response of RUWE to a companion depends on its orbital properties, including its angular scale and orientation, as well as the component flux ratio and the source's astrometric precision \citep{Belokurov2020,CastroGinard2024}. By contrast, the posterior $q$ is a model-based mass-ratio estimate inferred from the companion's effect on the combined observed fluxes, together with the other fitted parameters and the adopted distance constraint. These diagnostics therefore probe different effects of unresolved multiplicity and need not correspond one-to-one. In the upper-right panel of Figure~\ref{fig:m67hist}, most stars associated with the elevated binary sequence in the M67 CMD (Figure~\ref{fig:m67}) lie below the commonly adopted threshold of $\mathrm{RUWE}=1.4$. A selection using $\mathrm{RUWE}<1.4$ would therefore retain many systems whose CMD positions indicate appreciable companion light. Their preferentially larger inferred values of $q$ provide a model-based diagnostic that complements RUWE.

The lower panels of Figure~\ref{fig:m67hist} show the inferred metallicity and reddening distributions for the likely single-star and unresolved-binary subsamples. For the likely single stars, the mean metallicity is $\mathrm{[Fe/H]}=0.003$, with a standard deviation of $0.096$~dex, in excellent agreement with the cluster metallicity of $\mathrm{[Fe/H]}=+0.00\pm0.01$ adopted by \citet{An2007}. Their mean reddening is $E(B-V)=0.030$, with a standard deviation of $0.013$~mag, slightly below the value of $E(B-V)=0.041\pm0.004$ reported by \citet{An2007}. By contrast, the likely binaries have a mean metallicity of $\mathrm{[Fe/H]}=-0.14$ and a substantially larger standard deviation of $0.26$~dex. Their mean reddening is $E(B-V)=0.057$, with a standard deviation of $0.030$~mag. Thus, the high-$q$ subsample shows both systematic offsets and increased scatter in the inferred metallicities and reddenings. This increased susceptibility likely reflects residual degeneracies among the fitted model parameters.

Figure~\ref{fig:m44hist} presents the corresponding diagnostics for M44. The same qualitative behavior is recovered: stars associated with the elevated binary sequence are preferentially assigned larger mass ratios, while most of the high-$q$ candidates remain below $\mathrm{RUWE}=1.4$. For the likely single stars, the inferred metallicities have a mean of $\mathrm{[Fe/H]}=+0.12$ and a standard deviation of $0.11$~dex, in good agreement with the cluster metallicity of $\mathrm{[Fe/H]}=+0.14\pm0.02$ adopted by \citet{An2007}. The corresponding reddening estimates have a mean of $E(B-V)=0.009$ and a standard deviation of $0.015$~mag, also consistent with the value of $E(B-V)=0.006\pm0.002$ reported by \citet{An2007}. The likely binaries instead have a mean metallicity of $\mathrm{[Fe/H]}=-0.10$ with a substantially larger standard deviation of $0.22$~dex, together with a mean reddening of $E(B-V)=0.029$ and a dispersion of $0.036$~mag. As in M67, the high-$q$ population therefore shows both systematic offsets and increased scatter in the inferred stellar parameters.

The consistent behavior of M67 and M44 supports the use of $q<0.4$ as a practical criterion for constructing samples with more reliable metallicity and reddening estimates. This division should not be interpreted as a physical separation between single and binary stars, since companions with sufficiently small mass ratios contribute little to the observed flux and remain difficult to distinguish from single stars. Rather, the cluster tests show that $q\simeq0.4$ provides a useful operational boundary above which unresolved companion flux and the associated parameter degeneracies become increasingly important. The cluster results therefore motivate both the $q<0.4$ criterion and the $4.0<M_{G,0}\leq7.2$ magnitude range adopted for the subsequent field-star analysis.

\section{Level 2: Spectrophotometric Calibration with Gaia XP}\label{sec:level2}

The Level~1 calibration is based primarily on broadband photometric constraints and therefore establishes the large-scale SED behavior of the stellar models. Gaia XP provides substantially finer wavelength sampling, making it possible to identify residual structure that is not resolved by the broadband calibration. The Level~1 models are therefore evaluated against Gaia XP spectrophotometry using stars with external spectroscopic estimates of $\teff$ and [Fe/H]. The resulting residuals are characterized as functions of wavelength, $\teff$, and [Fe/H], and are used to construct the spectrophotometric corrections that define the Level~2 models.

\subsection{Residuals in the Level 1 Models}

\begin{figure*}
\centering
\begin{subfigure}{\textwidth}
    \centering
    \includegraphics[width=\textwidth]{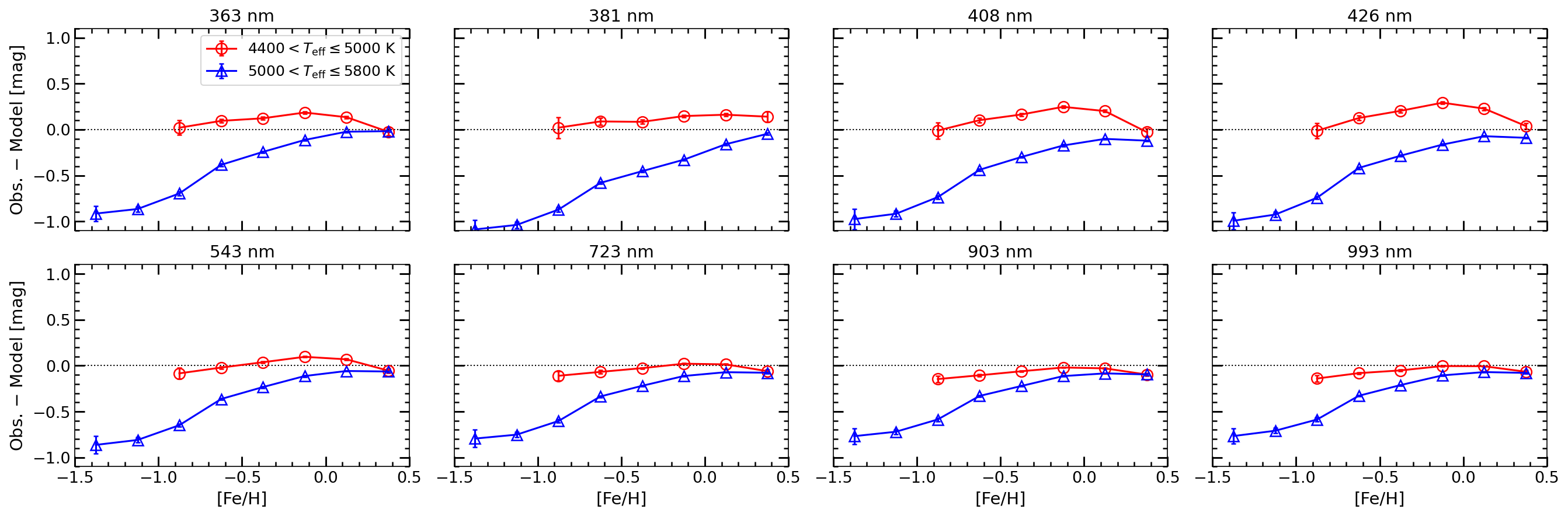}
    \caption{XP $\cap$ GALAH}
\end{subfigure}
\vspace{1em}
\begin{subfigure}{\textwidth}
    \centering
    \includegraphics[width=\textwidth]{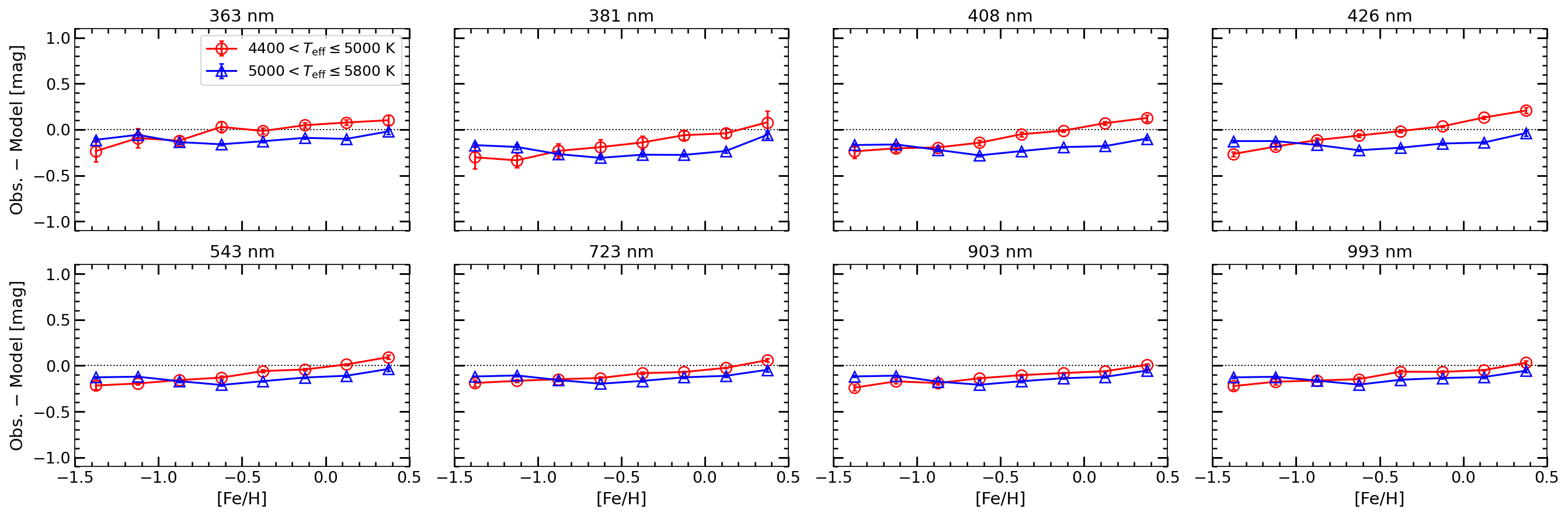}
    \caption{XP $\cap$ SDSS}
\end{subfigure}
\caption{Magnitude residuals, defined as observed minus model magnitudes, relative to the Level~1 models as a function of spectroscopic [Fe/H] at representative XP wavelengths. The top and bottom panels show the GALAH and SDSS samples, respectively, in two spectroscopic $\teff$ intervals: $4400<\teff\leq5000$~K and $5000<\teff\leq5800$~K. Symbols indicate median residuals in $0.25$~dex-wide metallicity bins containing at least five stars. The error bars indicate bootstrap estimates of the standard error of the median, computed from $1000$ resamples.}
\label{fig:lev2_residual_feh}
\end{figure*}

\begin{figure*}
\centering
\begin{subfigure}{\textwidth}
    \centering
    \includegraphics[width=\textwidth]{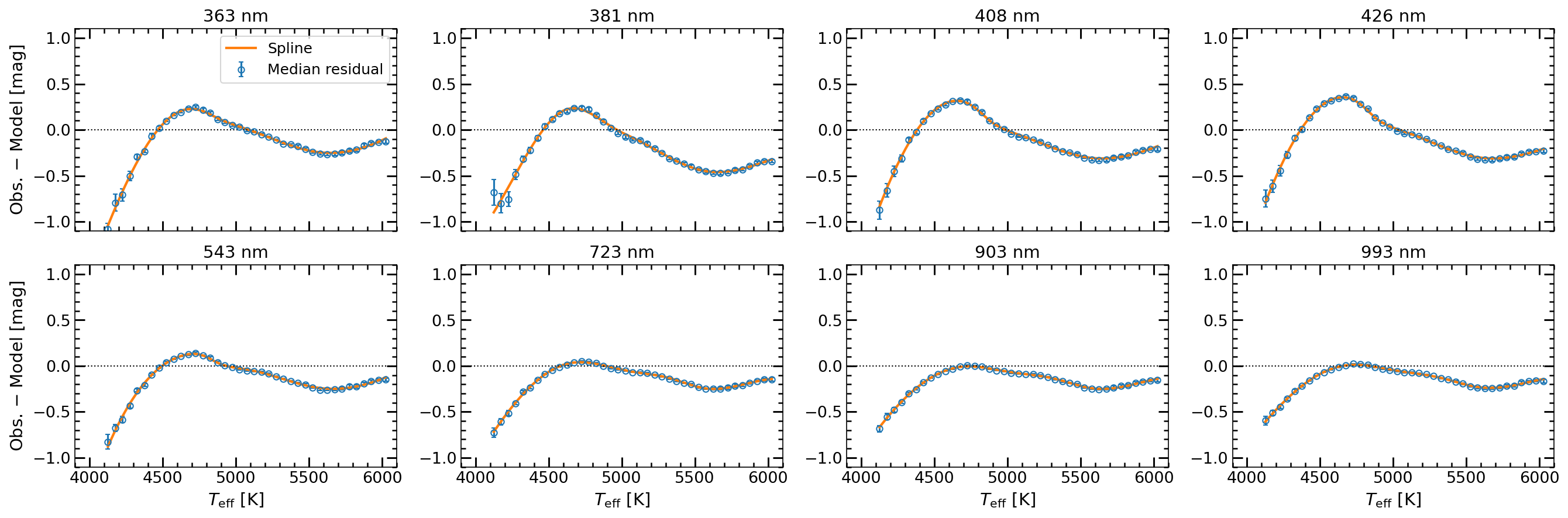}
    \caption{XP $\cap$ GALAH}
\end{subfigure}
\vspace{1em}
\begin{subfigure}{\textwidth}
    \centering
    \includegraphics[width=\textwidth]{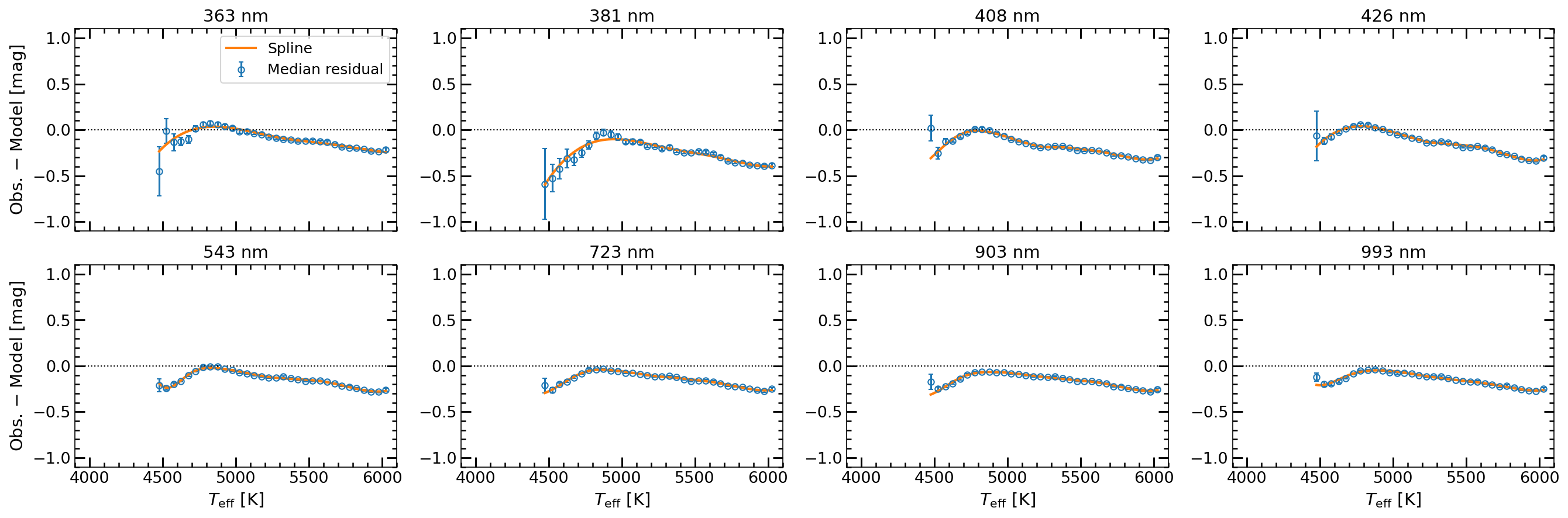}
    \caption{XP $\cap$ SDSS}
\end{subfigure}
\caption{Magnitude residuals relative to the Level~1 models as a function of spectroscopic $\teff$ at representative XP wavelengths. The top and bottom panels show the GALAH and SDSS samples, respectively. Circles indicate median residuals computed in overlapping $150$~K-wide $\teff$ windows, stepped by $50$~K and plotted at the window centers. The error bars indicate bootstrap estimates of the standard error of the median, computed from $1000$ resamples. The orange curves show weighted cubic smoothing-spline fits to the median residuals.}
\label{fig:lev2_residual_teff}
\end{figure*}

\begin{figure}
\centering
\begin{subfigure}{\columnwidth}
    \centering
    \includegraphics[width=\columnwidth]{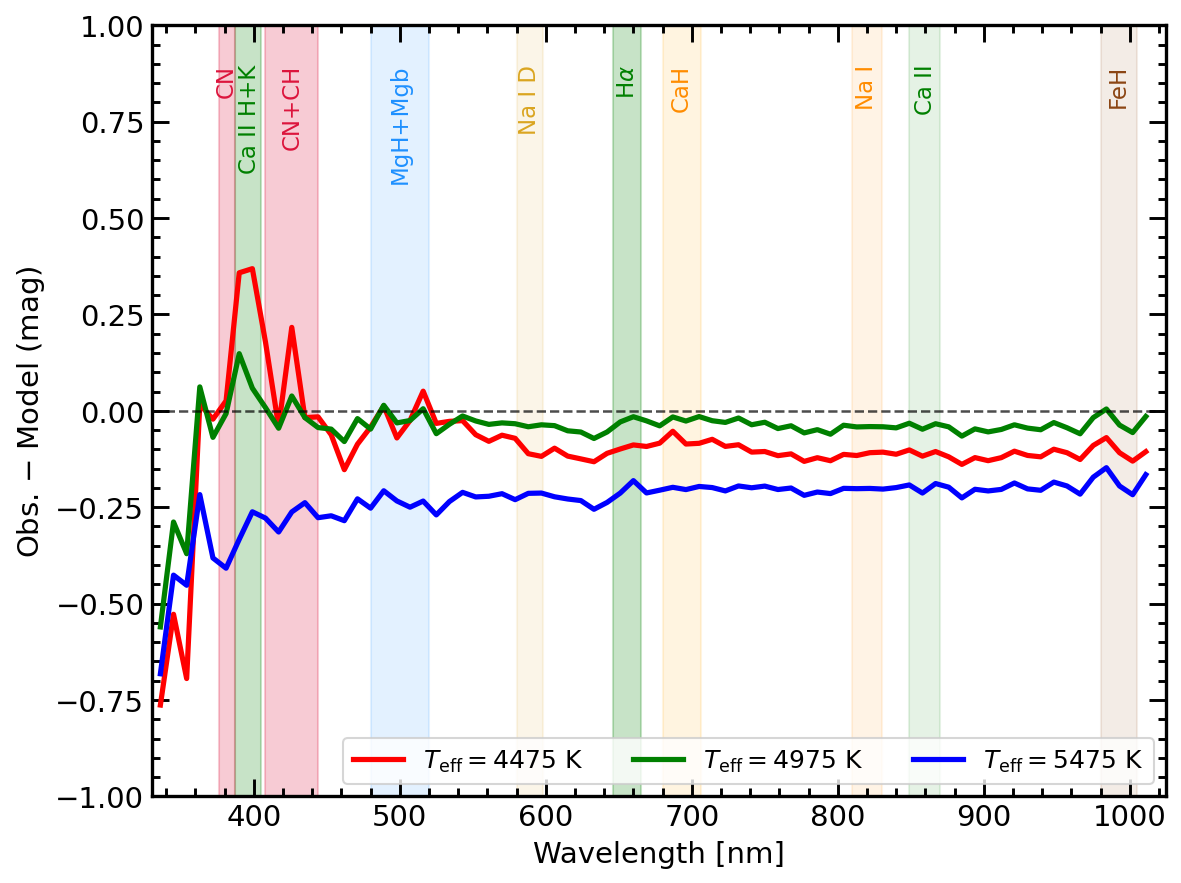}
    \caption{XP $\cap$ GALAH}
\end{subfigure}
\vspace{1em}
\begin{subfigure}{\columnwidth}
    \centering
    \includegraphics[width=\columnwidth]{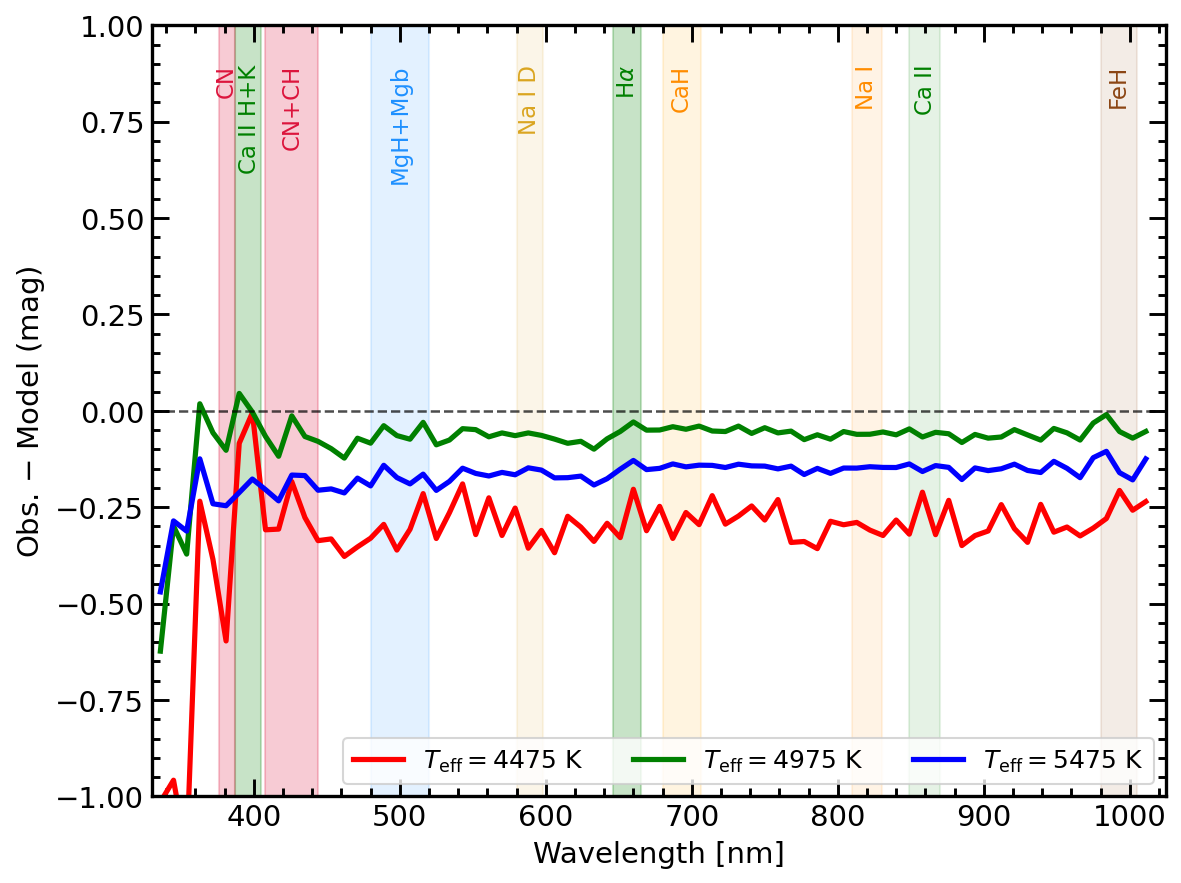}
    \caption{XP $\cap$ SDSS}
\end{subfigure}
\caption{Magnitude residuals relative to the Level~1 models as a function of wavelength at three representative spectroscopic temperatures. The curves show the spline fits from Figure~\ref{fig:lev2_residual_teff}, evaluated at $\teff=4475$, $4975$, and $5475$~K. Channels below $360$~nm are included for this diagnostic comparison but excluded from the stellar-parameter inference. Approximate wavelength regions containing several prominent absorption features are indicated by the vertical bands.}
\label{fig:lev2_corr}
\end{figure}

To evaluate the Level~1 models against Gaia XP spectrophotometry, we select stars from the XP $\cap$ GALAH and XP $\cap$ SDSS samples using the spectroscopic and astrometric quality criteria described in Section~\ref{sec:spec_sample}. We further restrict both samples to the absolute-magnitude range over which the adopted main-sequence models yield reliable solutions in the cluster tests ($4.0<M_{G,0}\leq7.2$). For this initial sample selection, $M_{G,0}$ is calculated using $\ebv$ estimates based on the dust map of \citet{Schlegel1998} for GALAH and the adopted 3D-map estimates for SDSS.

To prevent the densely populated near-solar-metallicity regime from dominating the comparison, metallicity- and temperature-stratified reference samples are constructed for both XP $\cap$ GALAH and XP $\cap$ SDSS samples. In each sample, stars are divided into $0.1$~dex-wide bins in spectroscopic [Fe/H] and $100$~K-wide bins in spectroscopic $\teff$, and up to $80$ stars are randomly selected from each bin. This procedure retains nearly all stars at $[\mathrm{Fe/H}]<-0.6$ while reducing the representation of the much larger population at higher metallicity, thereby preserving coverage across the metallicity and temperature ranges. The resulting reference samples contain $15{,}716$ GALAH stars and $21{,}456$ SDSS stars, all with XP spectra.

For the residual analysis, we begin with stars having successful Bayesian fits. We require posterior metallicity uncertainties below $0.3$~dex and reduced $\chi^2<3$ in the original fits, then select likely single stars with inferred $q<0.4$ to exclude systems with appreciable modeled companion contributions. For each selected star, we evaluate the Level~1 model at the spectroscopic $\teff$ and [Fe/H], adopt the Gaia parallax, and fix $q=0$. We use the reddening estimate from the Bayesian fit, which is constrained by the adopted 3D extinction map, and require $\ebv<0.1$ in all comparisons to reduce sensitivity to uncertainties in the reddening correction.

Figure~\ref{fig:lev2_residual_feh} shows the magnitude residuals relative to the Level~1 models as a function of spectroscopic [Fe/H] at representative XP wavelengths. The comparison is shown separately for GALAH and SDSS in two spectroscopic $\teff$ intervals: $4400<\teff\leq5000$~K and $5000<\teff\leq5800$~K. For the XP $\cap$ GALAH sample, the two $\teff$ bins show similar residuals near solar metallicity but diverge toward lower metallicities, where the warmer stars exhibit more pronounced metallicity-dependent structure. The cooler GALAH stars show weaker metallicity dependence, although offsets from the models remain. The XP $\cap$ SDSS sample likewise exhibits relatively weak metallicity dependence, with closer agreement between the two $\teff$ bins. These differences suggest that part of the apparent metallicity dependence, particularly in GALAH, may reflect $\teff$-dependent structure in the model residuals. This motivates testing whether wavelength- and $\teff$-dependent corrections, without an explicit [Fe/H] term, can reduce the metallicity-dependent residuals.

To examine the $\teff$ dependence suggested by these comparisons, Figure~\ref{fig:lev2_residual_teff} shows median residuals computed in overlapping $150$~K-wide windows stepped by $50$~K. The XP $\cap$ GALAH sample exhibits pronounced, coherent structure across the sampled wavelengths. At $363$~nm, the residual changes from approximately $-1$~mag at $\teff\approx4100$~K to about $+0.2$~mag at $\teff\approx4700$~K, before declining again toward higher temperatures. Similar patterns appear at longer wavelengths, generally with smaller amplitudes. Over the $\teff$ range of approximately $4500$--$6000$~K covered by both samples, the XP $\cap$ SDSS sample shows weaker $\teff$-dependent variation, with peak-to-peak amplitudes at $408$--$426$~nm approximately half those in GALAH. At longer wavelengths, the amplitudes are more comparable. The weaker residual variation in SDSS may partly reflect its limited coverage of the coolest stars, where the GALAH residuals are largest. Together, these comparisons establish $\teff$ dependence as a central property of the residual structure.

To distinguish broad flux offsets from localized spectral structure, Figure~\ref{fig:lev2_corr} shows the wavelength dependence of the residuals evaluated at three representative spectroscopic $\teff$. For this diagnostic comparison, we also show residuals at XP channels below $360$~nm, at $633$ and $642$~nm near the BP/RP transition, and at the long-wavelength end of the XP range ($1011$ and $1020$~nm). These channels are excluded from the parameter inference because of their comparatively large uncertainties or systematic errors (Section~\ref{sec:xp}). In both samples, the residuals at $\teff=4975$~K remain relatively close to zero over most of the XP range, whereas those at $\teff=4475$ and $5475$~K exhibit broad negative offsets. Superposed on these broad offsets are localized departures near wavelength regions containing prominent blue absorption features, particularly the Ca~II H and K lines and the CN and CH bands, suggesting additional mismatches in the blended spectral features. The residuals contain both an overall flux-level mismatch and additional wavelength-dependent structure. A single normalization adjustment therefore cannot account for both components simultaneously.

A plausible contributor to this behavior is a mismatch between the $\teff$ scale implicit in the Level~1 models and the spectroscopic $\teff$ scales. For a main-sequence star, such a mismatch would affect the predicted SED shape and absorption strengths, as well as the luminosity associated with a given $\teff$, and could therefore contribute to both components of the residuals. Differences between the GALAH and SDSS $\teff$ scales may partly explain their different residual patterns. Systematic differences in spectroscopic metallicity scales may also affect the comparisons; for example, \citet{Nandakumar2022} report a difference between the metallicity scales of GALAH DR3 and APOGEE DR16. Other possible contributions include abundance variations not represented by the prescribed $[\mathrm{Fe/H}]$--$[\alpha/\mathrm{Fe}]$ relation in our model grid and limitations of the model spectra. In addition to uncertainties in the reference spectroscopic parameter scales, systematic errors in the observed XP fluxes \citep[e.g.,][]{Huang2024,Ye2025} may contribute to the residuals.

Although the relative contributions of these effects are difficult to separate, the coherent residuals show that the Level~1 models do not simultaneously reproduce the XP fluxes and the adopted spectroscopic and parallax constraints. We therefore use the spectroscopic parameters and Gaia parallaxes as reference constraints for the empirical calibration described below. The resulting corrections are designed to absorb systematic differences arising from both the model predictions and the reference data.

\subsection{Derivation and Assessment of the Level~2 Spectrophotometric Corrections}

The coherent temperature-dependent residuals motivate empirical corrections that depend on wavelength and $\teff$. We adopt this form without an explicit metallicity term and assess its effectiveness by repeating the stellar-parameter inference with the corrected models. Comparisons with GALAH and SDSS spectroscopy then quantify the resulting agreement with the spectroscopic stellar parameters.

We derive the Level~2 corrections from the XP $\cap$ GALAH sample, which provides broader temperature coverage at the cool end and higher-resolution spectroscopic parameters than the SDSS sample. We use GALAH stars with $4000<\teff\leq6000$~K and fit a cubic smoothing spline to the median residuals in Figure~\ref{fig:lev2_residual_teff}, weighting by the inverse bootstrap errors and setting the smoothing factor to the number of valid $\teff$ bins. The resulting correction table has valid $\teff$ nodes from 4125 to 6025~K. We linearly interpolate its 76 wavelength samples, spanning 336–1011~nm, onto the full spectral library, holding the nearest endpoint correction constant outside the tabulated temperature and wavelength ranges. The correction includes channels below 360~nm and near the BP/RP transition, although these are excluded from stellar-parameter inference. We convert the magnitude corrections to flux corrections and apply them to the Level~1 spectra, which are then used for Gaia XP inference and the survey-specific Level~3 calibrations described in Section~\ref{sec:level3}.

\begin{figure*}
\centering
\begin{subfigure}{\textwidth}
    \centering
    \includegraphics[height=5cm]{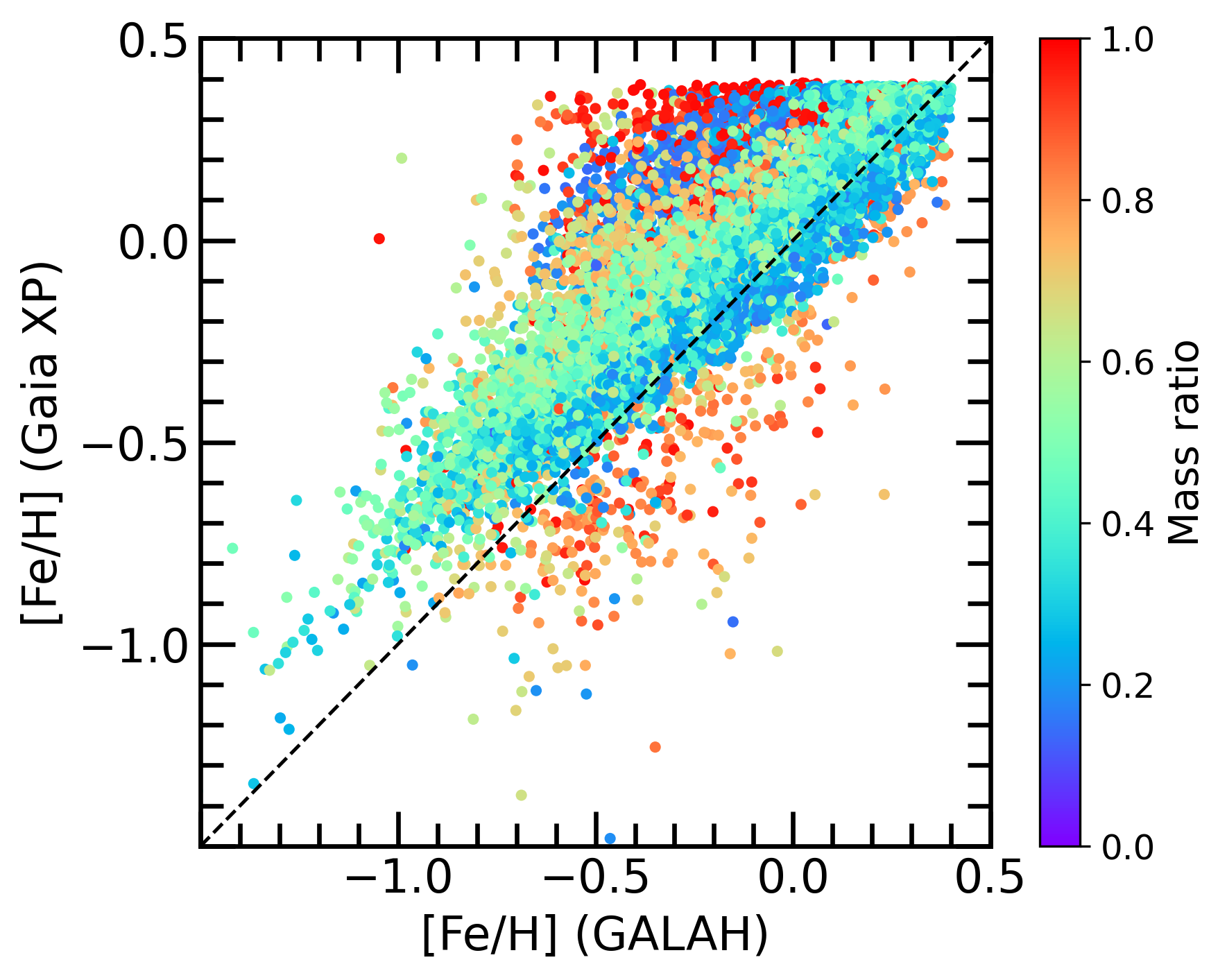}
    \includegraphics[height=5cm]{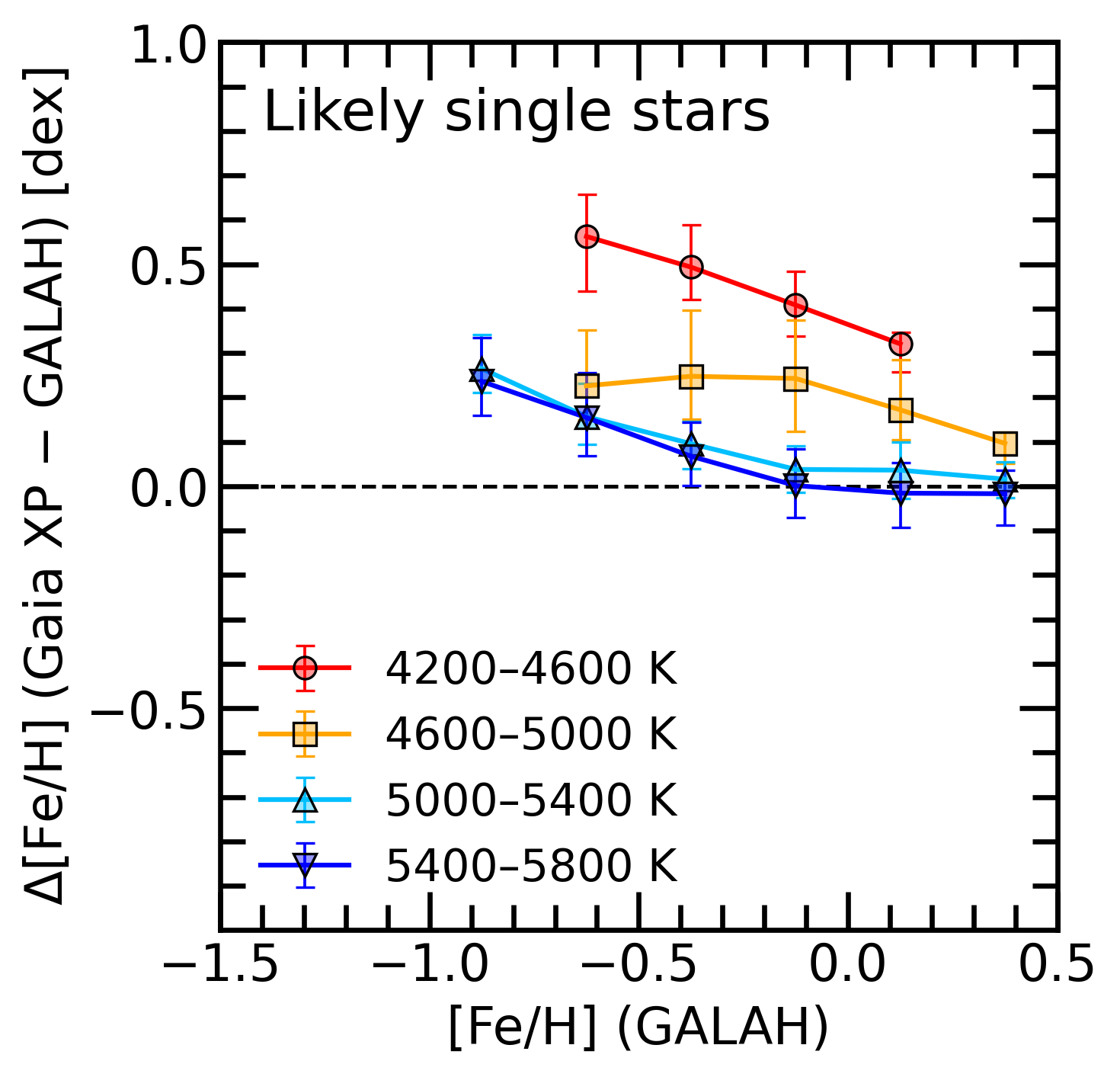}
    \includegraphics[height=5cm]{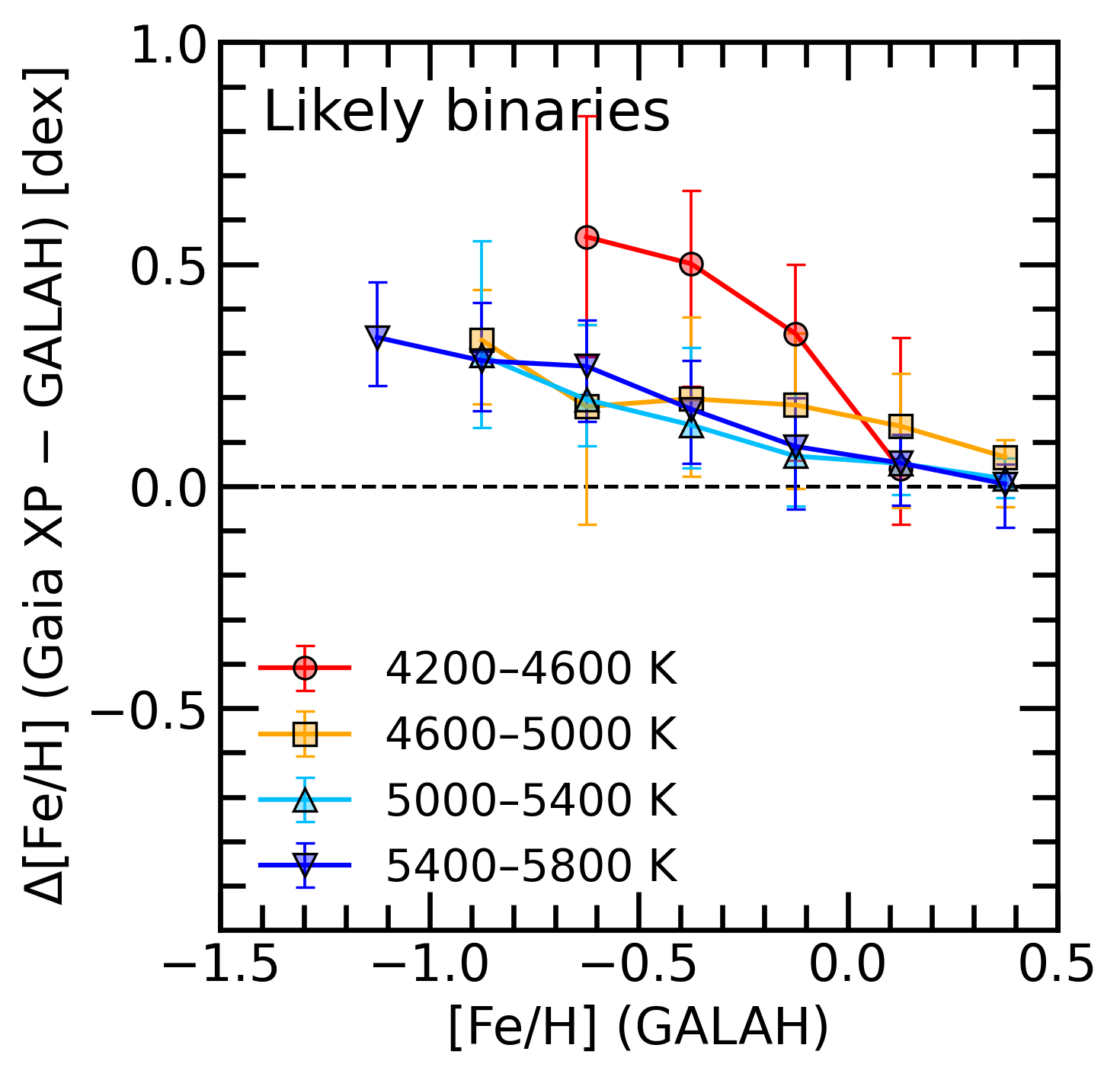}
    \caption{XP $\cap$ GALAH: Level~0}
\end{subfigure}
\vspace{1em}
\begin{subfigure}{\textwidth}
    \centering
    \includegraphics[height=5cm]{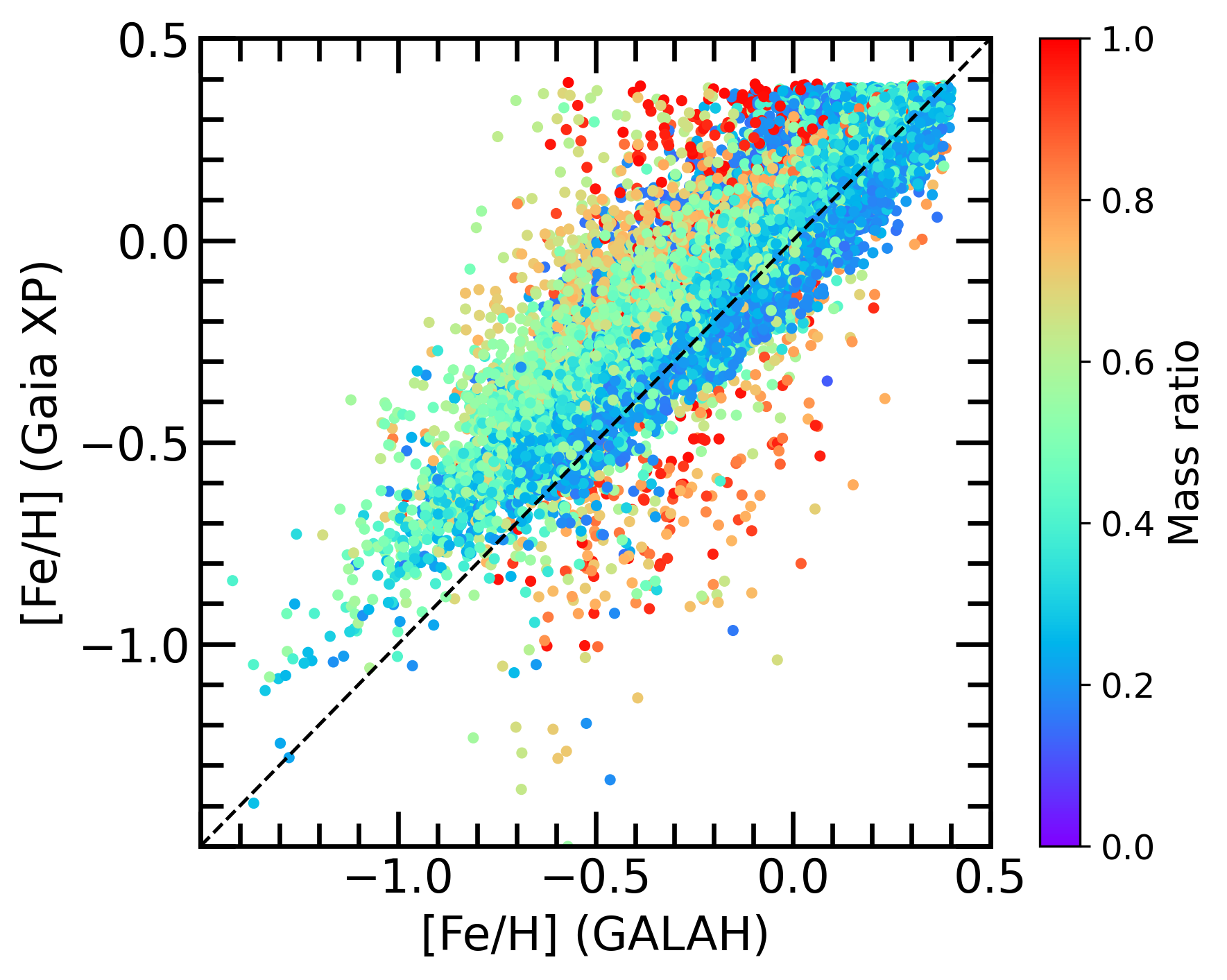}
    \includegraphics[height=5cm]{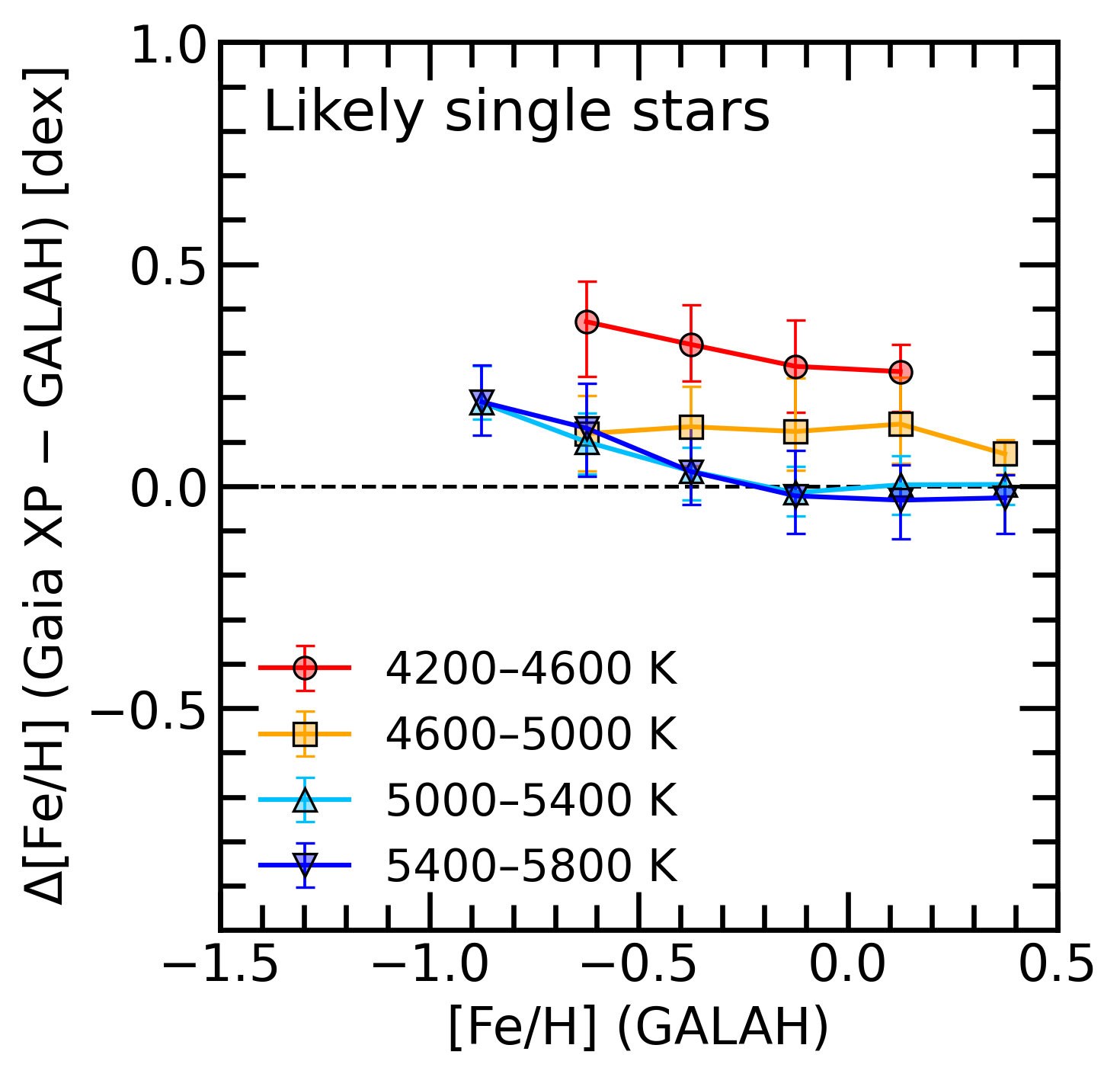}
    \includegraphics[height=5cm]{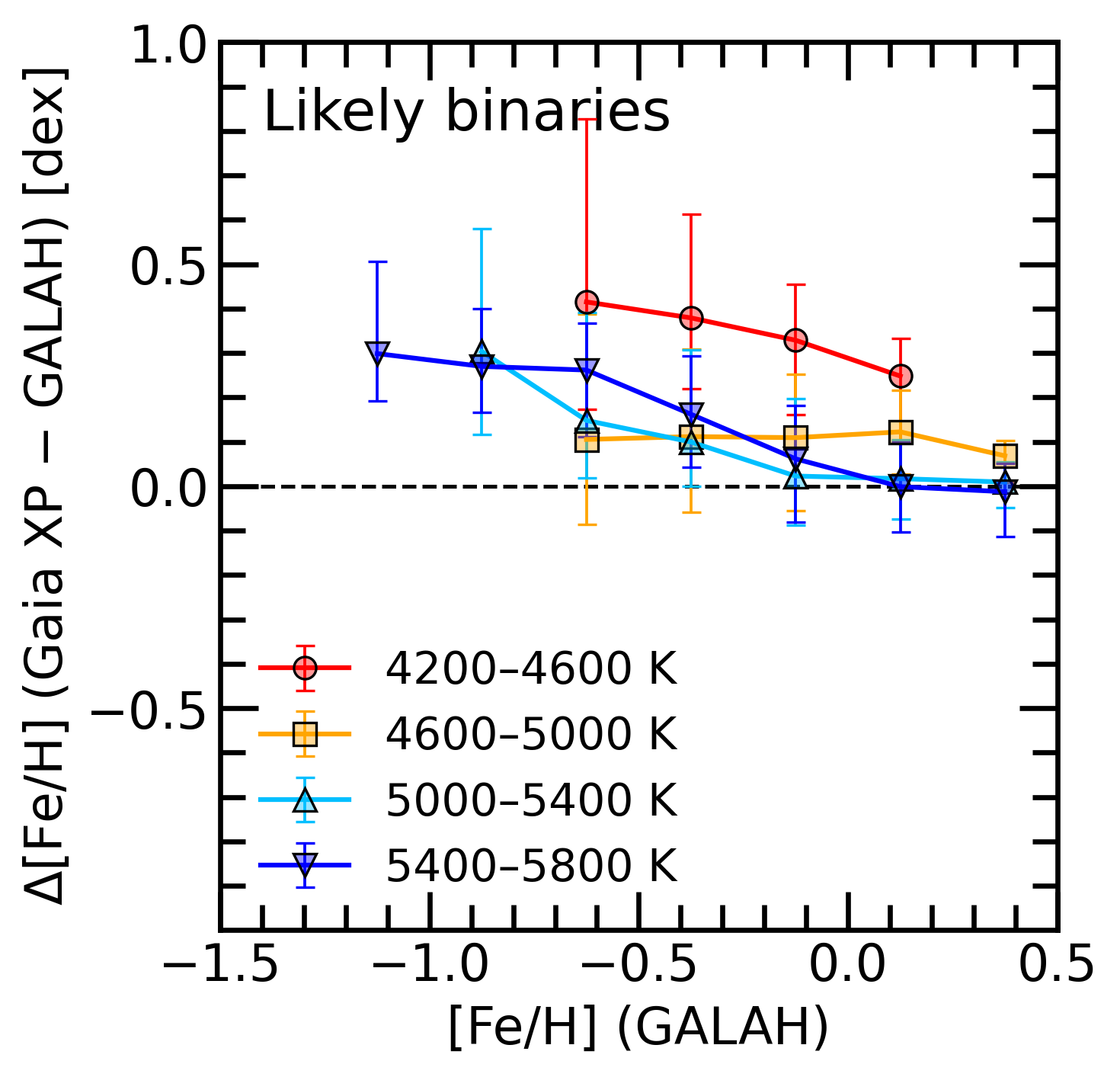}
    \caption{XP $\cap$ GALAH: Level~1}
\end{subfigure}
\vspace{1em}
\begin{subfigure}{\textwidth}
    \centering
    \includegraphics[height=5cm]{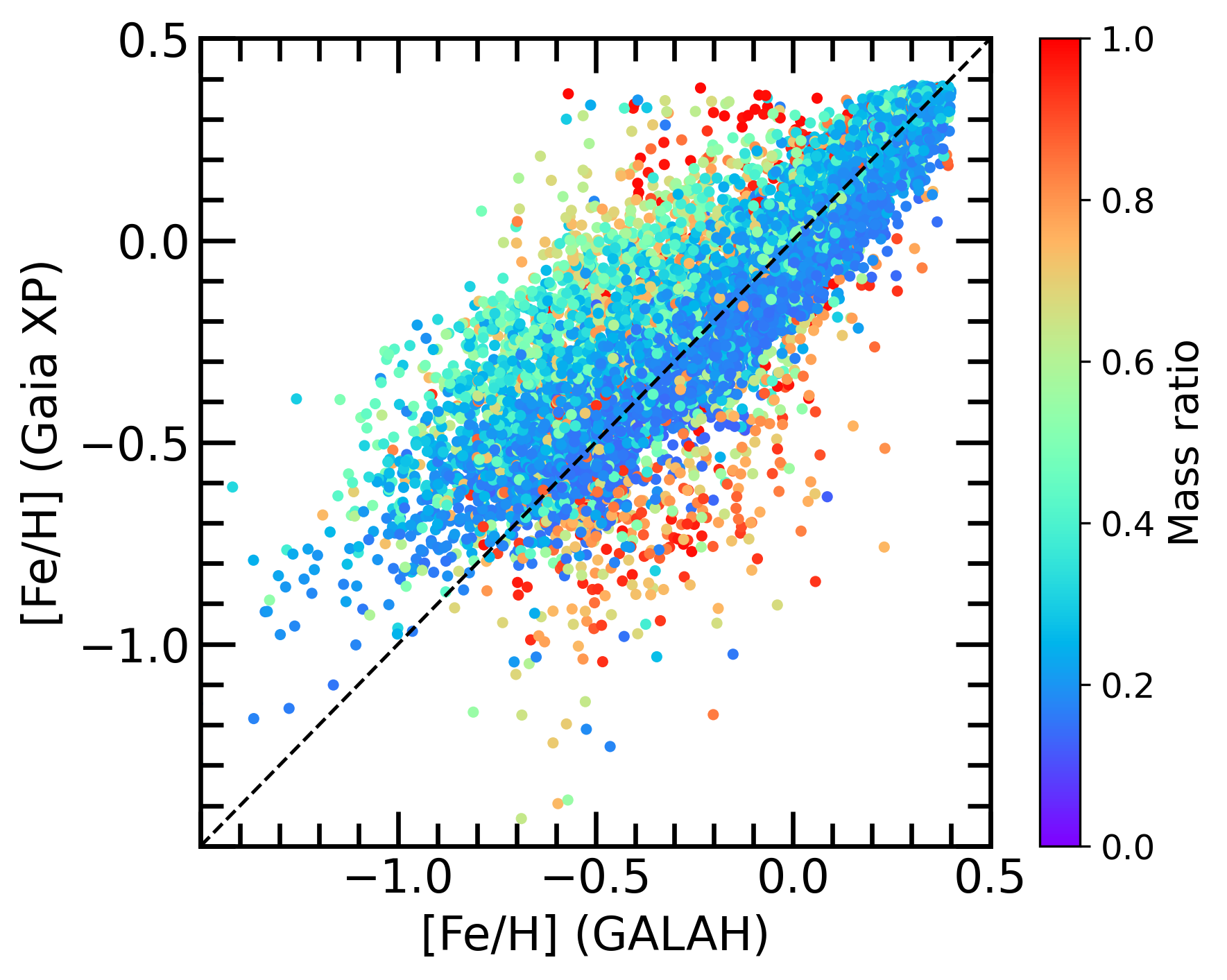}
    \includegraphics[height=5cm]{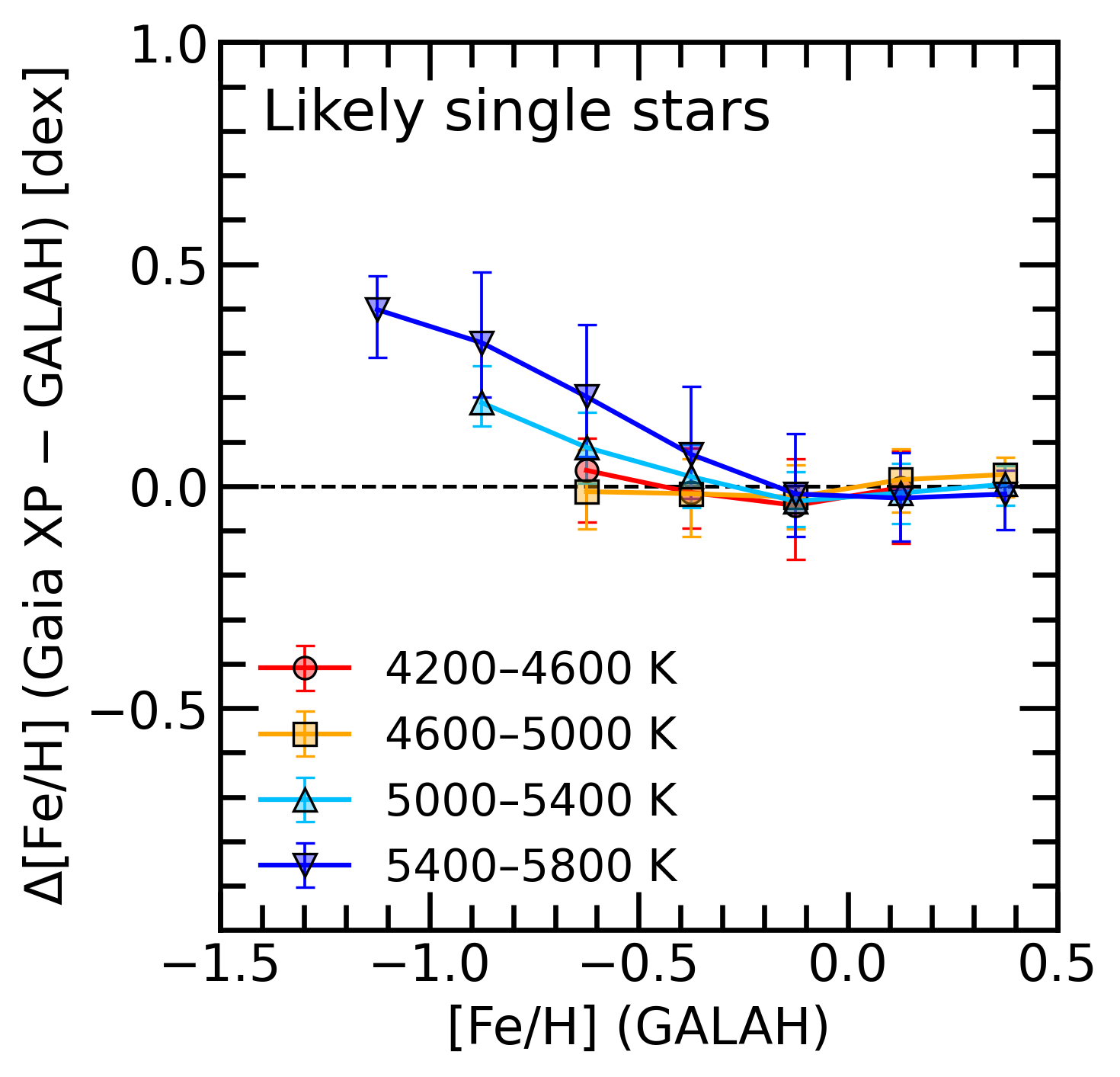}
    \includegraphics[height=5cm]{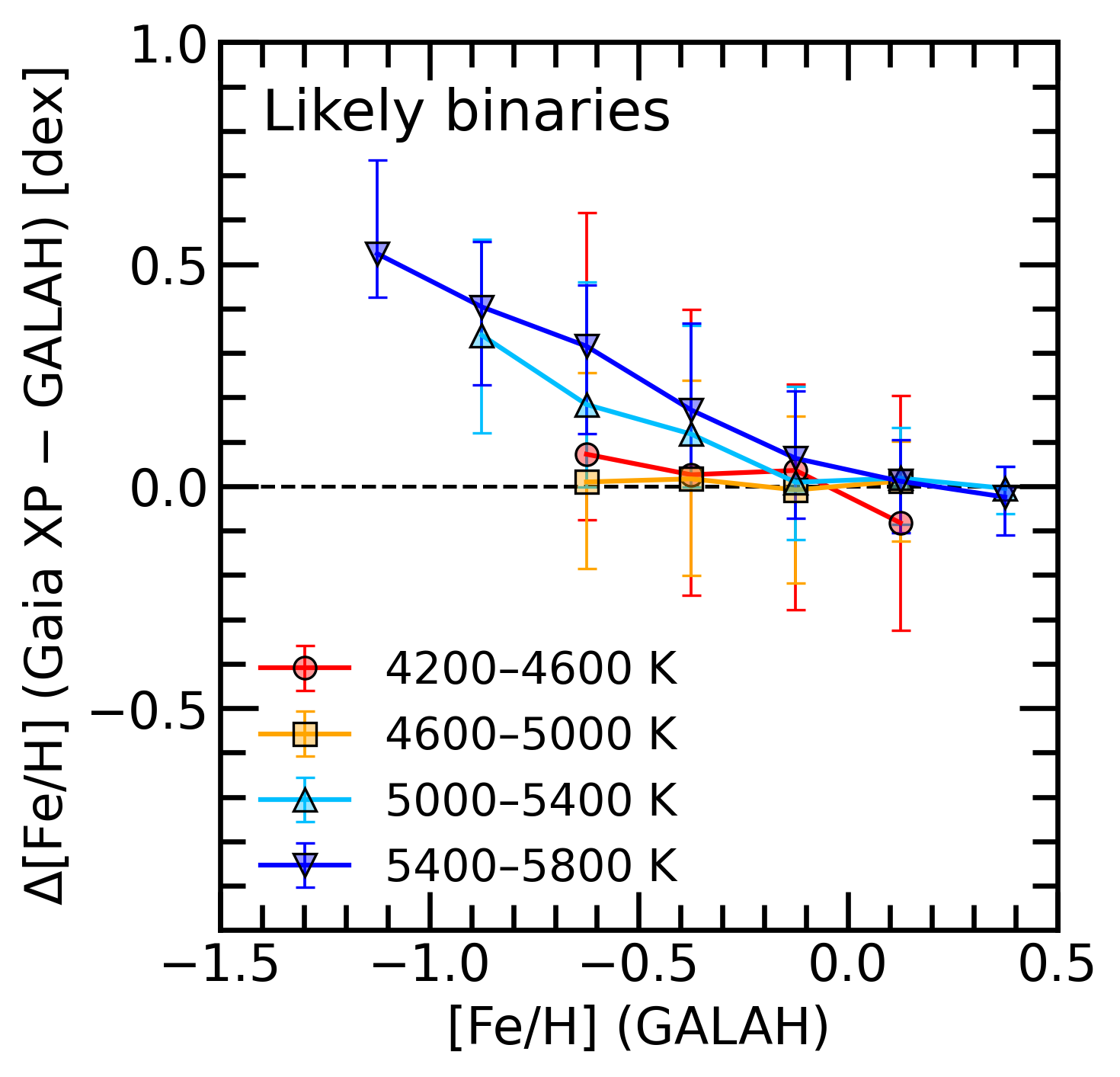}
    \caption{XP $\cap$ GALAH: Level~2}
\end{subfigure}
\caption{Comparison of Gaia XP metallicities with GALAH spectroscopy using the Level~0, Level~1, and Level~2 models, from top to bottom, for selected stars with spectroscopic $4200<\teff\leq5800$~K. Left: inferred metallicities versus spectroscopic metallicities, with points colored by the inferred mass ratio $q$ and a diagonal line indicating equality. Middle and right: metallicity residuals, defined as $\Delta\mathrm{[Fe/H]}=\mathrm{[Fe/H]}_{\rm XP}-\mathrm{[Fe/H]}_{\rm GALAH}$, for likely single stars ($q<0.4$) and likely binaries ($q\geq0.4$), respectively. Different colors and symbols denote the spectroscopic $\teff$ intervals indicated in the legends. Symbols show median residuals in $0.25$~dex metallicity bins, and bars span the 16th--84th percentiles of the residual distribution. Only bins containing at least 20 stars within the corresponding $\teff$ interval and mass-ratio subset are shown. Horizontal dashed lines indicate zero residual.}
\label{fig:lev2_valid_galah}
\end{figure*}

\begin{figure*}
\centering
\begin{subfigure}{\textwidth}
    \centering
    \includegraphics[height=5cm]{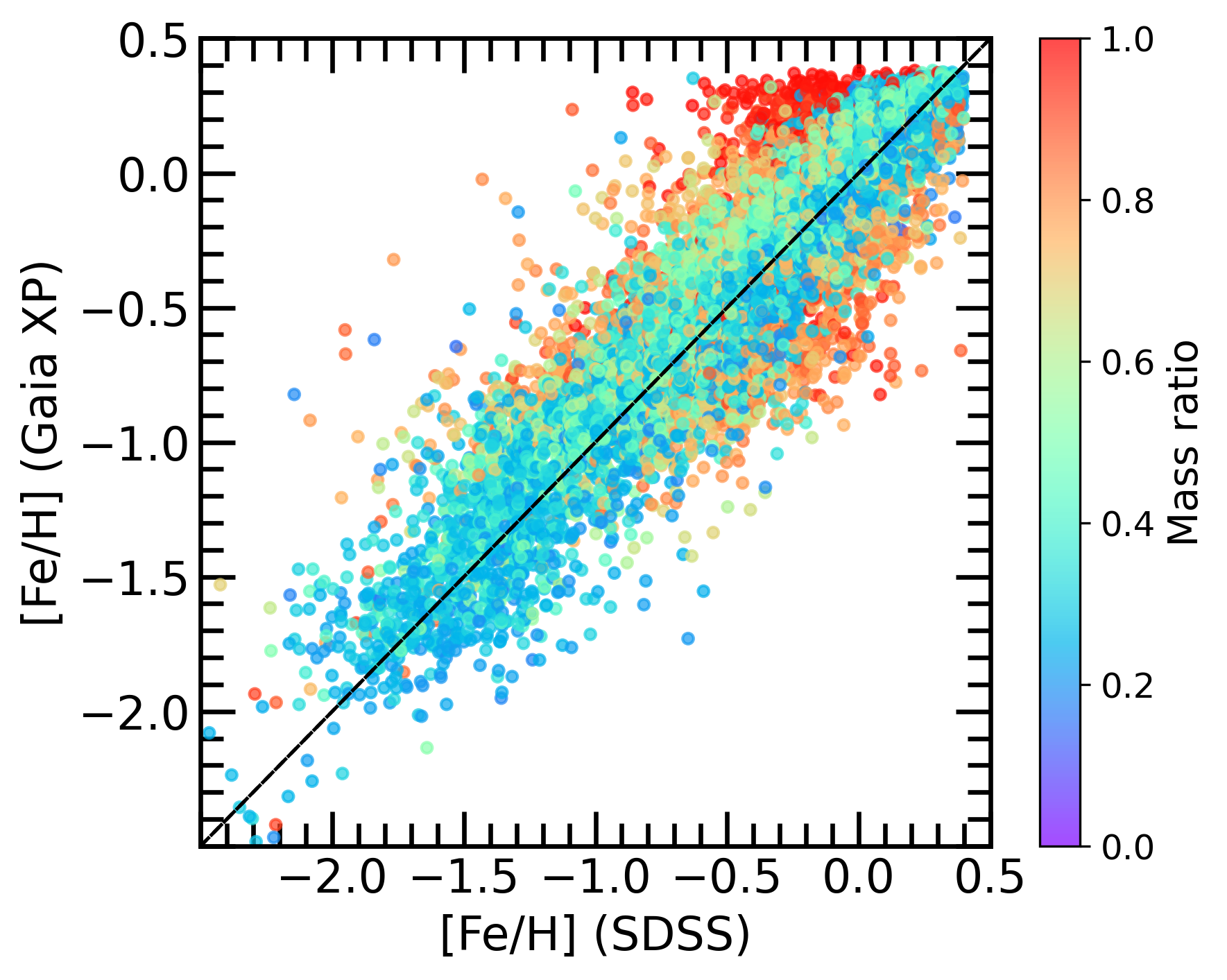}
    \includegraphics[height=5cm]{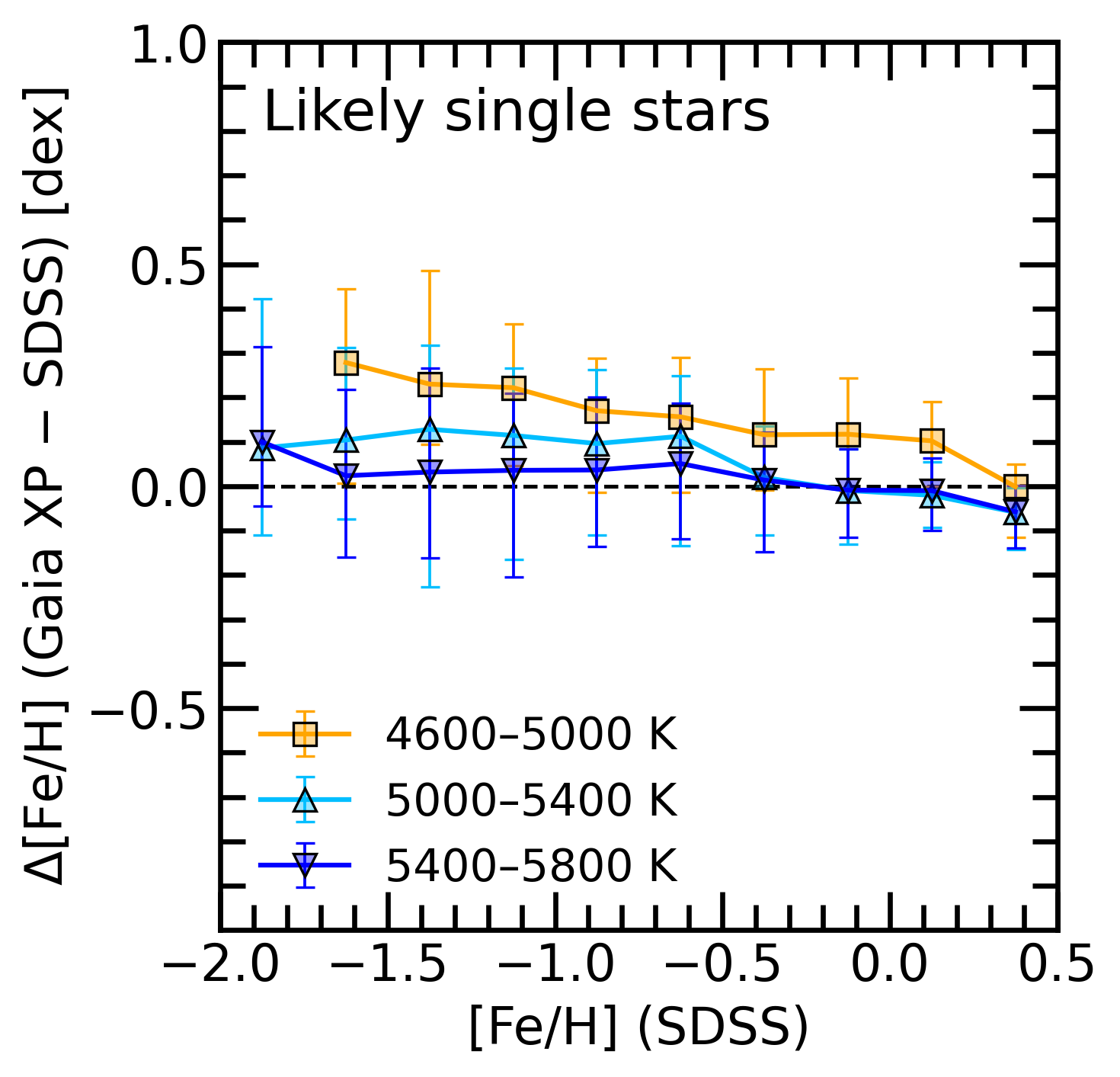}
    \includegraphics[height=5cm]{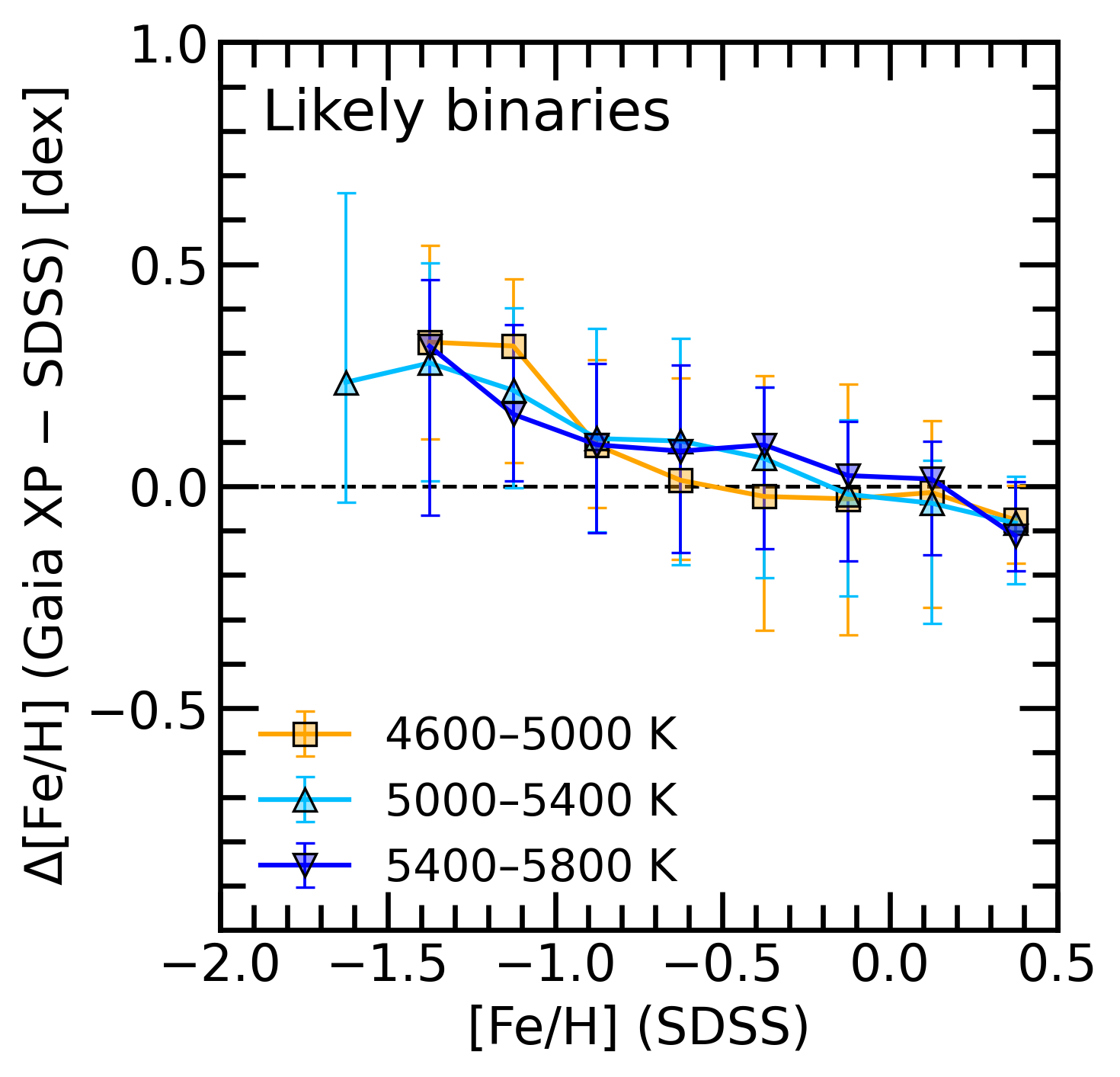}
    \caption{XP $\cap$ SDSS: Level~0}
\end{subfigure}
\vspace{1em}
\begin{subfigure}{\textwidth}
    \centering
    \includegraphics[height=5cm]{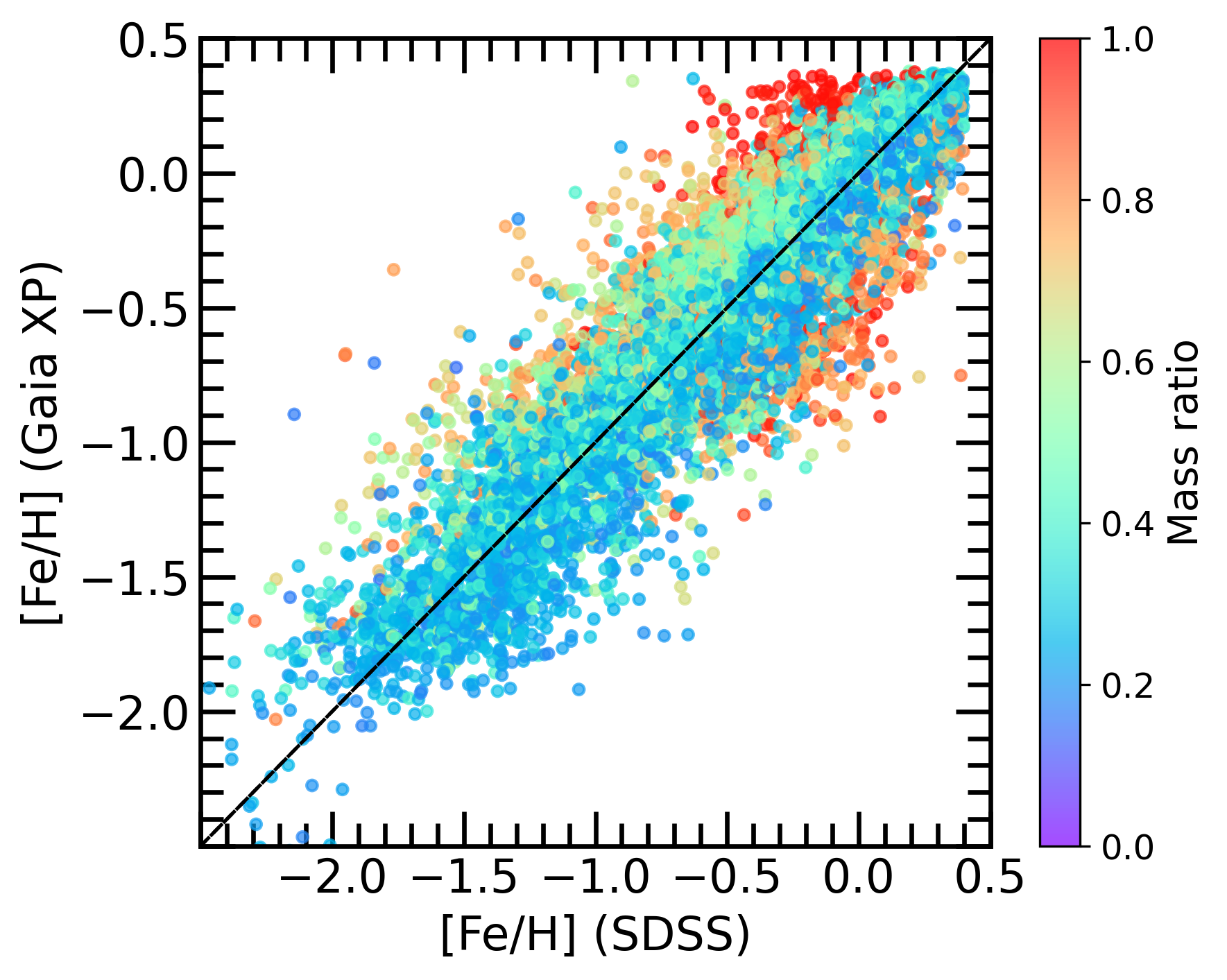}
    \includegraphics[height=5cm]{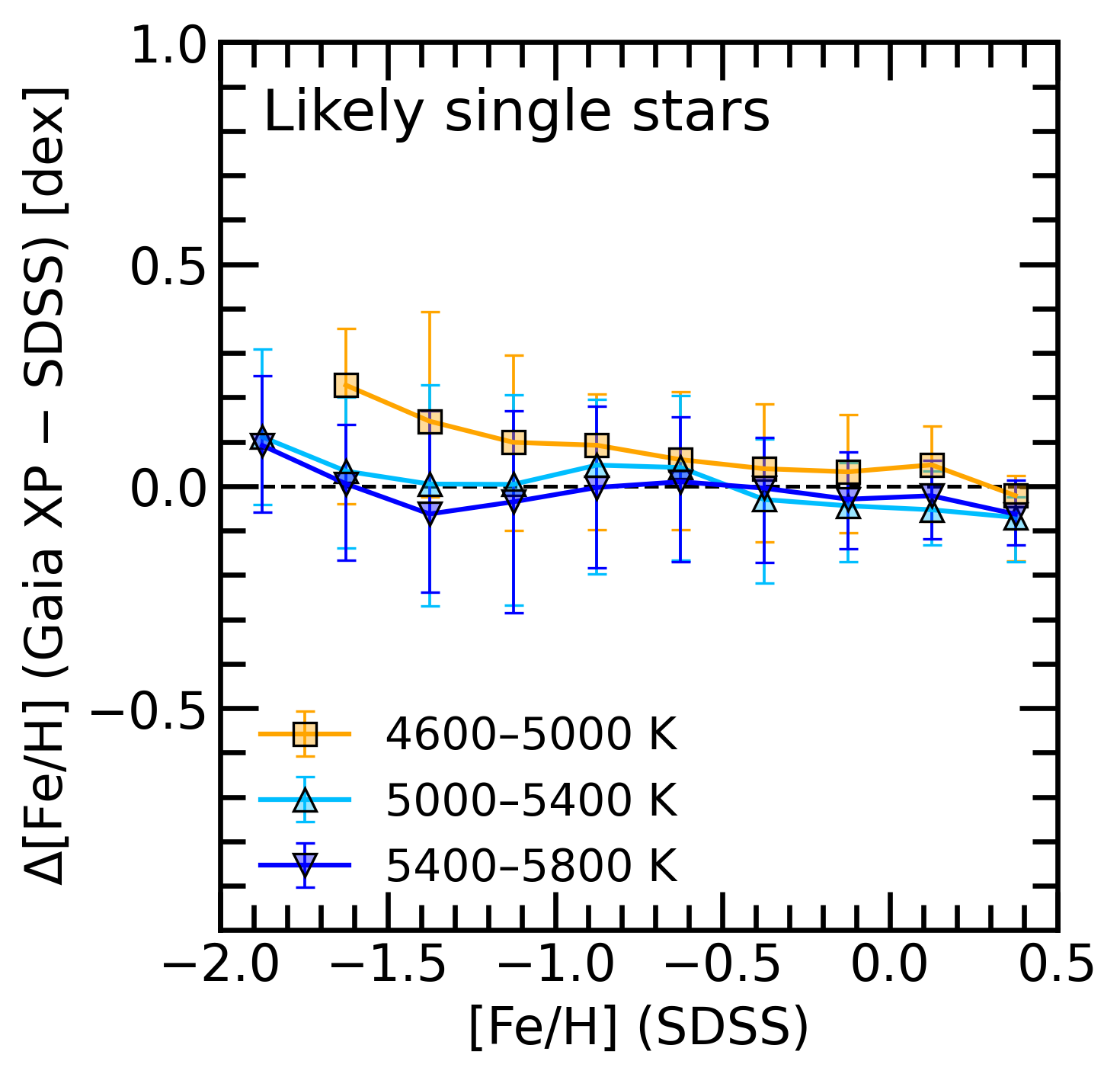}
    \includegraphics[height=5cm]{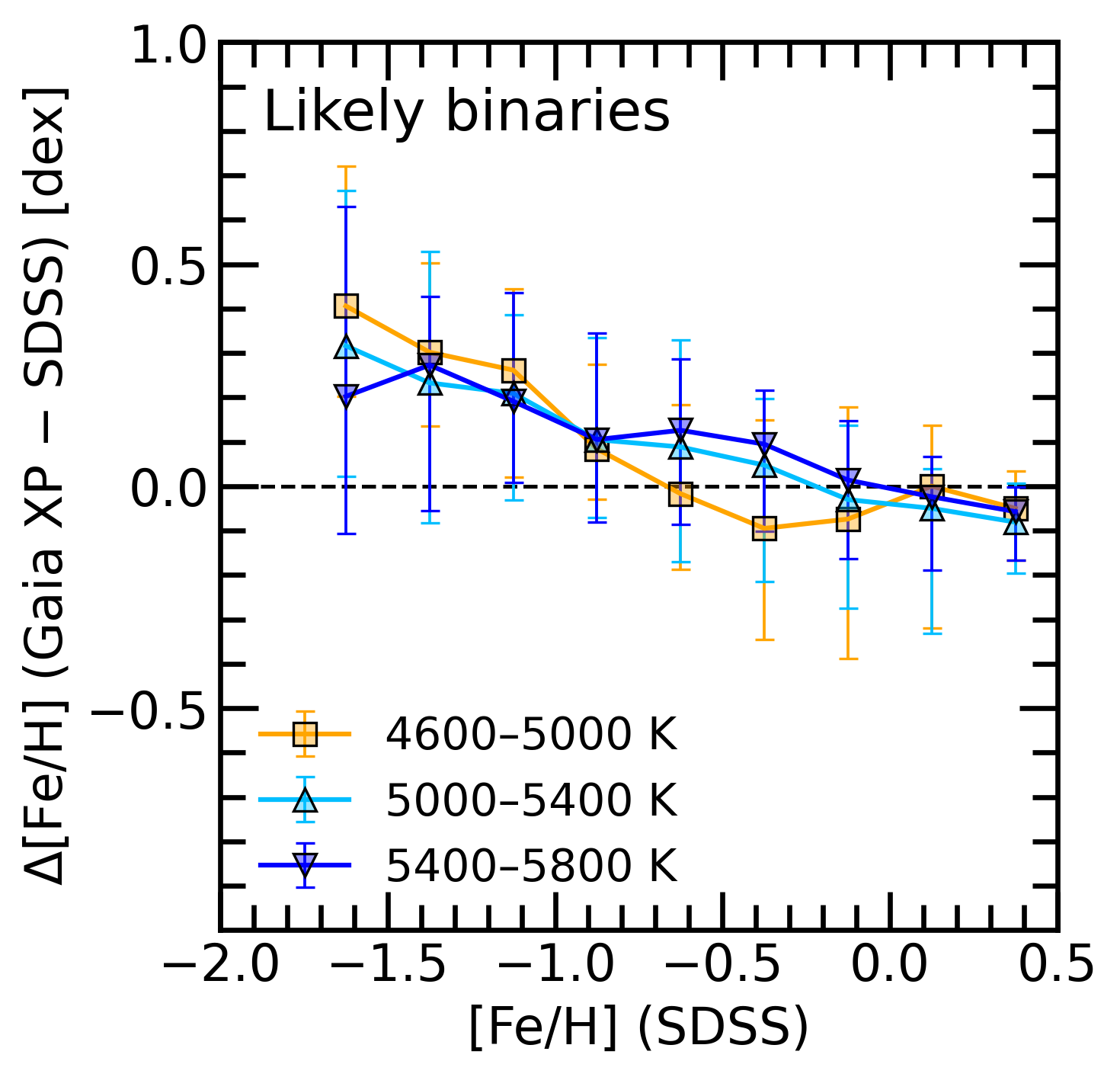}
    \caption{XP $\cap$ SDSS: Level~1}
\end{subfigure}
\vspace{1em}
\begin{subfigure}{\textwidth}
    \centering
    \includegraphics[height=5cm]{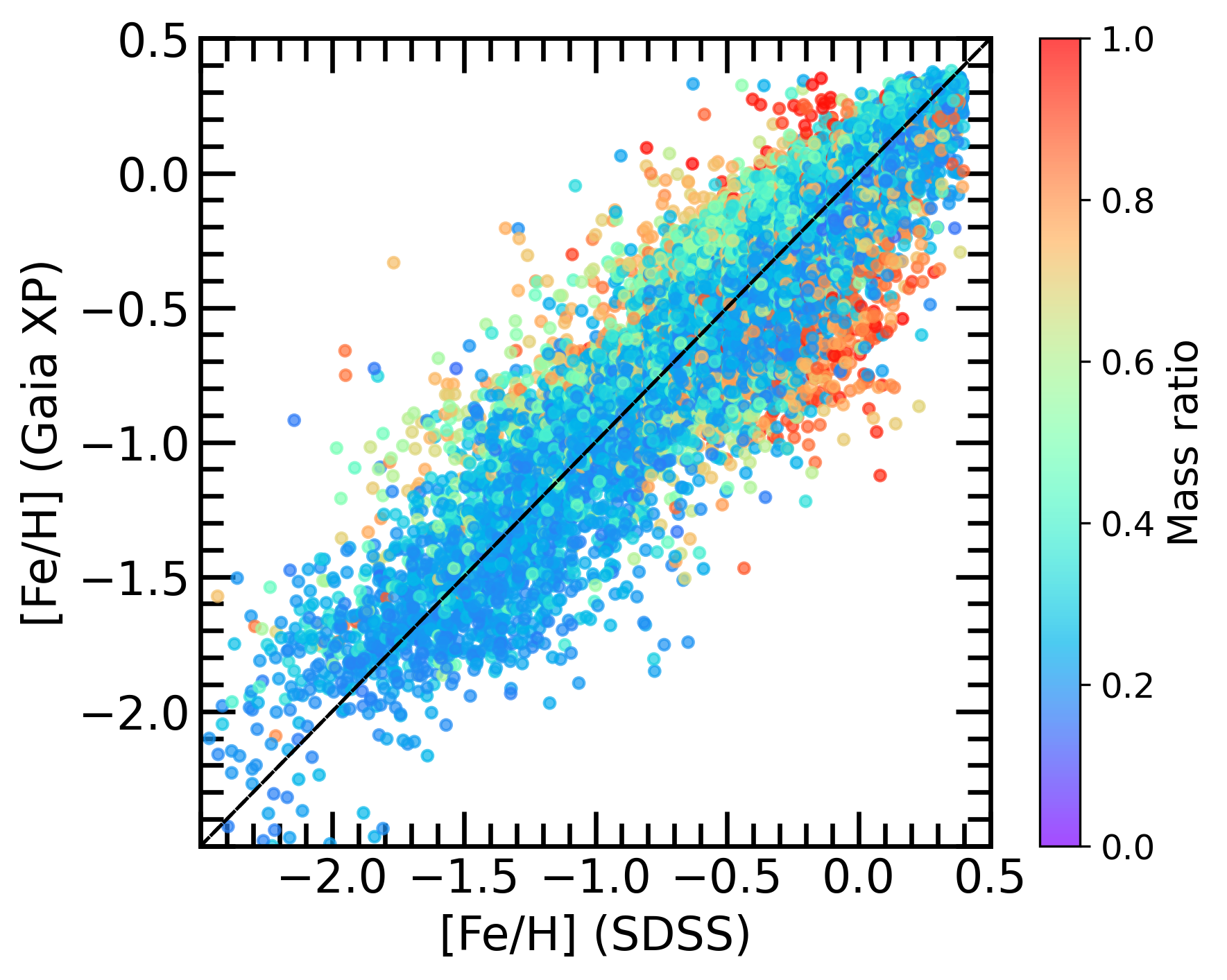}
    \includegraphics[height=5cm]{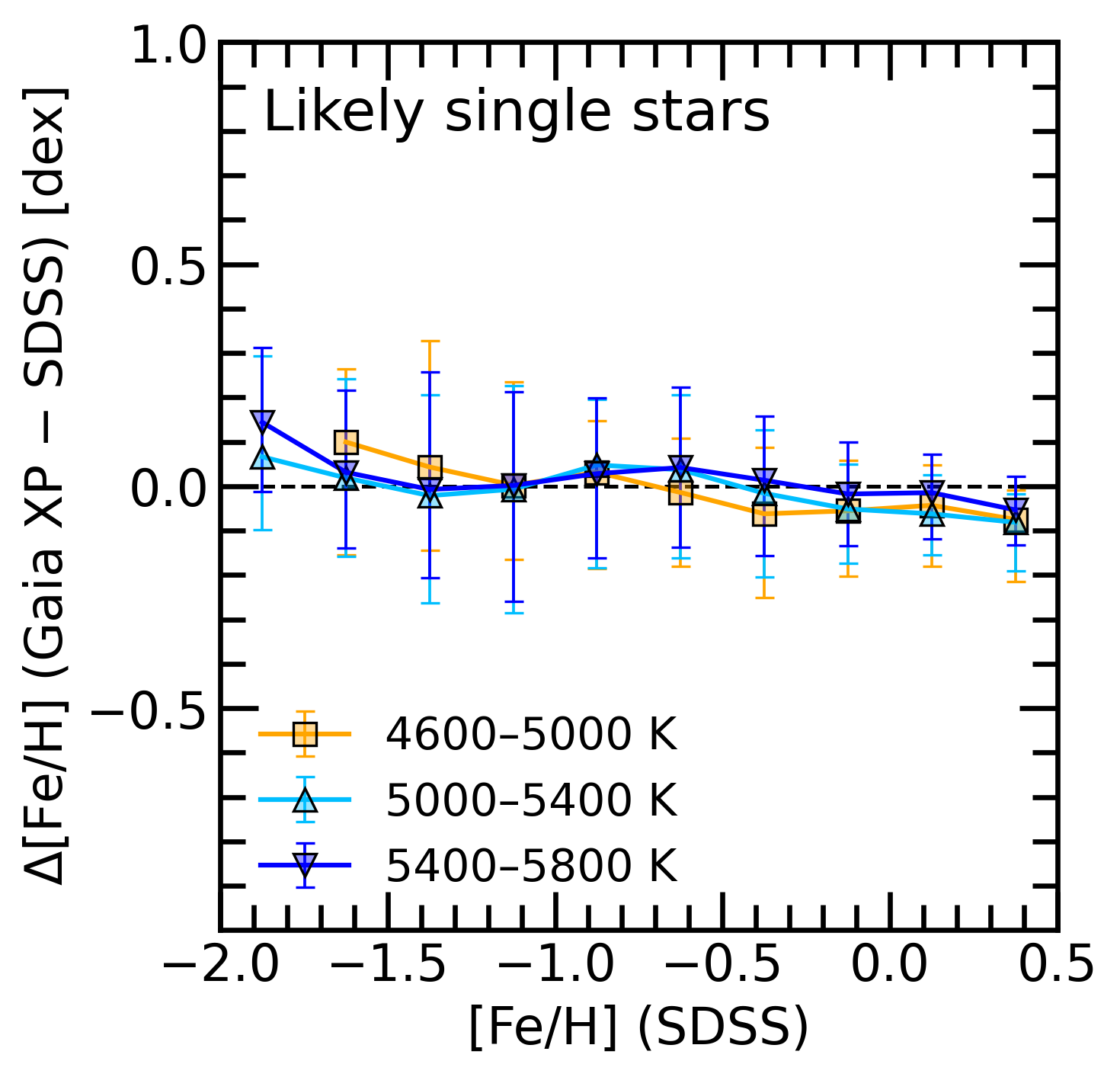}
    \includegraphics[height=5cm]{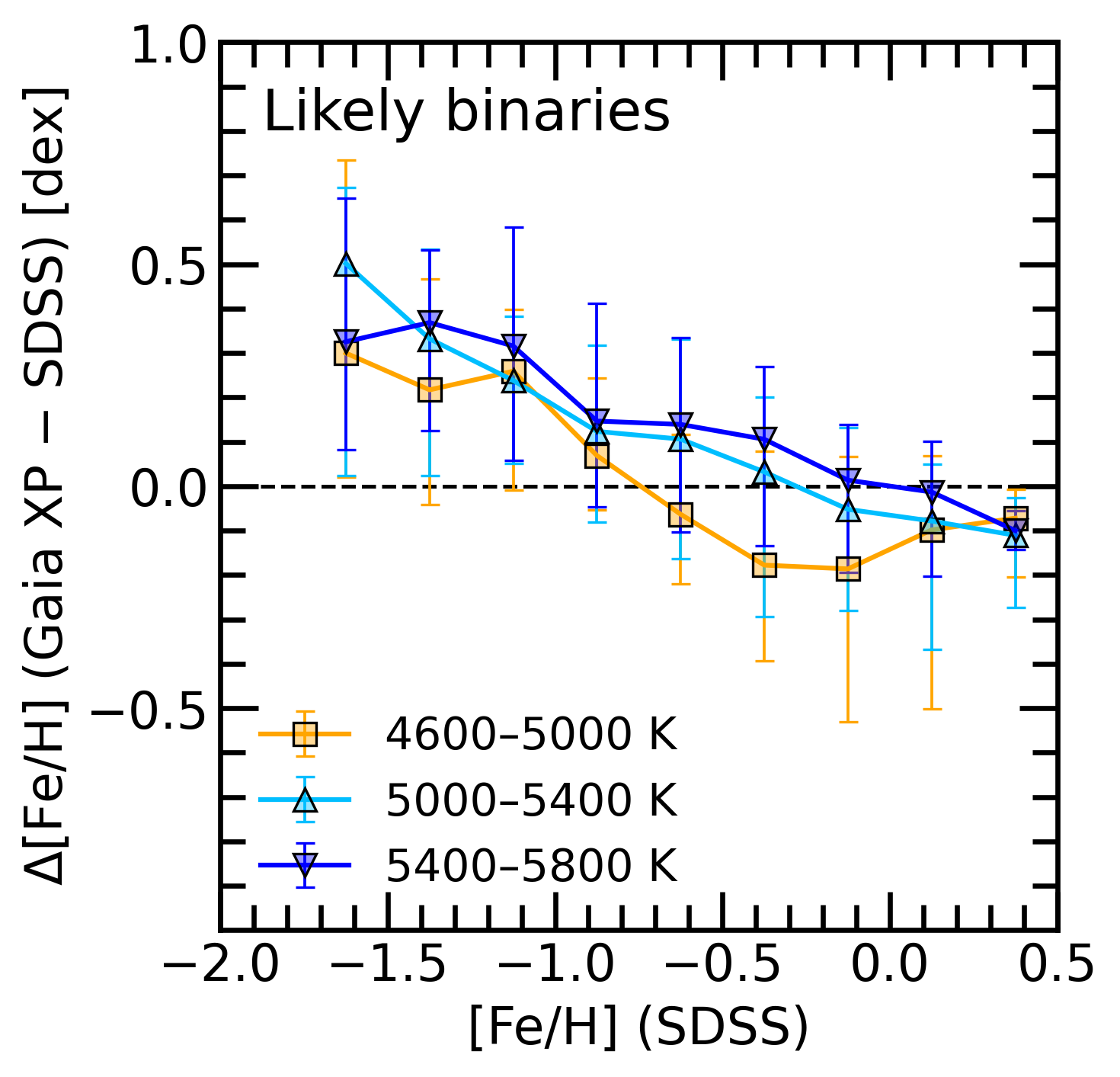}
    \caption{XP $\cap$ SDSS: Level~2}
\end{subfigure}
\caption{Same as Figure~\ref{fig:lev2_valid_galah}, but for the XP $\cap$ SDSS sample with the same temperature selection. The top, middle, and bottom rows show the Level~0, Level~1, and Level~2 results, respectively. Metallicities are compared with the SDSS spectroscopic values, and residuals are defined as $\mathrm{[Fe/H]}_{\rm XP}-\mathrm{[Fe/H]}_{\rm SDSS}$. The temperature intervals, minimum bin count, and all other plotting conventions are unchanged.}
\label{fig:lev2_valid_sdss}
\end{figure*}

\begin{deluxetable*}{lcccccc}
\tabletypesize{\scriptsize}
\tablewidth{\textwidth}
\tablecaption{Performance of the Level~2 Calibration\label{tab:level2}}
\tablehead{
& \multicolumn{3}{c}{XP $\cap$ GALAH} &
\multicolumn{3}{c}{XP $\cap$ SDSS} \\
\cline{2-4}\cline{5-7}
\colhead{Statistic} &
\colhead{Level~0} &
\colhead{Level~1} &
\colhead{Level~2} &
\colhead{Level~0} &
\colhead{Level~1} &
\colhead{Level~2}
}
\startdata
$N_{\rm ref}$           & \multicolumn{3}{c}{15451} & \multicolumn{3}{c}{21243} \\
$N_{\rm success}$  & 13808 (89.4\%) & 14244 (92.2\%) & 14462 (93.6\%) & 16954 (79.8\%) & 18271 (86.0\%) & 19047 (89.7\%) \\
$N_{\rm single}$      & 7557 (48.9\%)   & 8922 (57.7\%)   & 11188 (72.4\%) & 9095 (42.8\%)   & 11356 (53.5\%) & 14073 (66.2\%) \\
\hline
\multicolumn{7}{c}{Likely single stars ($q<0.4$)} \\
\hline
Median $\Delta\mathrm{[Fe/H]}$ (dex) & 0.15 & 0.09 & 0.03 & 0.06 & 0.01 & 0.00 \\
nMAD ([Fe/H]) (dex)                              & 0.17 & 0.14 & 0.12 & 0.16 & 0.16 & 0.17 \\
Median $\Delta\teff$ (K)                         & 62   & 76    & 28    & 79    & 110  & 46   \\
nMAD ($\teff$) (K)                                 & 142  & 145  & 78    & 74    & 79   & 81   \\
\hline
\multicolumn{7}{c}{Likely binaries ($q\geq0.4$)} \\
\hline
Median $\Delta\mathrm{[Fe/H]}$ (dex) & 0.20 & 0.16 & 0.11 & 0.09 & 0.07 & 0.04 \\
nMAD ([Fe/H]) (dex)                             & 0.17 & 0.19 & 0.24 & 0.24 & 0.23 & 0.26 \\
Median $\Delta\teff$ (K)                        & 136  & 181  & 138  & 142  & 177  & 161  \\
nMAD ($\teff$) (K)                                 & 205  & 232  & 162  & 116  & 127  & 92   \\
\hline
\multicolumn{7}{c}{All selected stars ($0\leq q\leq1$)} \\
\hline
Median $\Delta\mathrm{[Fe/H]}$ (dex) & 0.18 & 0.12 & 0.04 & 0.07 & 0.03 & 0.01 \\
nMAD ([Fe/H]) (dex)                             & 0.17 & 0.16 & 0.15 & 0.20 & 0.19 & 0.20 \\
Median $\Delta\teff$ (K)                        & 96    & 110  & 51    & 105  & 134  & 78   \\
nMAD ($\teff$) (K)                                 & 172  & 179  & 104  & 96    & 99    & 101  \\
\enddata
\tablecomments{$N_{\rm ref}$ is the number of stars in the reference sample. $N_{\rm success}$ counts stars with converged Bayesian fits and reduced $\chi^2<3$, and $N_{\rm single}$ counts the subset with inferred $q<0.4$. Percentages in parentheses are relative to $N_{\rm ref}$. These counts cover the full parameter range of each reference sample. Residual statistics additionally require spectroscopic $4200<\teff\leq5800$~K, spectroscopic $\mathrm{[Fe/H]}\geq-2$, and posterior metallicity uncertainties below $0.3$~dex, and are reported separately for the two mass-ratio subsets and their combined sample. The selection and mass-ratio classification are applied independently at each calibration level. Residuals are defined as photometric minus spectroscopic values.}
\end{deluxetable*}

Figures~\ref{fig:lev2_valid_galah} and \ref{fig:lev2_valid_sdss} assess the inferred metallicities at successive calibration levels. In addition to the direct metallicity comparisons, the figures show residuals in spectroscopic $\teff$ bins separately for likely single stars ($q<0.4$) and likely binaries ($q\geq0.4$). These panels show how the residual offsets and dispersion vary with temperature and inferred mass ratio. Because GALAH supplies the constraints used to derive the Level~2 corrections, its comparison measures consistency with the adopted calibration reference. The SDSS comparison evaluates their application to a distinct spectroscopic sample.

Table~\ref{tab:level2} summarizes the fit counts and the residual statistics for likely single stars, likely binaries, and their combined sample. The counts cover the full parameter range of each reference sample. For the residual statistics, we additionally require posterior metallicity uncertainties below $0.3$~dex, spectroscopic $4200<\teff\leq5800$~K, and spectroscopic $\mathrm{[Fe/H]}\geq-2$ within the sample with converged fits and reduced $\chi^2<3$. We report the median residuals and their nMADs. The selection criteria, including the mass-ratio classification, are applied separately at each calibration level to the same parent samples. The reported statistics therefore characterize the subset selected at each level.

For GALAH, the Level~2 corrections substantially reduce the positive metallicity offsets of cooler stars. In the selected likely-single sample, the median metallicity residual decreases from $+0.09$~dex at Level~1 to $+0.03$~dex at Level~2, and the nMAD decreases from $0.14$ to $0.12$~dex. The $\teff$ estimates also improve, with the median residual decreasing from $+76$ to $+28$~K and the nMAD decreasing from $145$ to $78$~K. The number of stars with converged fits and reduced $\chi^2<3$ increases from $14{,}244$ ($92.2\%$ of the reference sample) to $14{,}462$ ($93.6\%$), while the number with inferred $q<0.4$ increases from $8{,}922$ ($57.7\%$) to $11{,}188$ ($72.4\%$). Thus, the calibration also changes which stars satisfy the likely-single criterion.

Although Table~\ref{tab:level2} shows an overall improvement in the GALAH metallicity residual statistics at Level~2, comparisons across individual $\teff$ bins reveal structure that is not apparent in the sample-wide statistics. In the warmer bins, Figure~\ref{fig:lev2_valid_galah} shows that positive residuals persist below approximately $\mathrm{[Fe/H]}=-0.5$; in some bins, the residuals lie farther from zero at Level~2 than at Level~1. Similar departures are present among likely binaries. These remaining residuals indicate that the $\teff$-dependent Level~2 correction does not fully remove the metallicity-dependent structure, particularly in the warmer GALAH bins.

The SDSS comparison extends the assessment to a sample containing a substantial population of fainter, more metal-poor stars. For likely single stars, the median metallicity residual is nearly zero at both Level~1 and Level~2, and the nMAD is $\sim0.16$~dex at each level. The median $\teff$ residual decreases from $+110$ to $+46$~K, while the corresponding nMAD remains nearly unchanged at $\sim80$~K. Thus, the corrections preserve the small overall metallicity offset relative to SDSS and reduce the temperature offset, but do not appreciably reduce the metallicity or temperature scatter in this sample.

Within the adopted temperature range, the warmer SDSS likely-single stars show substantially smaller residuals over the metallicity interval where the GALAH departure is apparent. The strongest positive SDSS residuals occur below approximately $\mathrm{[Fe/H]}=-2$, where the sample is more sparsely populated, although a smaller positive offset remains near the lower boundary of the adopted metallicity range. These residuals limit extrapolation to lower metallicities. Extending the temperature selection to $6000$~K also reveals stronger positive residuals among warmer, metal-poor SDSS stars, so the agreement within the adopted range should not be generalized to those stars.

The differing residual patterns over the overlapping metallicity range do not provide a consistent basis for an additional universal metallicity-dependent correction derived solely from GALAH. One possible contributor is the adopted age prescription. Because age is assigned as a function of metallicity rather than fitted independently, differences between the actual stellar ages and the prescribed ages could affect the predicted temperatures and luminosities and, in turn, the inferred metallicities. If the GALAH and SDSS samples have different age distributions at a given metallicity, this effect could contribute differently to their residual patterns, although the present results do not establish its contribution. We retain the wavelength- and temperature-dependent Level~2 corrections and regard the remaining structure as a limitation of the adopted calibration and inference assumptions.

The likely-binary results show a different balance between offset and dispersion. From Level~1 to Level~2, the median metallicity residual decreases from $+0.16$ to $+0.11$~dex for GALAH and from $+0.07$ to $+0.04$~dex for SDSS, whereas the nMAD increases from $0.19$ to $0.24$~dex and from $0.23$ to $0.26$~dex, respectively. Thus, the selected binary samples show smaller median metallicity offsets but greater metallicity scatter after calibration. The temperature residuals also decrease in both samples: for GALAH, the median decreases from $+181$ to $+138$~K and the nMAD from $232$ to $162$~K; for SDSS, the corresponding values decrease from $+177$ to $+161$~K and from $127$ to $92$~K.

For the combined samples at Level~2, the median metallicity residuals are $+0.04$~dex for GALAH and $+0.01$~dex for SDSS, with nMADs of $0.15$ and $0.20$~dex, respectively. These dispersions exceed the corresponding likely-single values of $0.12$ and $0.17$~dex. The small combined median residuals summarize the selected mixtures of likely single stars and likely binaries; the separate statistics and temperature-binned comparisons show that their performance differs.

These results suggest that unresolved binaries need not be excluded as a class from stellar-population MDF analyses. They may be retained when companion light is identified and their metallicity residuals and uncertainties are characterized relative to those of likely single stars and accounted for in the MDF analysis. The Level~2 models provide the common basis for the subsequent field-star binary tests and the survey-specific S-PLUS and LSST calibrations.

\subsection{Field-star Validation of Unresolved Binary Inference}\label{sec:lev2_binary}

\begin{figure*}
\centering
\includegraphics[width=14cm]{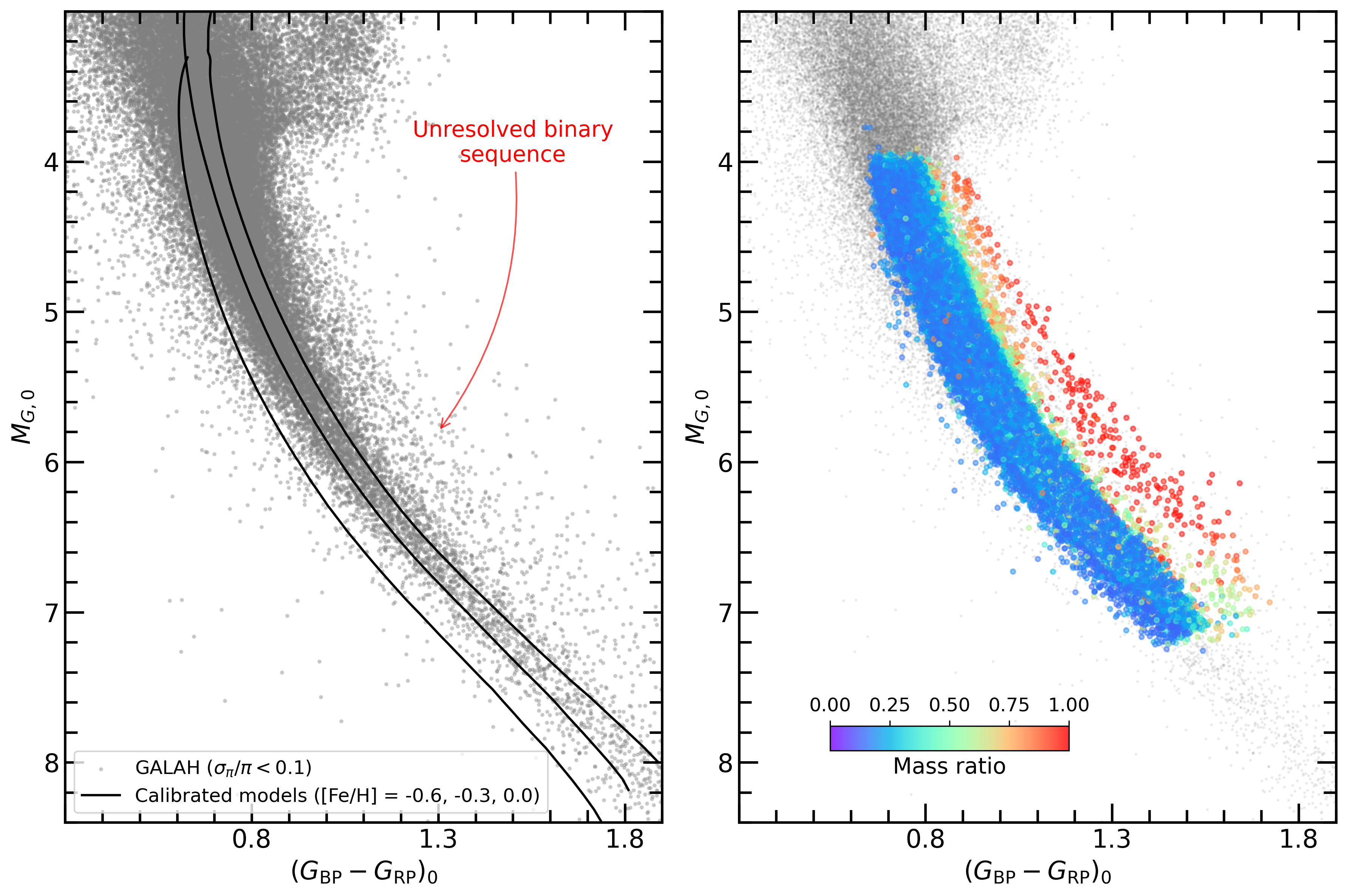}
\caption{Unresolved-binary signatures in the CMD of the XP $\cap$ GALAH sample. Left: Main-sequence stars with high-quality parallaxes ($\sigma_\varpi/\varpi<0.1$). The elevated sequence lies approximately 0.75~mag above the primary main sequence, consistent with the expected locus of unresolved binaries with nearly equal-mass components. Right: The same sample color-coded by the posterior binary mass ratio $q$ inferred using the Level~2 models. Stars along the elevated sequence are preferentially assigned large values of $q$.}
\label{fig:galah_cmd}
\end{figure*}

\begin{figure*}
\centering
\begin{subfigure}{\columnwidth}
    \centering
    \includegraphics[width=0.9\columnwidth]{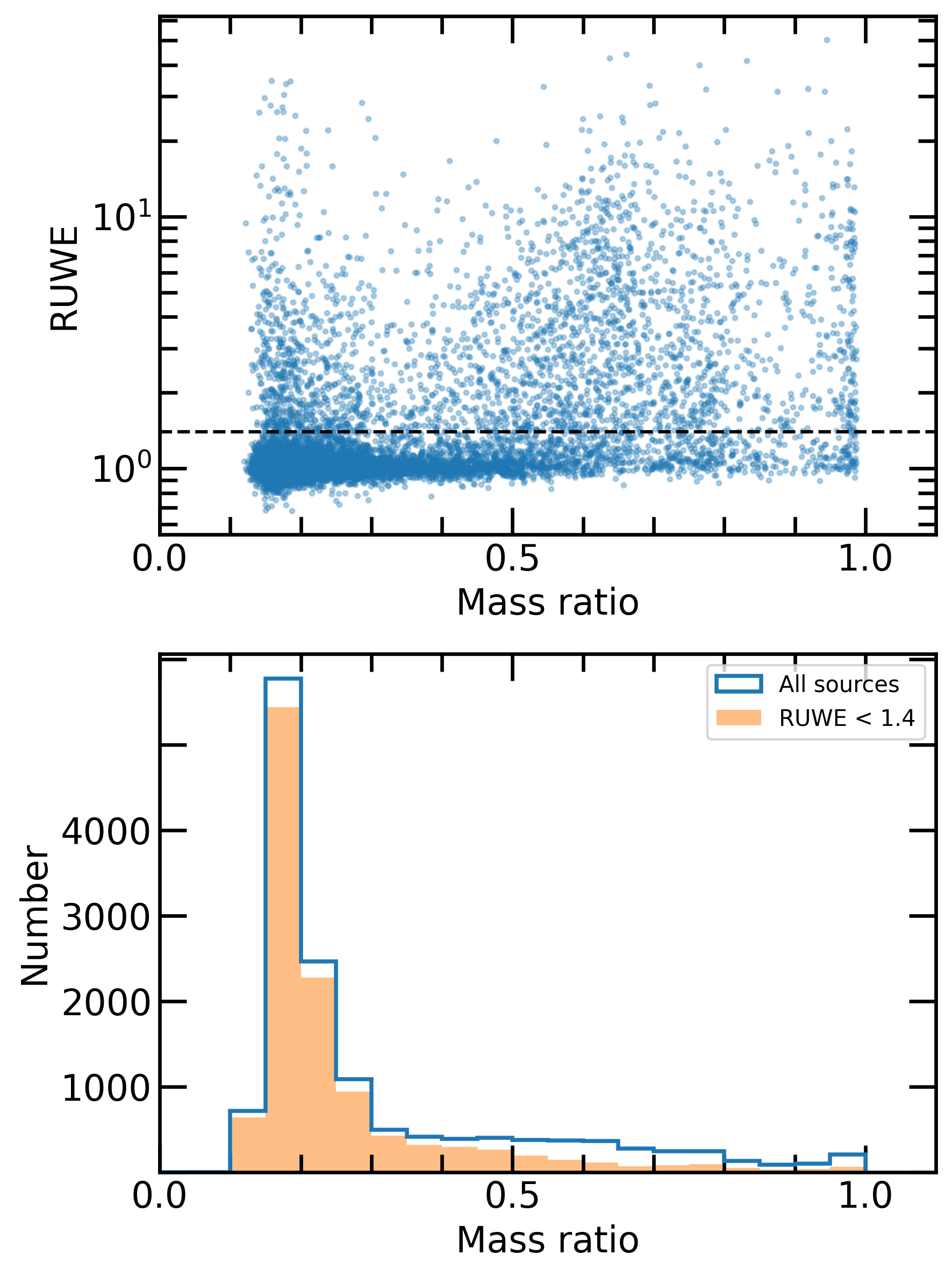}
    \caption{XP $\cap$ GALAH}
\end{subfigure}
\vspace{1em}
\begin{subfigure}{\columnwidth}
    \centering
    \includegraphics[width=0.9\columnwidth]{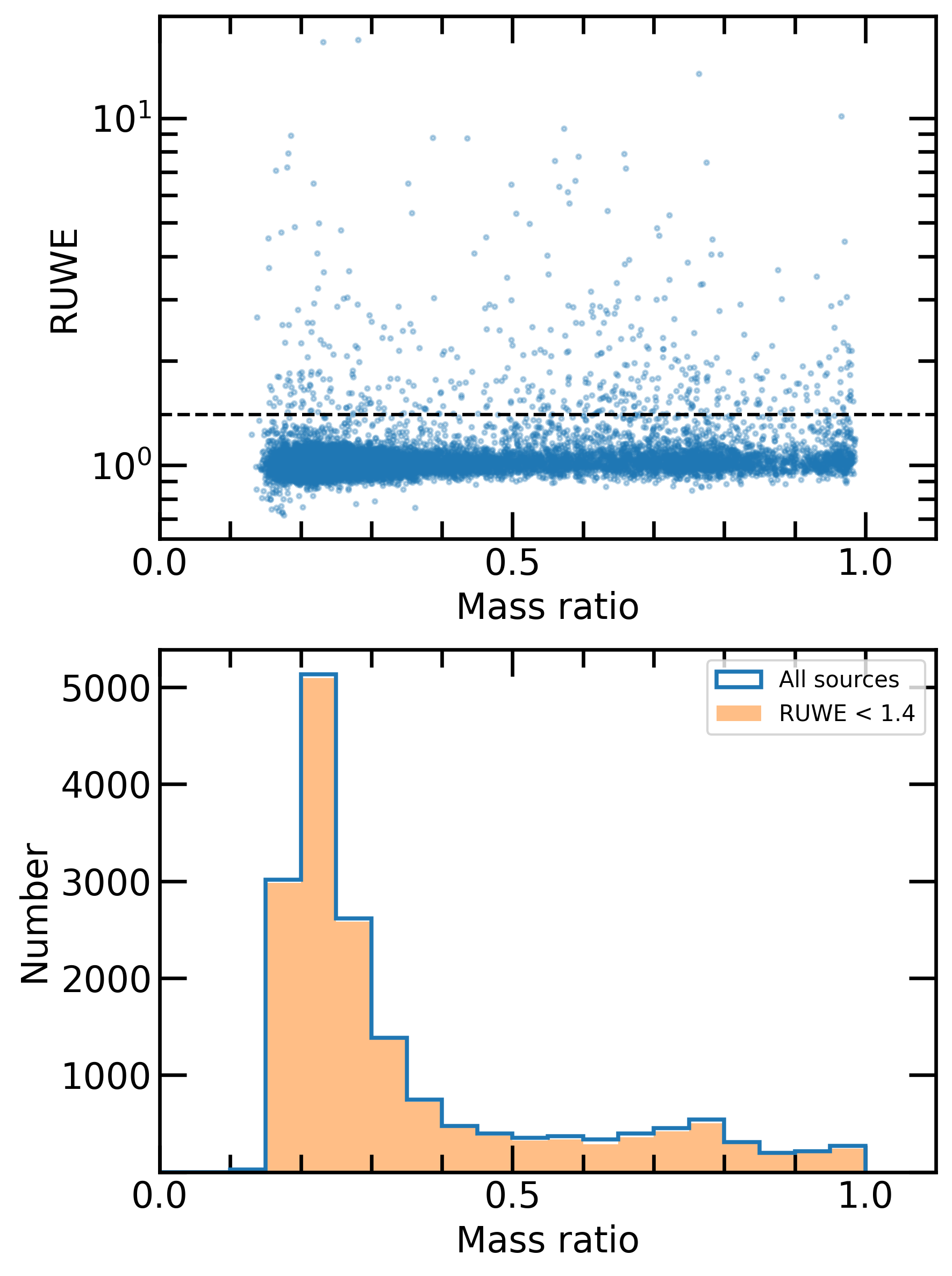}
    \caption{XP $\cap$ SDSS}
\end{subfigure}
\caption{Comparison of the posterior binary mass ratios inferred using the Level~2 models with Gaia RUWE for the XP $\cap$ GALAH (a) and XP $\cap$ SDSS (b) samples. For each sample, the upper panel shows the relation between inferred $q$ and RUWE, and the lower panel shows the mass-ratio distributions for the full sample and the subset satisfying $\mathrm{RUWE}<1.4$.}
\label{fig:xp_ruwe}
\end{figure*}

\begin{figure}
\centering
\begin{subfigure}{\columnwidth}
    \centering
    \includegraphics[width=\columnwidth]{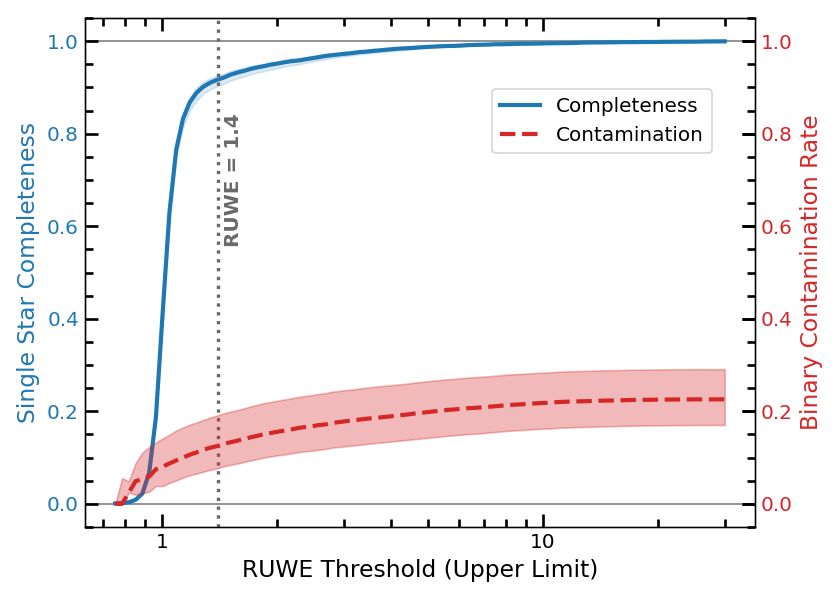}
    \caption{XP $\cap$ GALAH}
\end{subfigure}
\vspace{1em}
\begin{subfigure}{\columnwidth}
    \centering
    \includegraphics[width=\columnwidth]{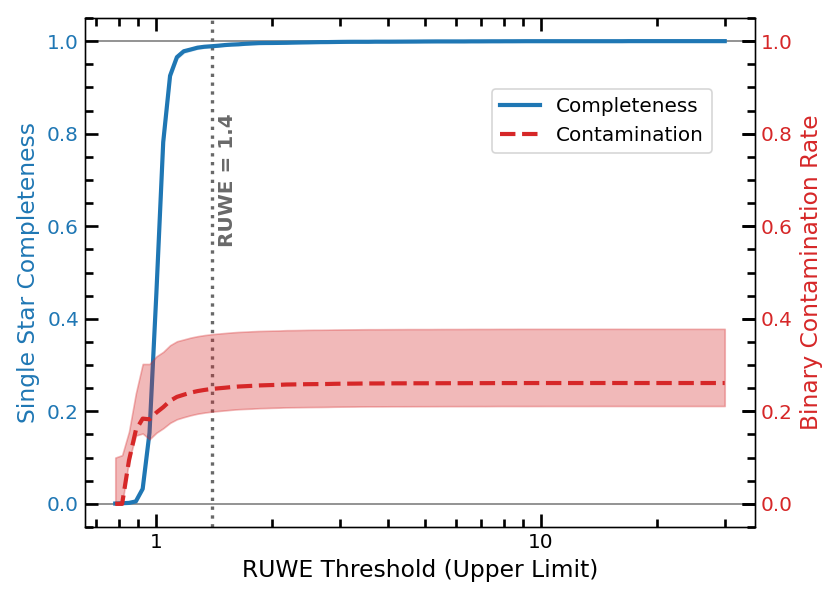}
    \caption{XP $\cap$ SDSS}
\end{subfigure}
\caption{Completeness and binary contamination of RUWE-selected likely single-star samples as a function of the adopted RUWE upper limit. The reference classification uses the Level~2 posterior mass-ratio estimates, with likely single stars defined by $q<0.4$ and likely binaries by $q\geq0.4$. Among all stars our analysis classifies as likely single, completeness is the fraction that pass the RUWE cut for single stars ($\mathrm{RUWE}<R$). Binary contamination indicates what fraction of stars that pass the RUWE single-star cut ($\mathrm{RUWE}<R$) are classified as likely binaries by our analysis. The shaded regions show the variation obtained by changing the mass-ratio threshold from 0.3 to 0.5. Results are shown for the XP $\cap$ GALAH (a) and XP $\cap$ SDSS (b) samples.}
\label{fig:ruwe_bias}
\end{figure}

Using the Level~2 models, we examine unresolved-binary inference in the XP $\cap$ GALAH and XP $\cap$ SDSS field-star samples. Figure~\ref{fig:galah_cmd} extends the cluster-based tests to the GALAH field-star sample. Unlike the cluster CMDs, the field-star CMD spans a range of ages and metallicities, broadening the main-sequence locus. Nevertheless, a distinct sequence remains visible approximately $0.75$~mag above the single-star main sequence, consistent with the expected locus of unresolved binaries with nearly equal-mass components. Stars along this elevated sequence are preferentially assigned larger values of $q$, whereas stars along the single-star sequence generally have smaller inferred mass ratios. This pattern supports interpreting the fitted $q$ as a diagnostic of appreciable unresolved companion light.

Figure~\ref{fig:xp_ruwe} compares the inferred mass ratios with Gaia RUWE and illustrates how RUWE cuts affect the mass-ratio distributions. In the XP $\cap$ GALAH sample, stars with both low and high inferred mass ratios span substantial ranges in RUWE. The conventional criterion $\mathrm{RUWE}<1.4$ removes some systems with large inferred mass ratios, but a substantial high-$q$ population remains in the selected sample. The limitation is more pronounced in the XP $\cap$ SDSS sample: most stars satisfy $\mathrm{RUWE}<1.4$, including many systems assigned large mass ratios by the Bayesian framework. The mass-ratio distributions and retained fractions therefore show that a low RUWE does not reliably exclude systems with appreciable inferred companion light.

The contrast between the two samples need not imply intrinsically different binary populations. GALAH predominantly samples relatively bright nearby stars, whereas SDSS extends to fainter and more distant sources. In addition, our GALAH selection (\texttt{flag\_sp = 0}; Section~\ref{sec:spec_sample}) excludes sources flagged as spectroscopic binaries, which may contribute to the lower inferred binary contamination in the RUWE-selected GALAH sample. For a given physical orbit, the angular amplitude of photocenter motion decreases with distance, and its detectability also depends on astrometric precision and the binary orbital properties. These effects, together with the different survey selection functions, may contribute to the observed differences. More generally, astrometric and photometric binary signatures depend differently on the component masses and luminosities: systems with nearly equal component masses and luminosities can exhibit a substantial photometric excess while producing little photocenter motion \citep{Belokurov2020,CastroGinard2024}. A prominent photometric binary signature therefore need not be accompanied by a large RUWE.

Figure~\ref{fig:ruwe_bias} quantifies the completeness and binary contamination of RUWE-selected likely single-star samples relative to our model-based classification. For this calculation, we use converged fits with reduced $\chi^2<3$ and valid inferred mass ratios and RUWE measurements, without additional cuts on $\teff$, metallicity, or posterior metallicity uncertainty. We define the reference samples of likely single stars and likely binaries by $q<q_{\rm c}$ and $q\geq q_{\rm c}$, respectively, adopting $q_{\rm c}=0.4$. The likely single-star category therefore includes binaries with sufficiently small companion-light contributions. For a RUWE upper limit $R$, the completeness and binary contamination are defined as
\begin{equation}
\begin{aligned}
\text{Completeness}(R) &= \frac{N(q<q_{\rm c},\,\mathrm{RUWE}<R)}{N(q<q_{\rm c})}, \\
\text{Contamination}(R) &= \frac{N(q\geq q_{\rm c},\,\mathrm{RUWE}<R)}{N(\mathrm{RUWE}<R)},
\end{aligned}
\end{equation}
where $N(\ldots)$ denotes the number of stars in the evaluation sample satisfying all listed conditions. Thus, completeness measures the fraction of reference likely single stars retained by the RUWE cut, whereas contamination measures the fraction of the retained sample classified as likely binaries. The shaded regions in Figure~\ref{fig:ruwe_bias} show the sensitivity of both statistics to varying $q_{\rm c}$ from $0.3$ to $0.5$.

For the XP $\cap$ GALAH sample, the completeness curve in Figure~\ref{fig:ruwe_bias} rises rapidly, reaching approximately $92\%$ at the $\mathrm{RUWE}=1.4$ threshold, and then increases only gradually at higher thresholds. The corresponding binary contamination is approximately $12\%$, rising to $22\%$ at $\mathrm{RUWE}=10$. For the XP $\cap$ SDSS sample, the same RUWE limit yields $99\%$ completeness, but the contamination is substantially higher, at approximately $25\%$. Increasing the RUWE limit changes both quantities only modestly in this sample. Thus, the conventional $\mathrm{RUWE}<1.4$ criterion retains most stars classified as likely single by our framework, but an appreciable fraction of the selected sources still show evidence of unresolved companion light.

As an additional test, we examine the binary-class probabilities provided by the Gaia DR3 Discrete Source Classifier (DSC; \citealt{Delchambre2023}). DSC-Specmod uses the BP/RP spectra, whereas DSC-Combmod combines spectral, photometric, and astrometric information. In the XP $\cap$ GALAH sample, selecting sources with binary-class probabilities below $0.5$ yields a model-defined binary contamination of approximately $22\%$ for both classifiers. This fraction remains nearly constant over DSC probability thresholds from $\sim0.1$ to $1.0$. The weak sensitivity to the adopted probability threshold is consistent with the documented poor performance of the Gaia DR3 DSC binary class.

\subsection{Effects of Parallax Priors and Binary Assumptions}\label{sec:alternative}

\begin{figure*}
\centering
\begin{subfigure}{\textwidth}
    \centering
    \includegraphics[height=5cm]{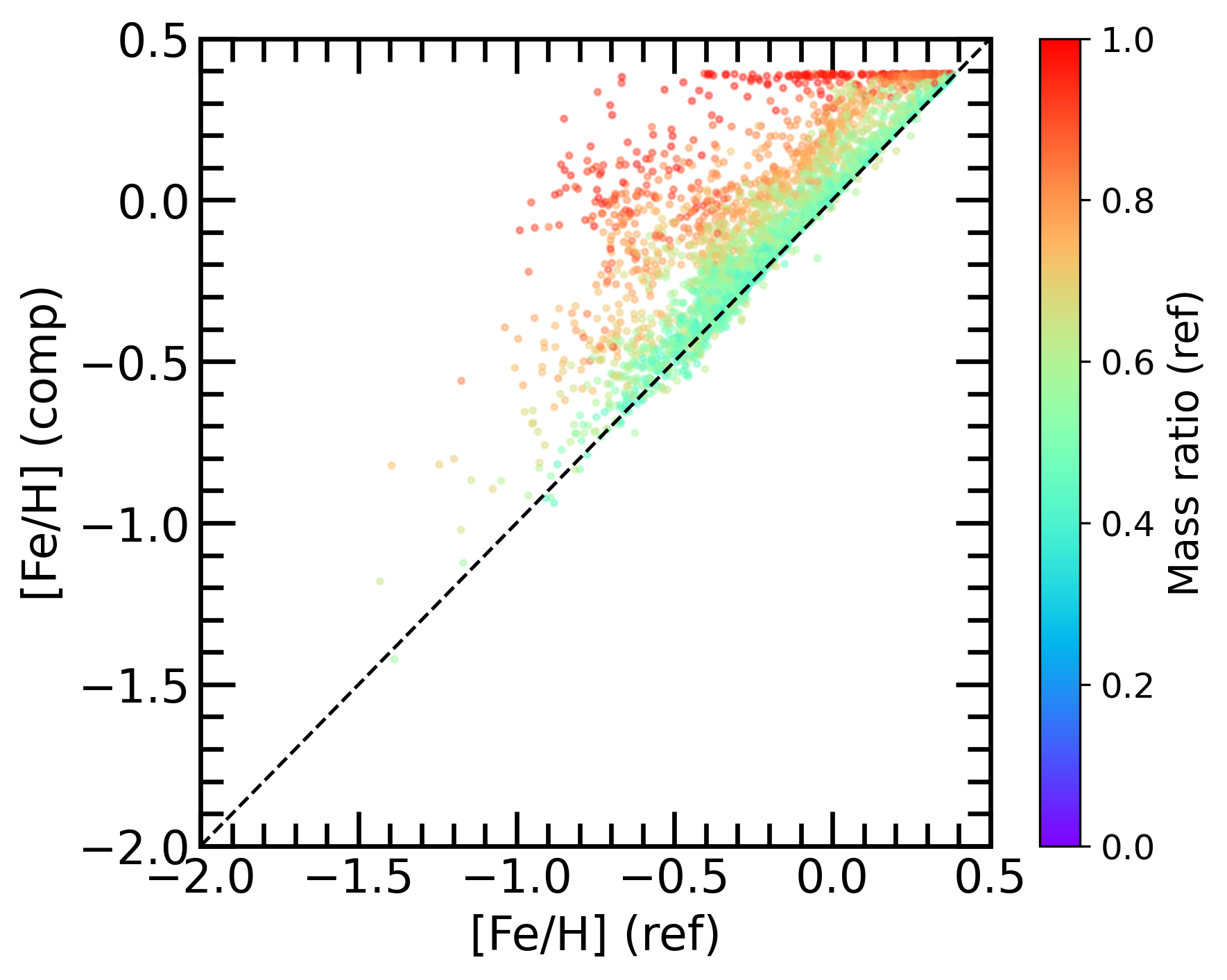}
    \includegraphics[height=5cm]{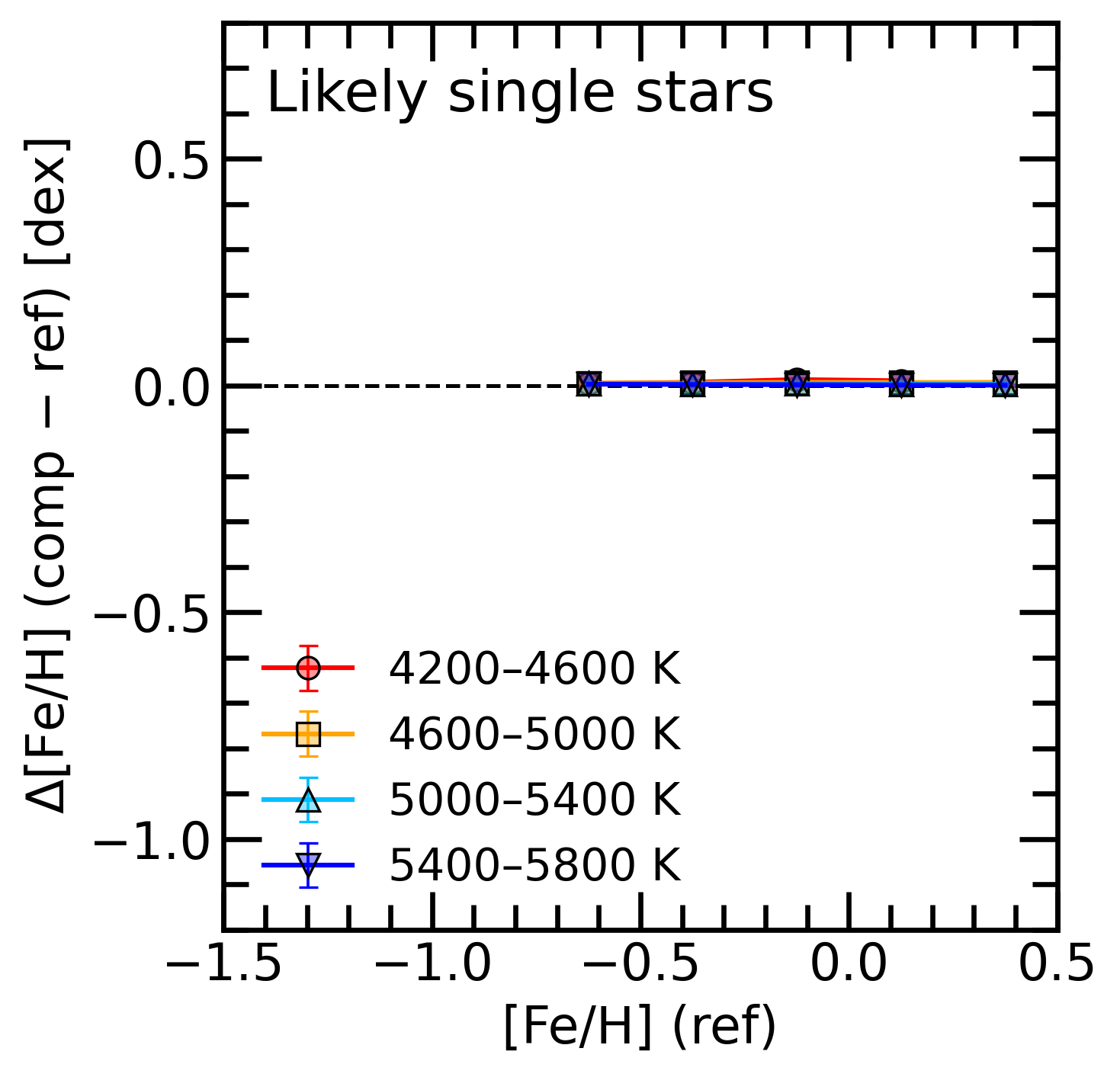}
    \includegraphics[height=5cm]{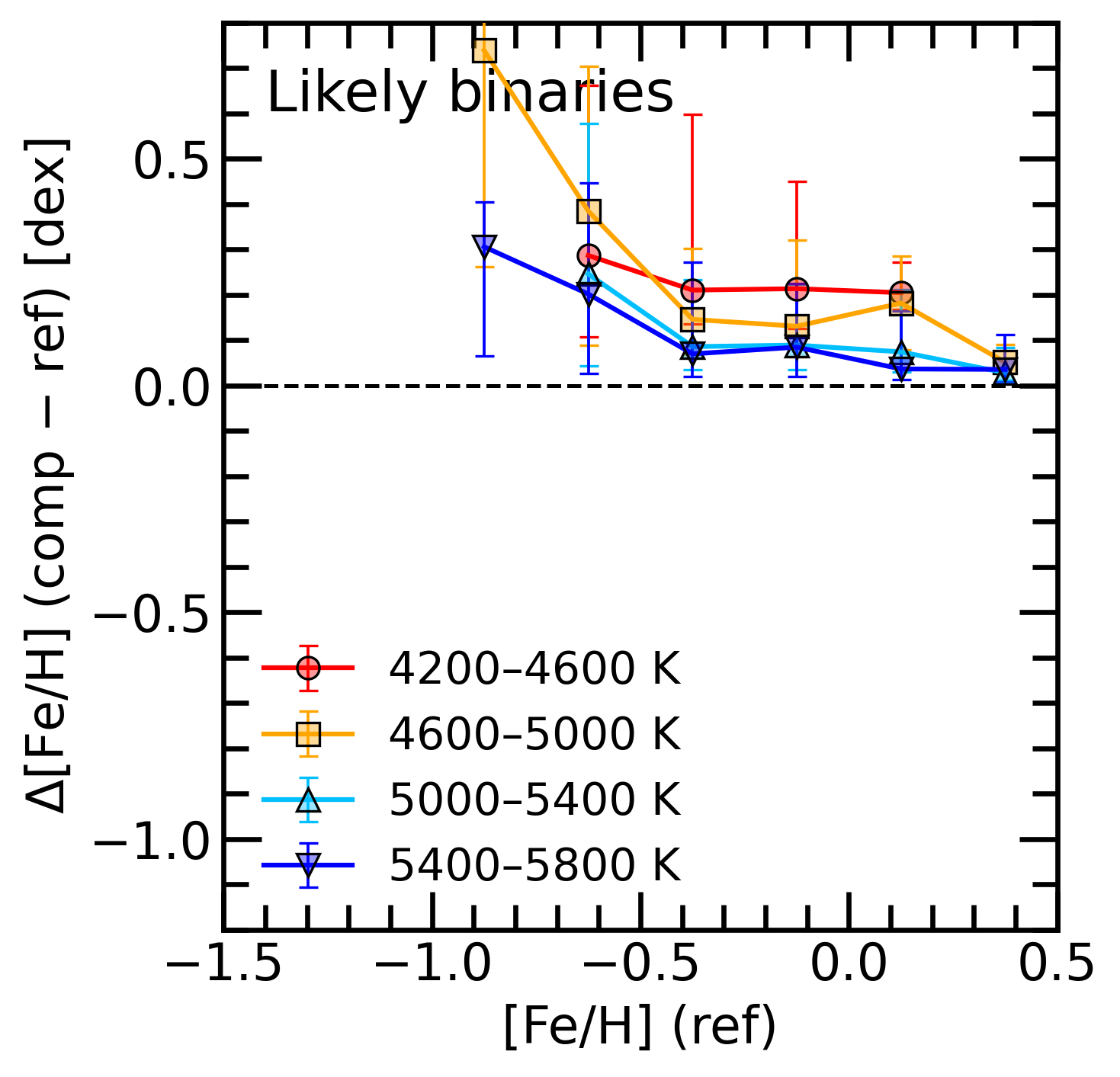}
    \caption{Single-star models with a Gaia parallax prior}
\end{subfigure}
\vspace{1em}
\begin{subfigure}{\textwidth}
    \centering
    \includegraphics[height=5cm]{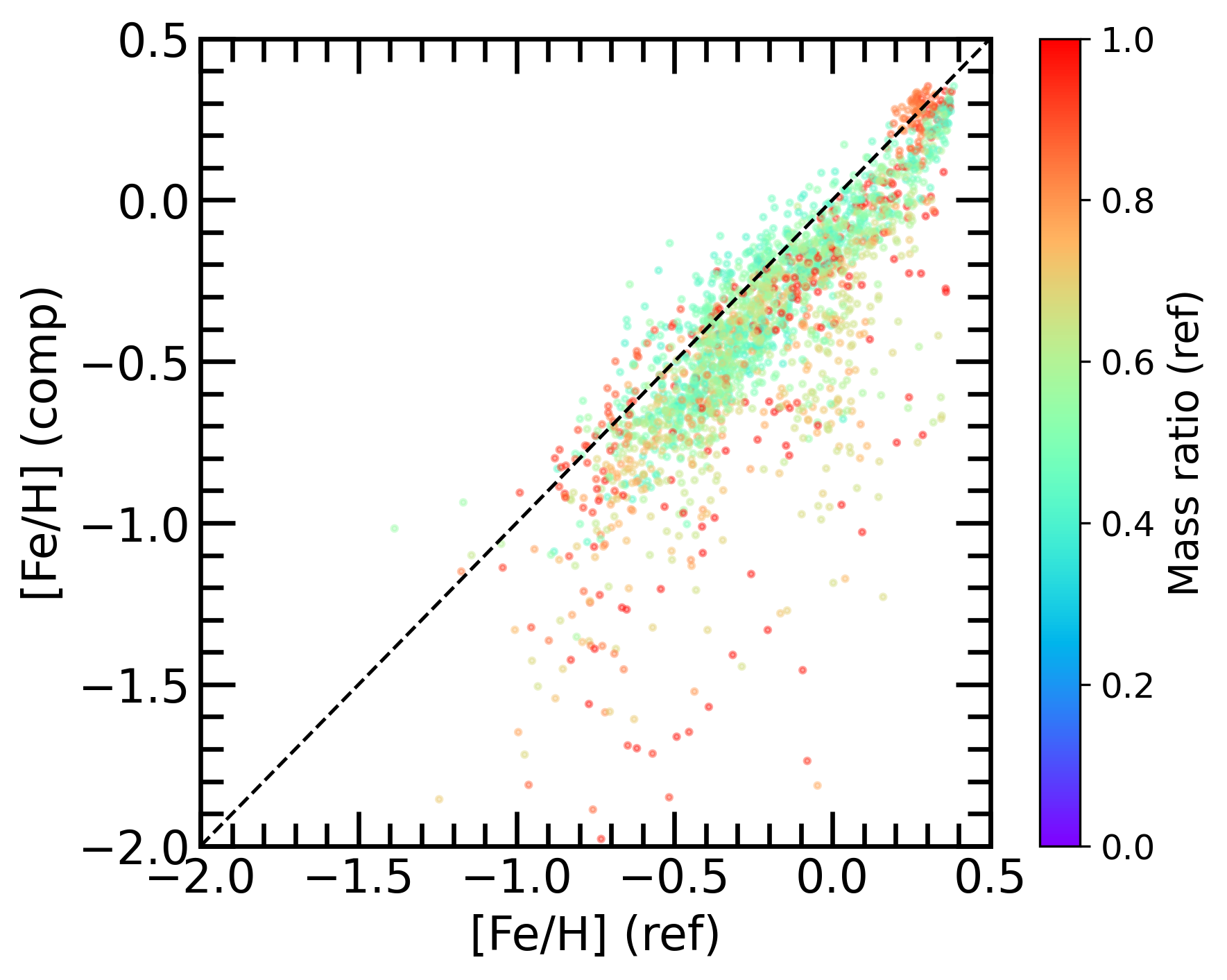}
    \includegraphics[height=5cm]{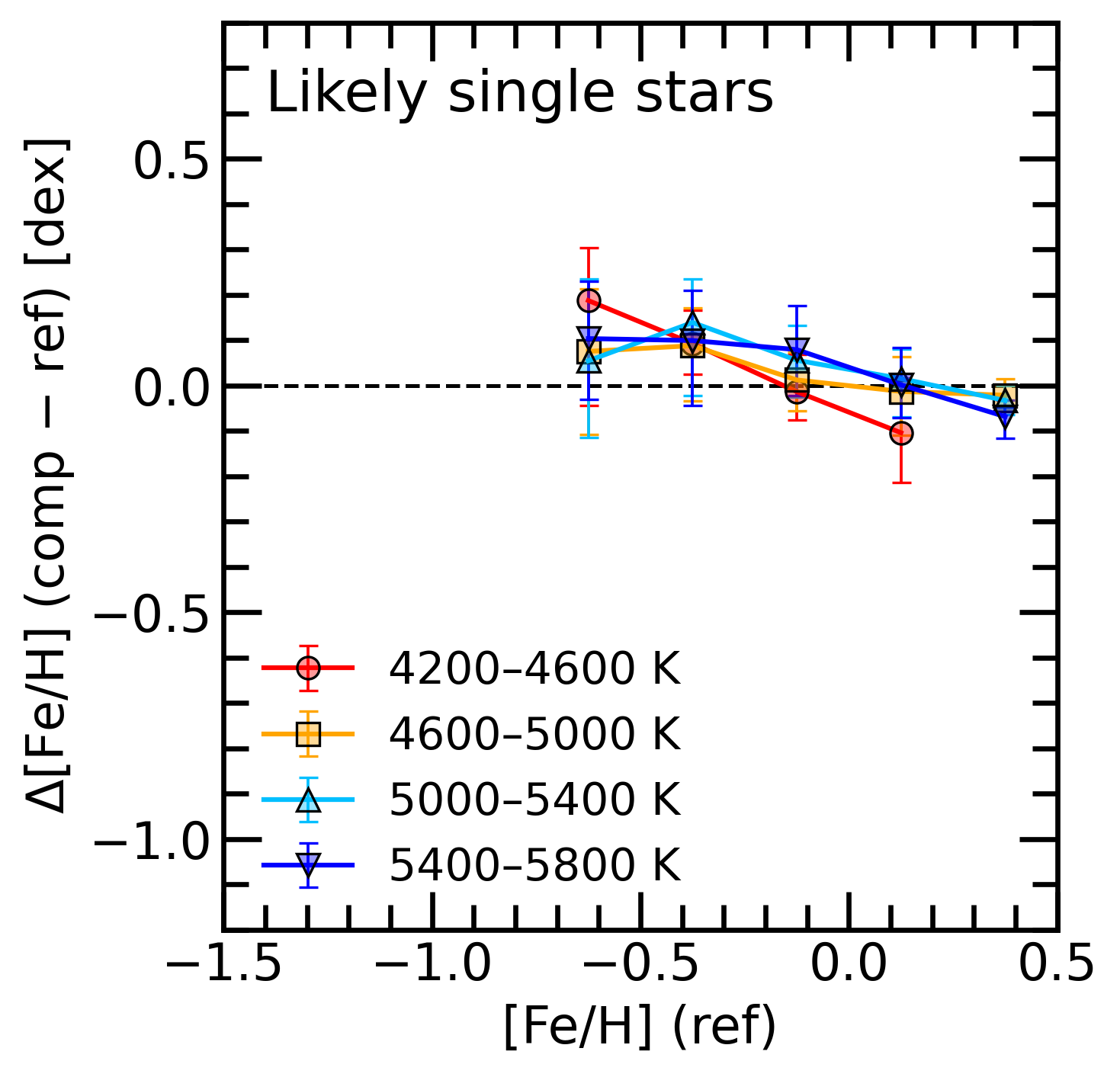}
    \includegraphics[height=5cm]{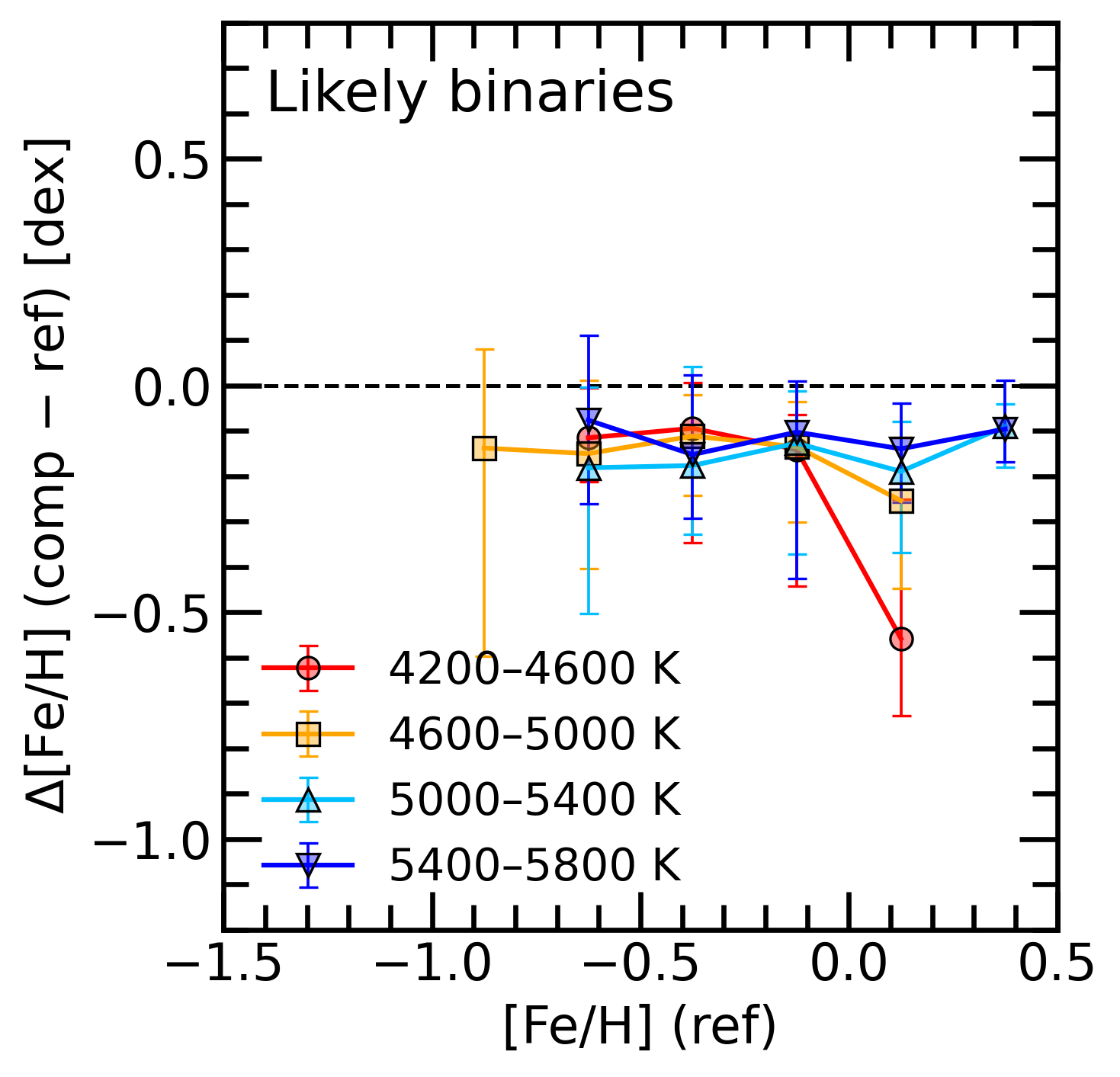}
    \caption{Binary models with a flat parallax prior}
\end{subfigure}
\vspace{1em}
\begin{subfigure}{\textwidth}
    \centering
    \includegraphics[height=5cm]{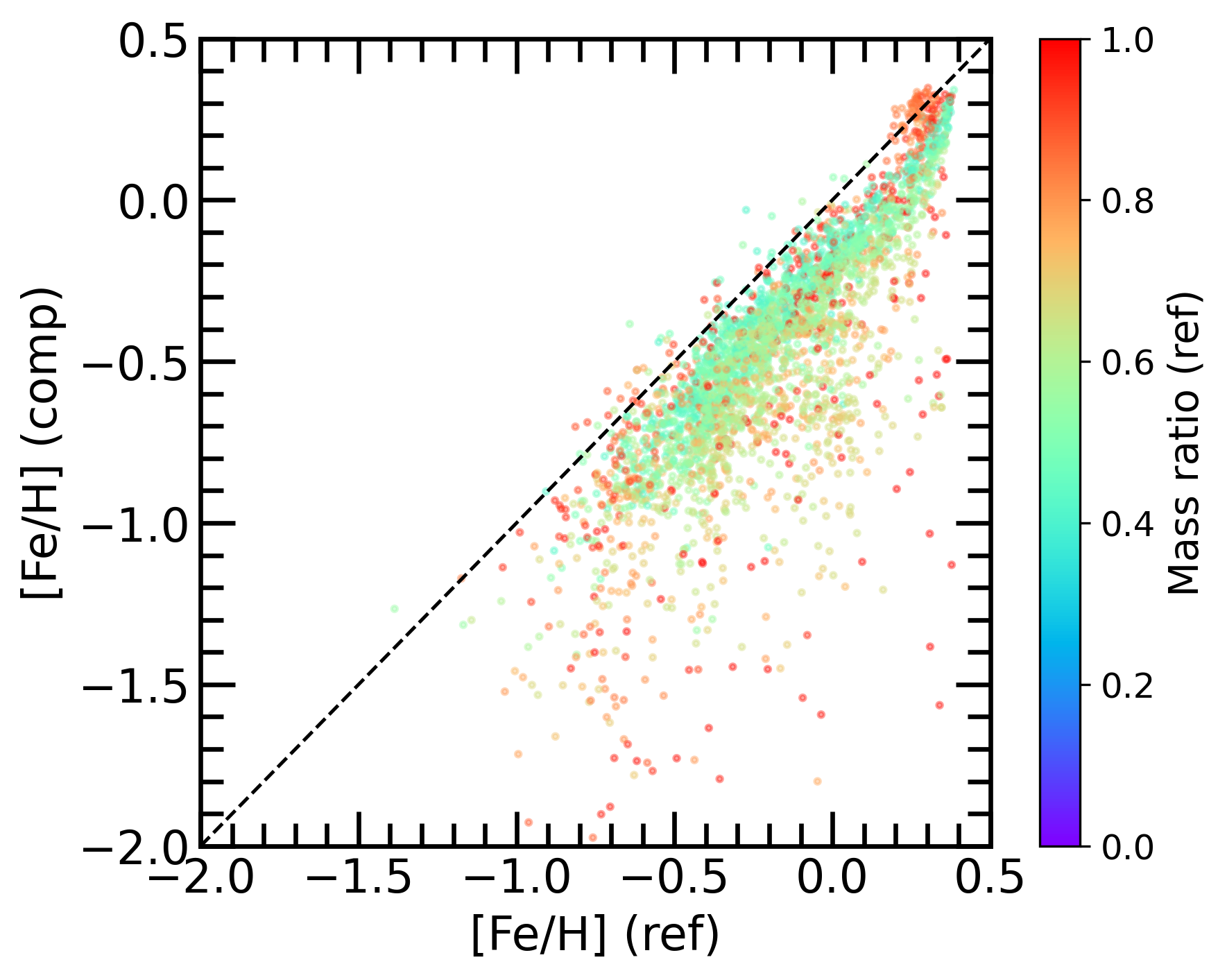}
    \includegraphics[height=5cm]{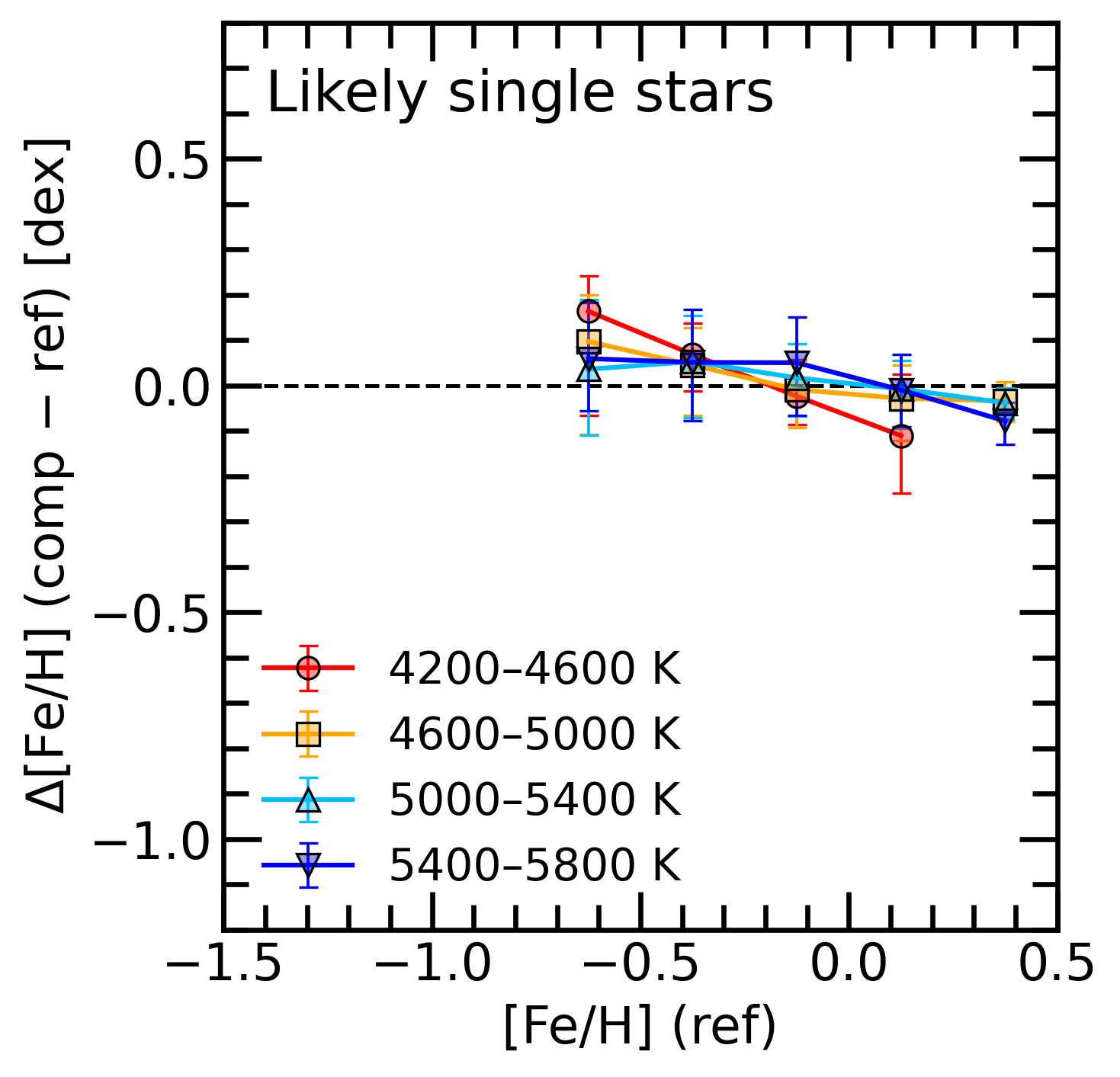}
    \includegraphics[height=5cm]{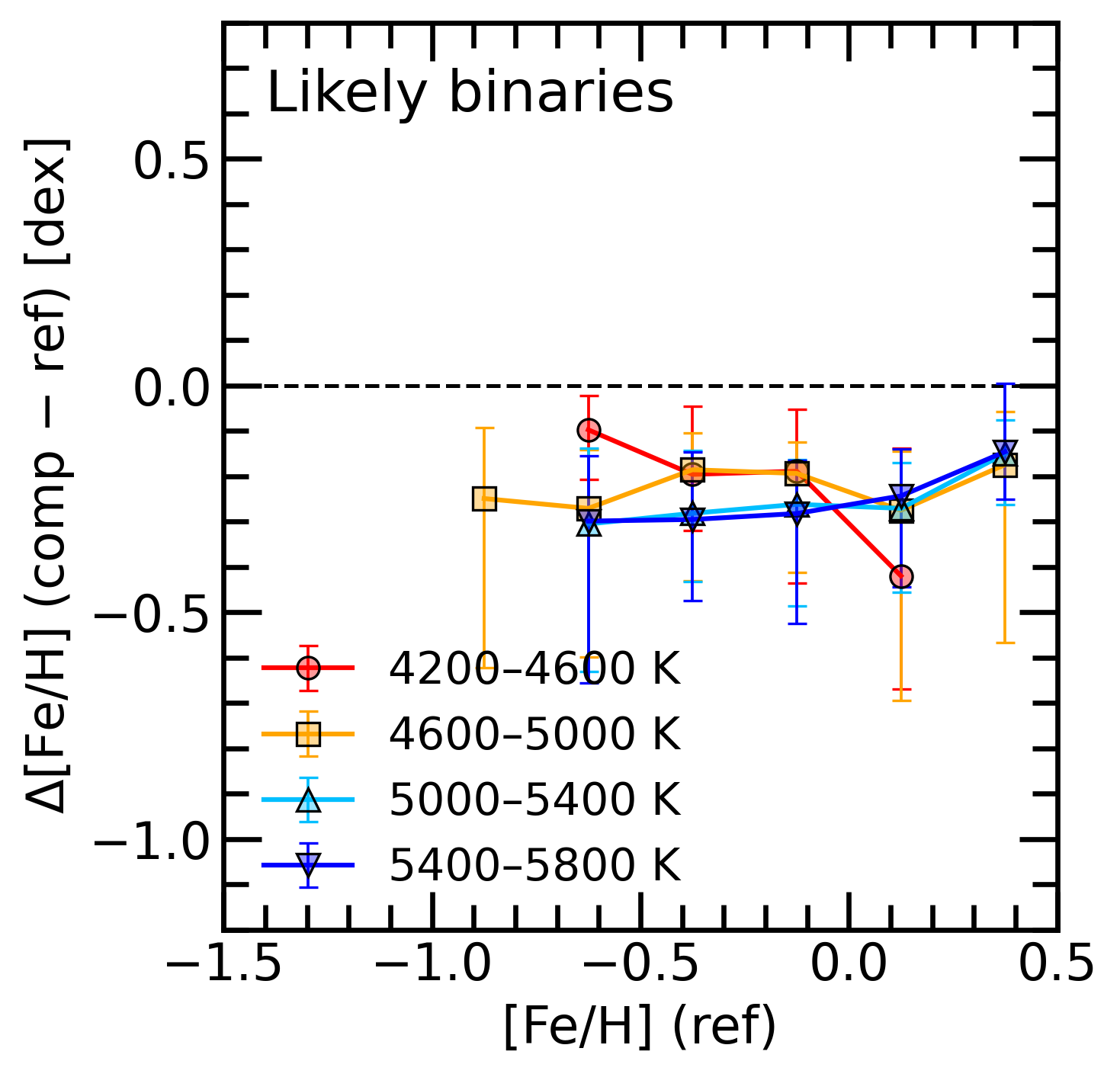}
    \caption{Single-star models with a flat parallax prior}
\end{subfigure}
\caption{Sensitivity of the metallicity estimates to binary modeling and the parallax prior for the XP $\cap$ GALAH sample. All solutions use the Level~2 spectrophotometrically calibrated stellar models. Rows show (a) single-star models retaining the Gaia parallax prior, (b) binary models with a flat parallax prior, and (c) single-star models with a flat parallax prior. Left: alternative metallicities versus the default metallicities for a randomly selected subset, with points colored by the mass ratio from the reference model. The default solution includes unresolved companion light and adopts the Gaia parallax prior. Middle and right: metallicity differences, defined as $\Delta[\mathrm{Fe/H}]=[\mathrm{Fe/H}]_{\rm alternative}-[\mathrm{Fe/H}]_{\rm default}$, versus default metallicity for likely single stars ($q_{\rm default}<0.4$) and likely binaries ($q_{\rm default}\geq0.4$), respectively. Symbols show median differences in $0.25$~dex bins for the $\teff$ intervals, and bars span the 16th--84th percentiles. Only bins containing at least 20 stars within the corresponding temperature interval and mass-ratio subset are shown. Diagonal dashed lines indicate equality, and horizontal dashed lines indicate zero difference.}
\label{fig:test_galah}
\end{figure*}

\begin{deluxetable*}{cccccccccccccc}
\tabletypesize{\scriptsize}
\tablewidth{\textwidth}
\tablecaption{Sensitivity of Stellar-Parameter Estimates to Model Assumptions for the XP $\cap$ GALAH Sample\label{tab:alternative}}
\tablehead{
\colhead{Calibration} &
\colhead{Binary} &
\colhead{Parallax} &
\colhead{$N_{\rm comp}$} &
\multicolumn{2}{c}{$\Delta\mathrm{[Fe/H]}$} &
\multicolumn{2}{c}{$\Delta T_{\rm eff}$} &
\multicolumn{2}{c}{$\Delta E(B-V)$} &
\multicolumn{2}{c}{$\Delta (m-M)_0$} &
\multicolumn{2}{c}{$\Delta q$} \\
\cline{5-6}\cline{7-8}\cline{9-10}\cline{11-12}\cline{13-14}
\colhead{} & \colhead{component} &
\colhead{prior} & \colhead{} &
\colhead{Med.} & \colhead{$P_{95}$} &
\colhead{Med.} & \colhead{$P_{95}$} &
\colhead{Med.} & \colhead{$P_{95}$} &
\colhead{Med.} & \colhead{$P_{95}$} &
\colhead{Med.} & \colhead{$P_{95}$} \\
\colhead{} & \colhead{} &
\colhead{} & \colhead{} &
\colhead{(dex)} & \colhead{(dex)} &
\colhead{(K)} & \colhead{(K)} &
\colhead{(mag)} & \colhead{(mag)} &
\colhead{(mas)} & \colhead{(mas)} &
\colhead{} & \colhead{}
}
\startdata
\multicolumn{14}{c}{Likely single stars ($q_{\rm default}<0.4$)} \\
\hline
Level~2 & Excl.  & Gaia & 11137 & 0.00  & 0.02  & 4   & 16  & 0.003 & 0.010 & 0.00   & 0.00  & \ldots & \ldots \\
Level~2 & Incl.   & Flat  & 8173   & 0.01  & 0.23  & 13 & 149 & 0.000 & 0.023 & 0.02  & 0.38  & 0.02 & 0.16 \\
Level~2 & Excl.  & Flat  & 10122  & -0.01 & 0.22 & 8  & 142 & 0.003 & 0.024  & -0.01 & 0.36 & \ldots & \ldots \\
\hline
\multicolumn{14}{c}{Likely binaries ($q_{\rm default} \geq 0.4$)} \\
\hline
Level~2 & Excl.  & Gaia & 3072 &  0.09 & 0.45 & 45   & 156 &  0.038 & 0.046 & -0.01  & 0.16 & \ldots & \ldots \\
Level~2 & Incl.   & Flat  & 2213 & -0.14 & 0.52 & -64  & 209 & -0.006 & 0.049 & -0.29  & 0.66 & -0.16 & 0.54 \\
Level~2 & Excl.  & Flat  & 3058 & -0.24 & 0.56 & -109 & 230 & -0.002 & 0.050 & -0.49 & 0.68 & \ldots & \ldots \\
\hline
\multicolumn{14}{c}{All matched stars ($0 \leq q_{\rm default} \leq 1$)} \\
\hline
Level~2 & Excl.  & Gaia & 14209 &  0.00 & 0.21 &   5 &   71 &  0.004 & 0.051 &  0.00 & 0.03 & \ldots & \ldots \\
Level~2 & Incl.   & Flat  & 10386 & -0.01 & 0.31 &   1 & 176 & -0.001  & 0.029 & -0.01 & 0.57 & 0.00 & 0.33 \\
Level~2 & Excl.  & Flat  & 13180  & -0.04 & 0.37 & -9 & 205 &  0.002 & 0.030  & -0.06 & 0.72 & \ldots & \ldots \\
\enddata
\tablecomments{The default solution includes the binary component and adopts the Gaia parallax prior. Incl.\ and Excl.\ indicate whether an unresolved binary component is included or excluded; Gaia and Flat denote the adopted parallax prior. For each parameter $X$, differences are defined as $\Delta X=X_{\rm alternative}-X_{\rm default}$. Med.\ denotes the median difference, and $P_{95}$ is the 95th percentile of $|\Delta X-\mathrm{median}(\Delta X)|$.}
\end{deluxetable*}

Based on the preceding validation, we adopt the Level~2 calibration, unresolved-binary component, and Gaia parallax prior together as the default model. We assess the effects of simplifying this model by comparing it with solutions that omit the binary component, replace the Gaia parallax prior with a flat prior, or make both changes. Because metallicity, distance, and companion light can compensate for one another when fitting the observed fluxes, these simplified models may yield acceptable fits but substantially different inferred metallicities.

Figure~\ref{fig:test_galah} and Table~\ref{tab:alternative} quantify these effects when the binary component, the Gaia parallax constraint, or both are omitted while retaining the Level~2 calibration. For each alternative, we select stars with converged fits, reduced $\chi^2<3$, posterior metallicity uncertainties below $0.3$~dex, and fitted $\ebv<0.2$~mag in both the default and alternative runs. The comparisons therefore concern solutions that pass the adopted acceptance criteria in both configurations. In the flat-parallax runs, the reddening prior is evaluated using an initial photometric distance instead of the Gaia parallax-based distance, following the procedure described in Section~\ref{sec:ebv}. We report results for the full matched sample and for likely-single and likely-binary subsets defined by $q_{\rm default}<0.4$ and $q_{\rm default}\geq0.4$, respectively. Differences are defined as $\Delta X=X_{\rm alternative}-X_{\rm default}$. We summarize them using the median and $P_{95}$, the 95th percentile of $|\Delta X-\mathrm{median}(\Delta X)|$. The matched samples may differ between alternatives because the acceptance criteria are applied separately to each pair of runs.

Panel~(a) compares metallicities from single-star fits with those from the default solution, which includes the binary component and Gaia parallax prior. For likely single stars, omitting the binary component has little effect: the median differences are $0.00$~dex in metallicity and $4$~K in $\teff$, with $P_{95}$ values of $0.02$~dex and $16$~K, respectively. For likely binaries, the metallicity differences can be much larger than the median suggests: although the median shift is $+0.09$~dex, $P_{95}$ reaches $0.45$~dex. Their median shifts in $\teff$ and $\ebv$ are $+45$~K and $+0.038$~mag, respectively. This difference is consistent with the Gaia parallax prior limiting distance adjustments: when the binary component is omitted, the fit must accommodate the companion's additional flux through changes in the other fitted parameters, particularly metallicity. The center panel shows that the positive metallicity differences among likely binaries are generally larger at lower default metallicities and in cooler $\teff$ intervals, while the likely-single medians remain close to zero.

Panel~(b) compares metallicities inferred from fits that retain the binary component but do not use Gaia parallax as a constraint with those from the default solution. For likely single stars, the median metallicity shift remains small, at $+0.01$~dex, but the dispersion is larger than in panel~(a): $P_{95}$ increases from $0.02$ to $0.23$~dex. The middle panel shows that this near-zero overall median masks binned offsets that vary with $\teff$ and may also depend on metallicity. The extreme metallicity estimates for likely binaries seen in panel~(a) are absent in panel~(b), although their metallicity differences from the default solution still show substantial scatter, with a median shift of $-0.14$~dex and $P_{95}=0.52$~dex. This shift is opposite in sign to the $+0.09$~dex shift in panel~(a). The likely-binary subset also shows median shifts of $-0.29$ in distance modulus and $-0.16$ in mass ratio. Without the Gaia parallax constraint, the fit can adjust the distance and trade off the inferred stellar parameters and companion contribution when matching the observed fluxes. Thus, the metallicity shifts accompany changes in the inferred distance and binary properties.

Panel~(c) shows results from single-star fits ($q=0$) without the Gaia parallax constraint. For both likely-single and likely-binary subsets, the overall metallicity scatter and median offsets are broadly similar to those in panel~(b). For likely binaries, the median shifts in metallicity, $\teff$, and distance modulus are $-0.24$~dex, $-109$~K, and $0.68$~mag, respectively, with $P_{95}=0.56$~dex for metallicity. The median metallicity shift is also negative, opposite in sign to that in panel~(a). Nevertheless, the binned results in the middle and right panels show somewhat larger median metallicity offsets in some metallicity and $\teff$ bins. Taken together, panels~(b) and~(c) show that, without the Gaia parallax constraint, the overall metallicity comparisons are broadly similar whether or not the binary component is included in the models.

These comparisons show that an informative Gaia parallax constraint alone does not ensure an unbiased MDF. When unresolved binaries are fitted as single stars, companion light can cause some systems to be inferred as extremely metal-rich, distorting the metal-rich tail. Removing the parallax constraint makes these outliers less prominent, but does not show that the resulting metallicities are more accurate: substantial changes in individual metallicity estimates remain in the alternative fits. Reliable MDF analyses therefore require either modeling companion light or identifying likely binaries for exclusion. If binaries are included, the larger scatter in their inferred metallicities should also be accounted for.

\section{Level 3: Survey-specific Calibration}\label{sec:level3}

The Level~2 calibration establishes a common spectral model tied to Gaia XP, but residual discrepancies can remain when these spectra are integrated through the passbands of other photometric surveys. We therefore introduce an additional calibration stage, Level~3, to account for survey-specific differences in S-PLUS and LSST photometry. Following the empirical approach adopted for Level~2, we examine the residuals relative to the model predictions, derive corrections using stars with spectroscopic constraints, and repeat the stellar-parameter inference to assess whether the corrections improve agreement with the spectroscopic reference scales. These adjustments are applied to the predicted survey photometry while retaining the underlying stellar models and the common Level~2 spectral calibration.

For the Level~3 comparisons, we adopt survey-specific reduced-$\chi^2$ cuts, retaining converged fits with reduced $\chi^2<30$ for S-PLUS and reduced $\chi^2<20$ for LSST. These conservative limits exclude the high-$\chi^2$ tails of the Level~2 fit distributions, whose median reduced-$\chi^2$ values are approximately 5 for S-PLUS $\cap$ GALAH, 10 for S-PLUS $\cap$ SDSS, and 1.8 for LSST $\cap$ SDSS. We apply the same cutoff before and after calibration within each survey.

\subsection{Level 3a: Survey-specific Calibration for S-PLUS}\label{sec:level3a}

\begin{figure*}
\centering
\includegraphics[width=\textwidth]{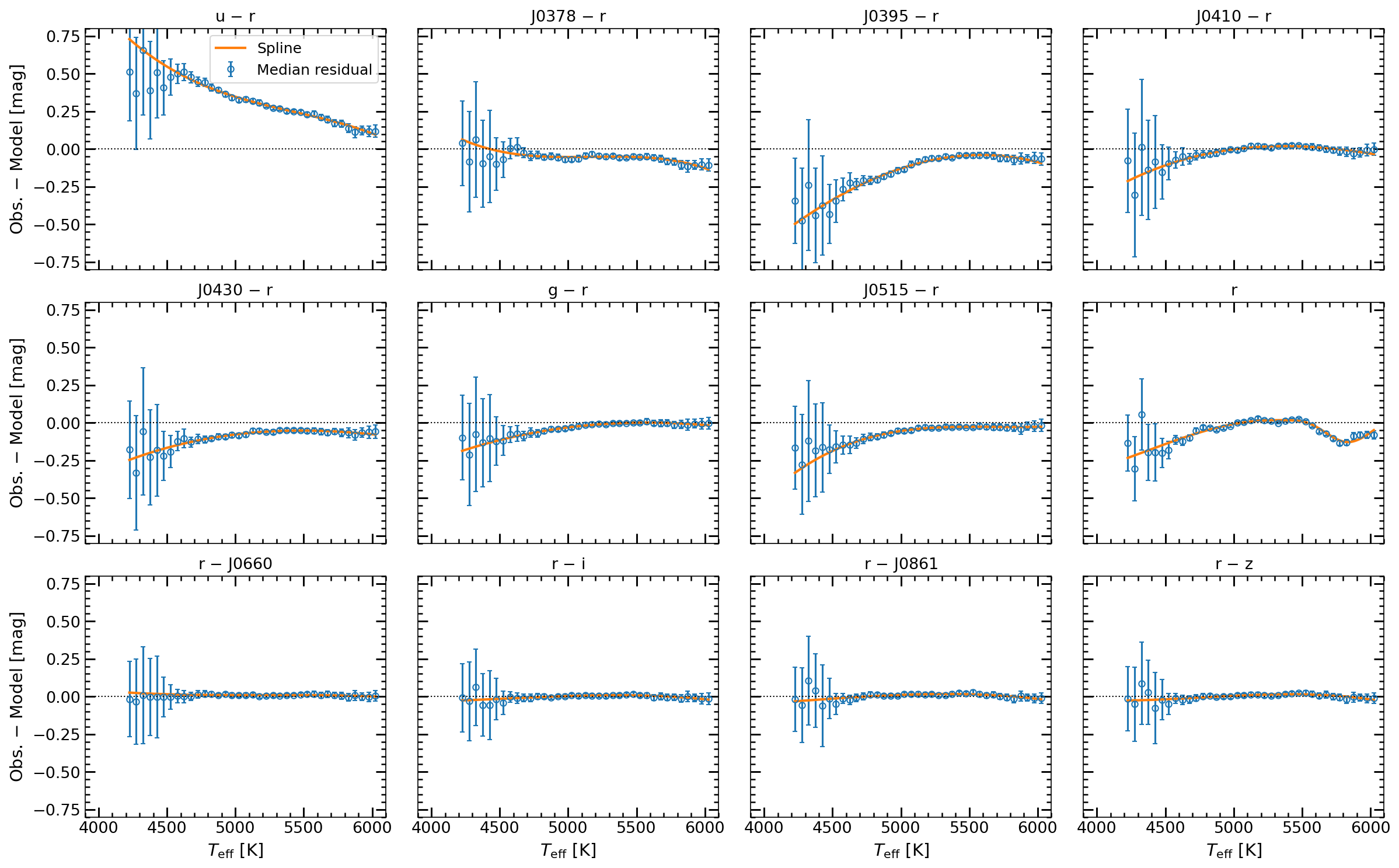}
\caption{Residuals between the observed S-PLUS DR4 photometry and the Level~2 model predictions as a function of spectroscopic $\teff$ for the GALAH sample. Colors are defined relative to the $r$ band. The $r$-band panel shows the magnitude residual that constrains the overall photometric normalization, while the color residuals describe differences in the relative spectral shape. Circles indicate the median residuals in bins of $\teff$, and the error bars indicate the nMAD. The orange curves show spline fits to the median residuals used to characterize the temperature-dependent corrections for the Level~3a calibration.}
\label{fig:lev3a_residual_teff}
\end{figure*}

\begin{figure*}
\centering
\includegraphics[width=\textwidth]{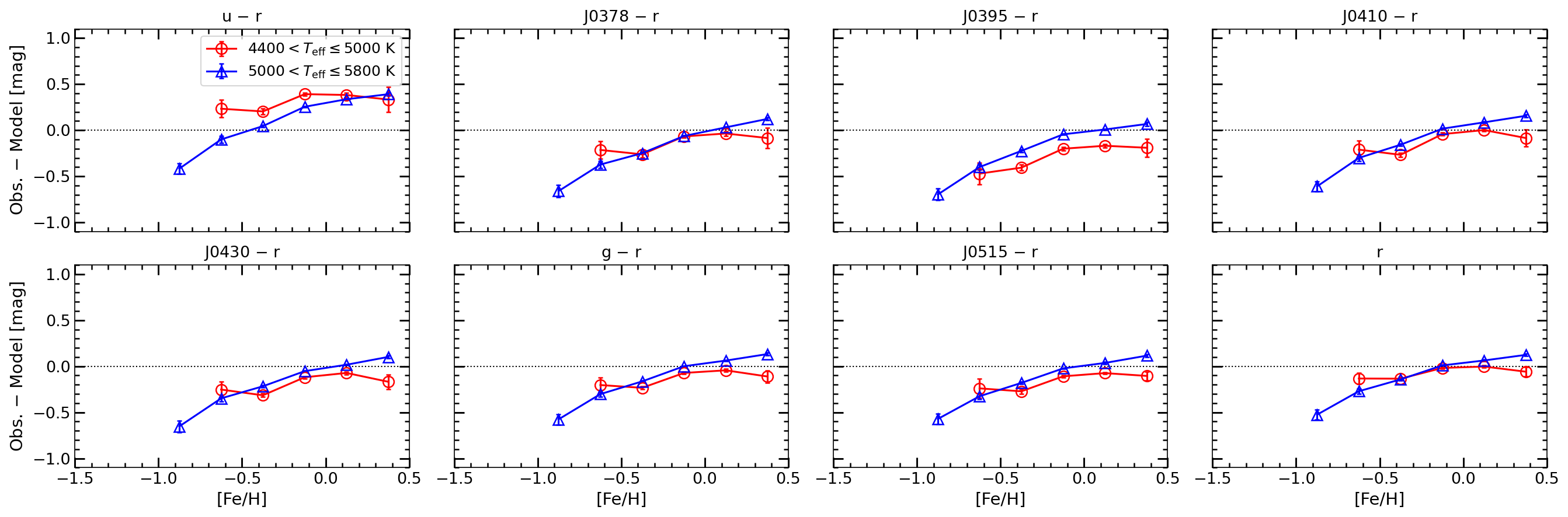}
\caption{Same as Figure~\ref{fig:lev3a_residual_teff}, but showing the residuals as a function of spectroscopic [Fe/H]. Red circles and blue triangles represent stars with $4400 < \teff \leq 5000$~K and $5000 < \teff \leq 5800$~K, respectively. The symbols indicate the median residuals in bins of [Fe/H], and the error bars indicate the nMAD.}
\label{fig:lev3a_residual_feh}
\end{figure*}

\begin{figure*}
\centering
\begin{subfigure}{\textwidth}
    \centering
    \includegraphics[height=5cm]{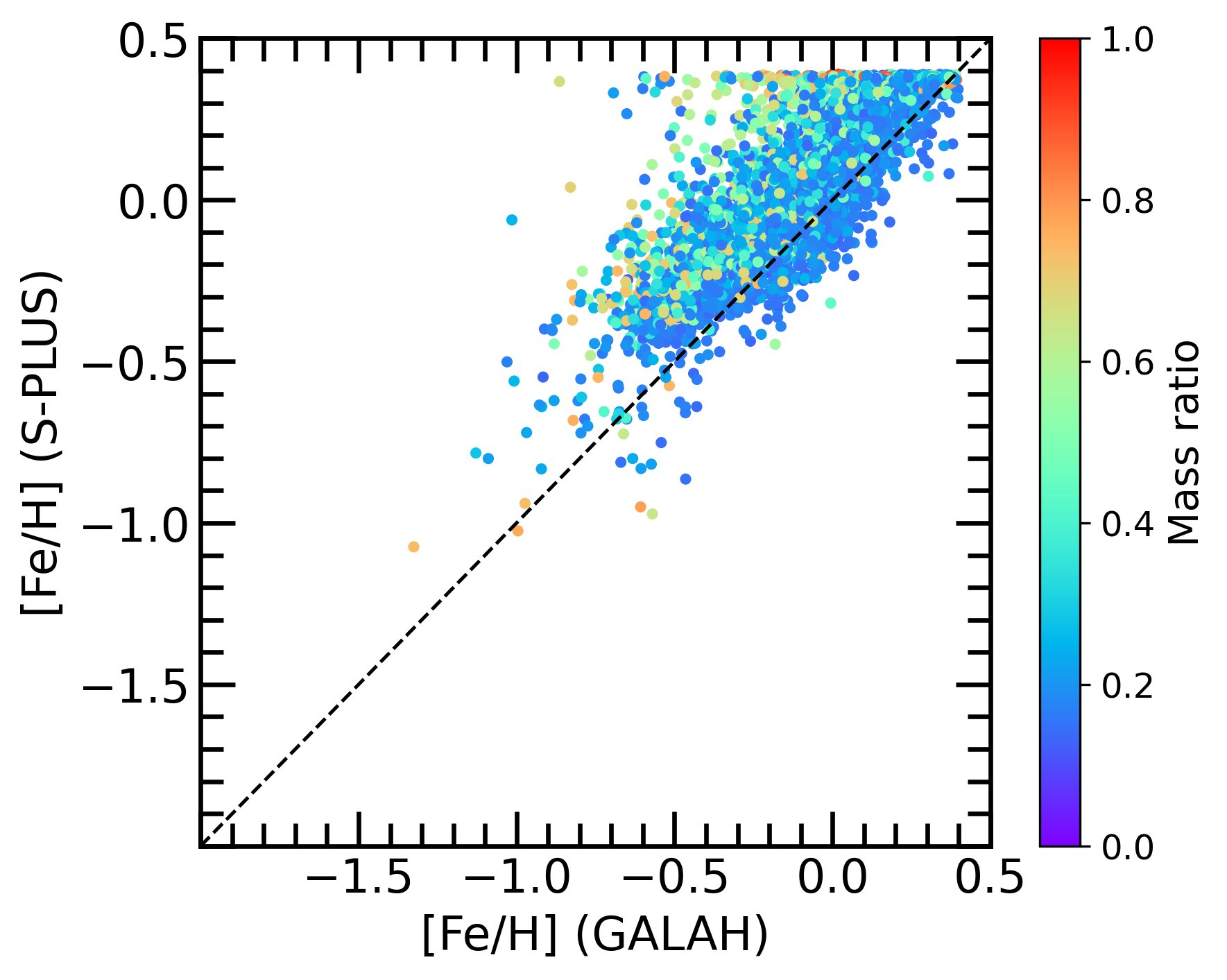}
    \includegraphics[height=5cm]{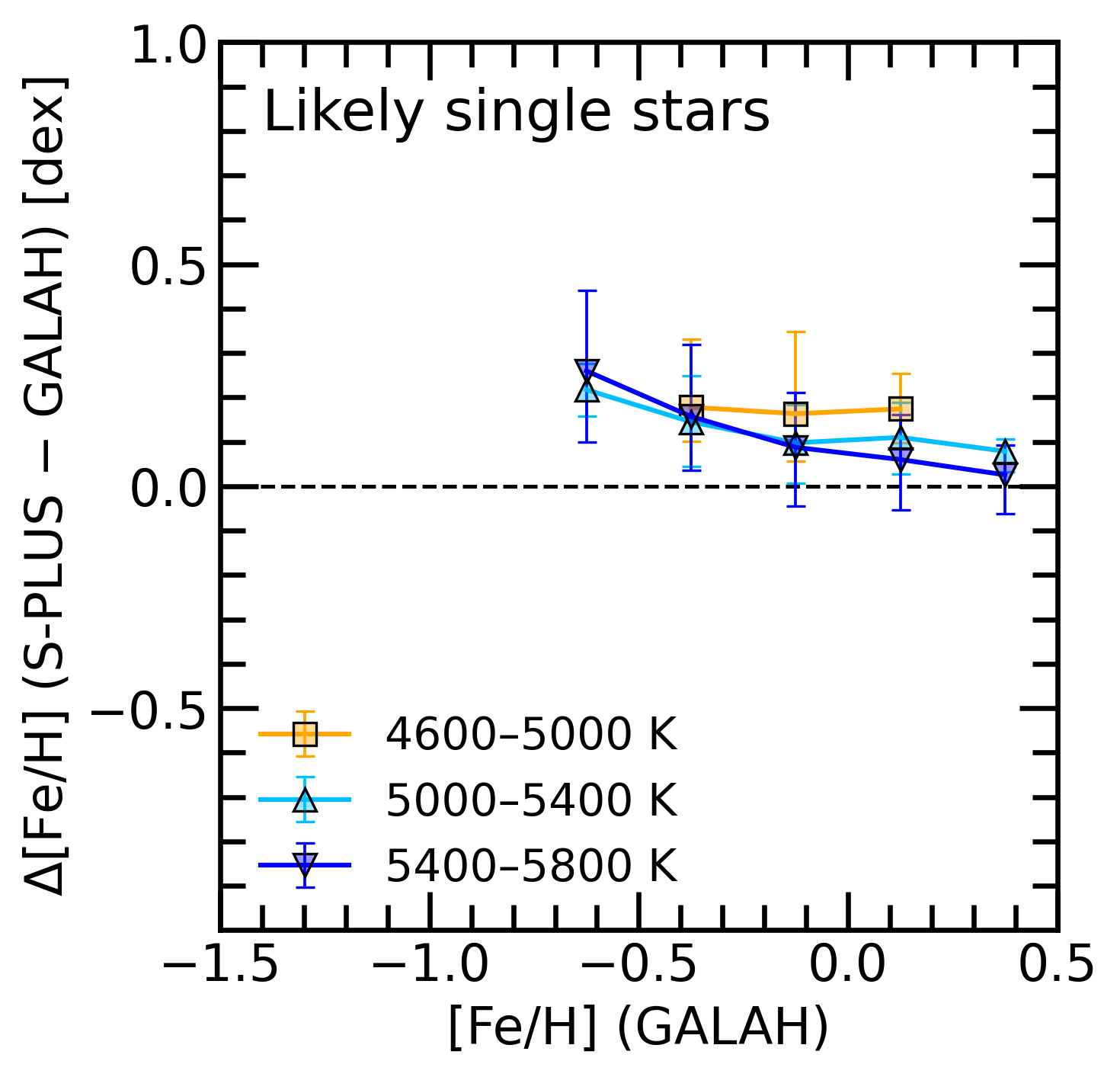}
    \includegraphics[height=5cm]{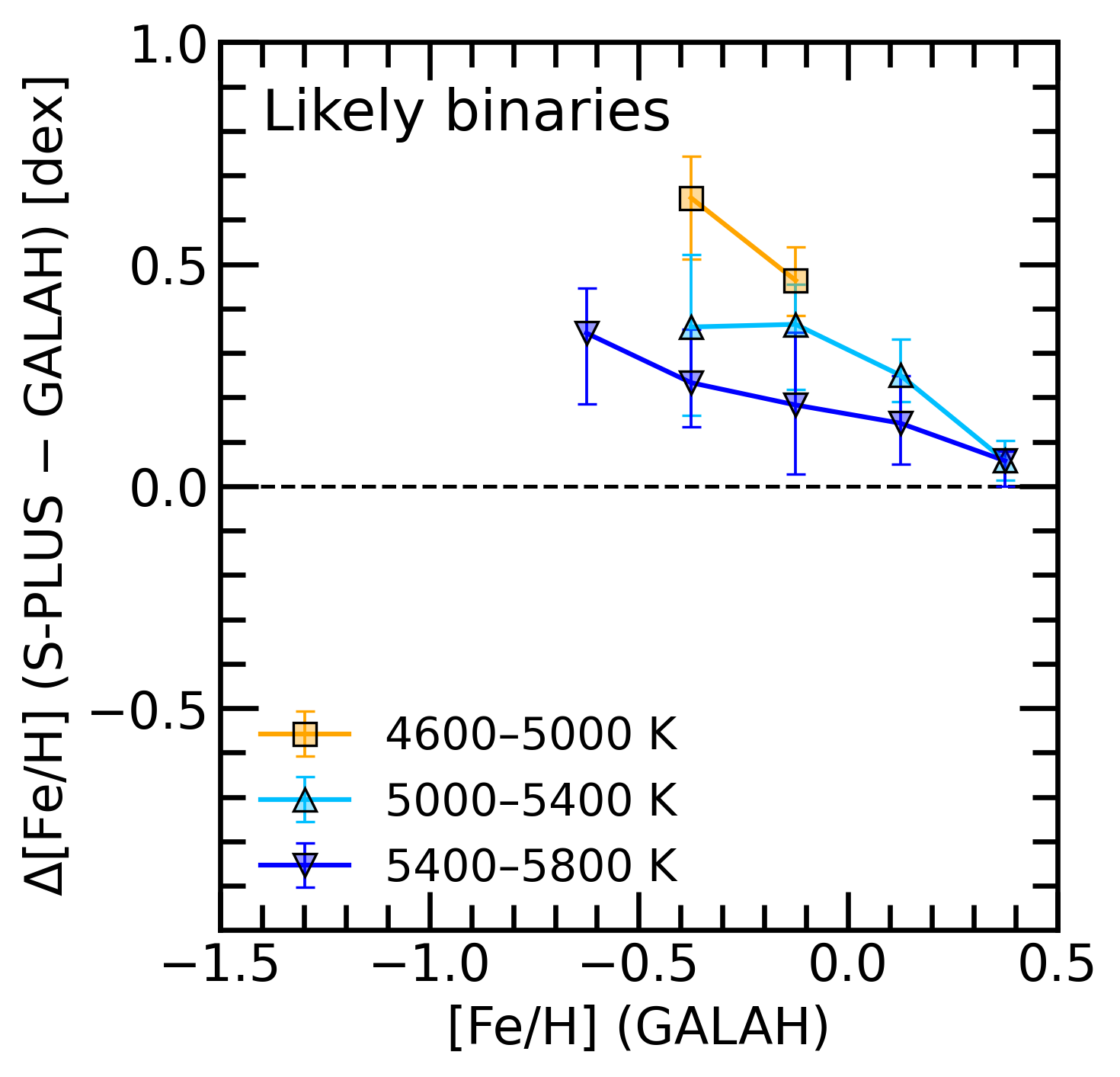}
    \caption{S-PLUS $\cap$ GALAH: Level~2}
\end{subfigure}
\vspace{1em}
\begin{subfigure}{\textwidth}
    \centering
    \includegraphics[height=5cm]{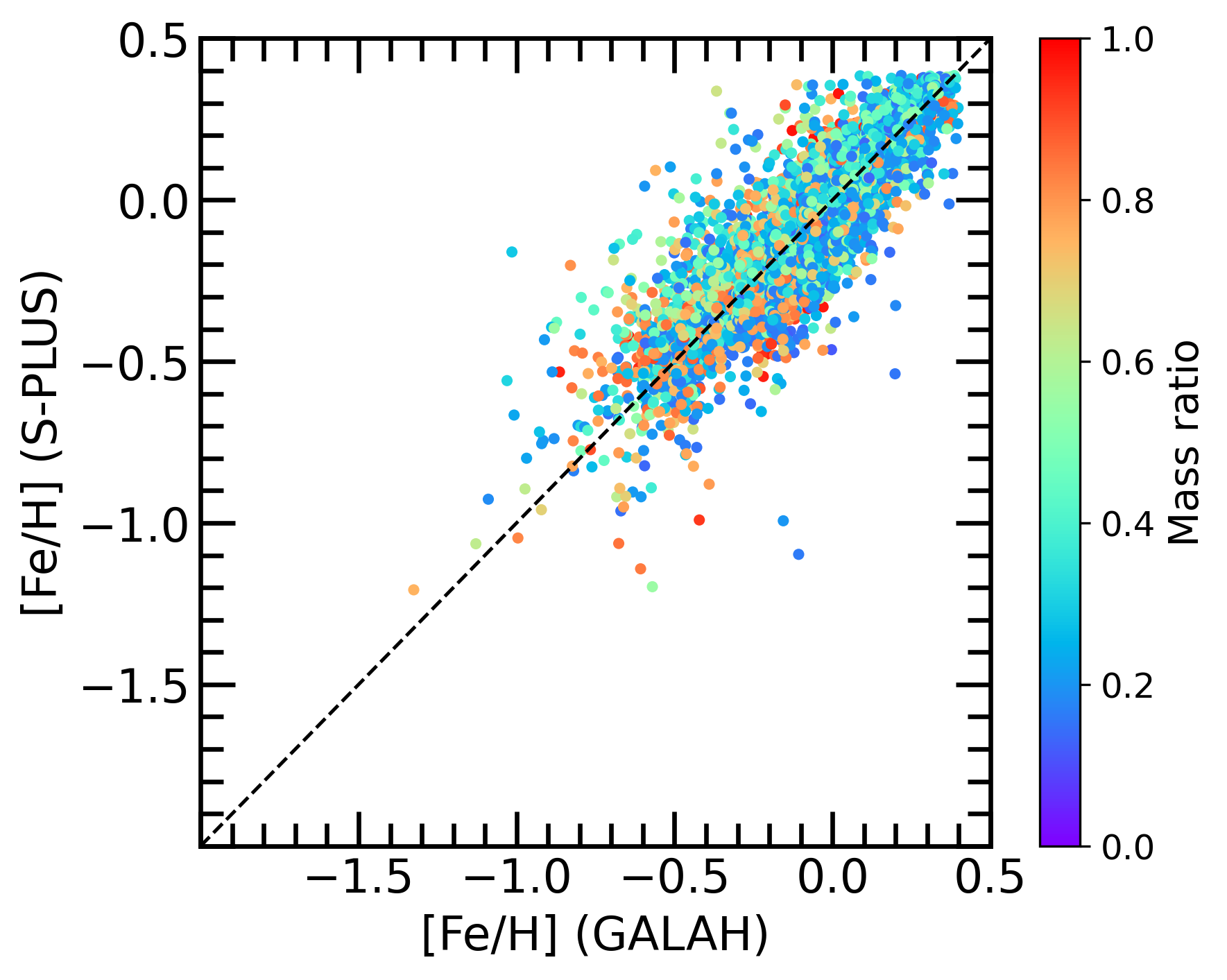}
    \includegraphics[height=5cm]{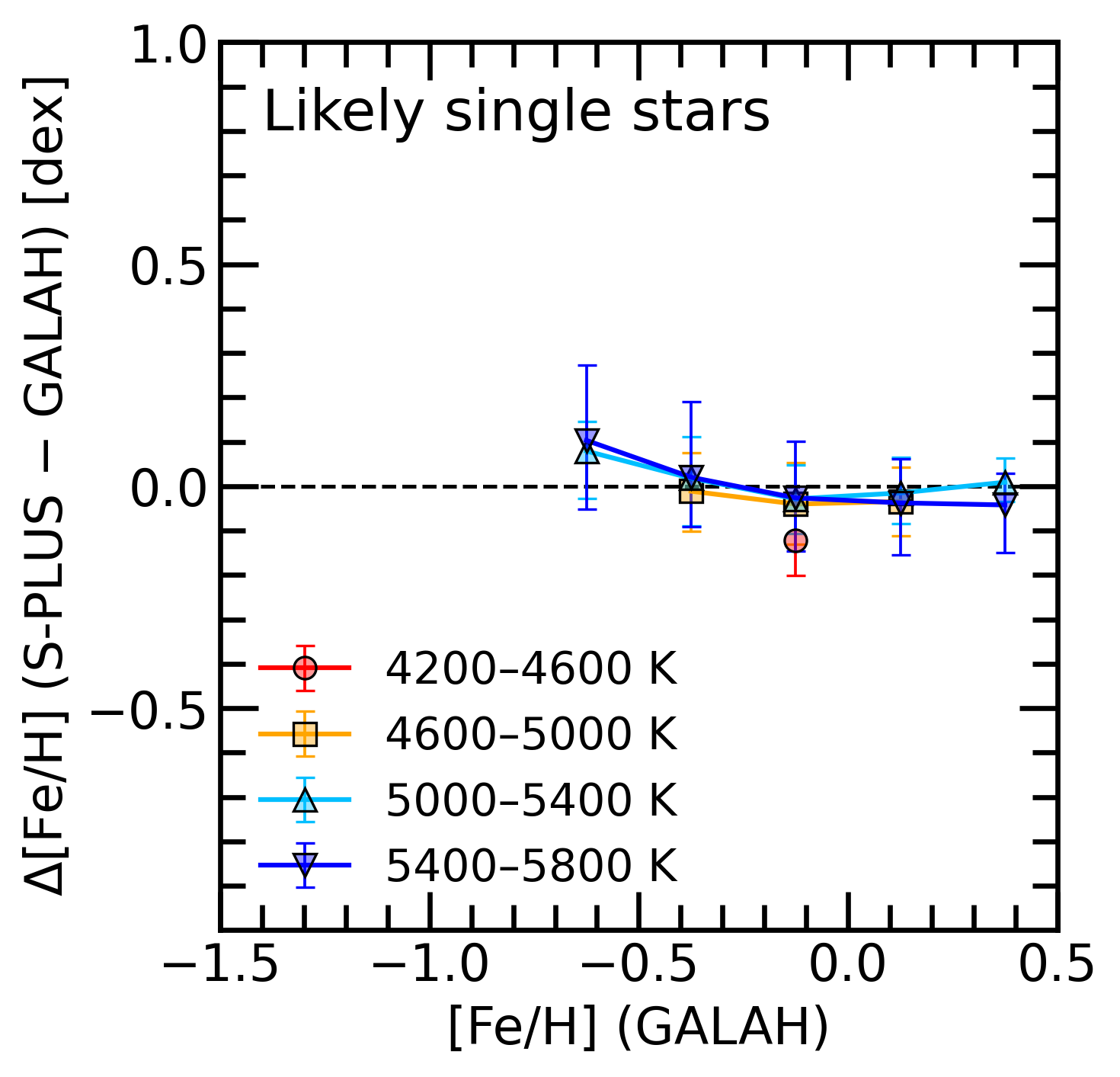}
    \includegraphics[height=5cm]{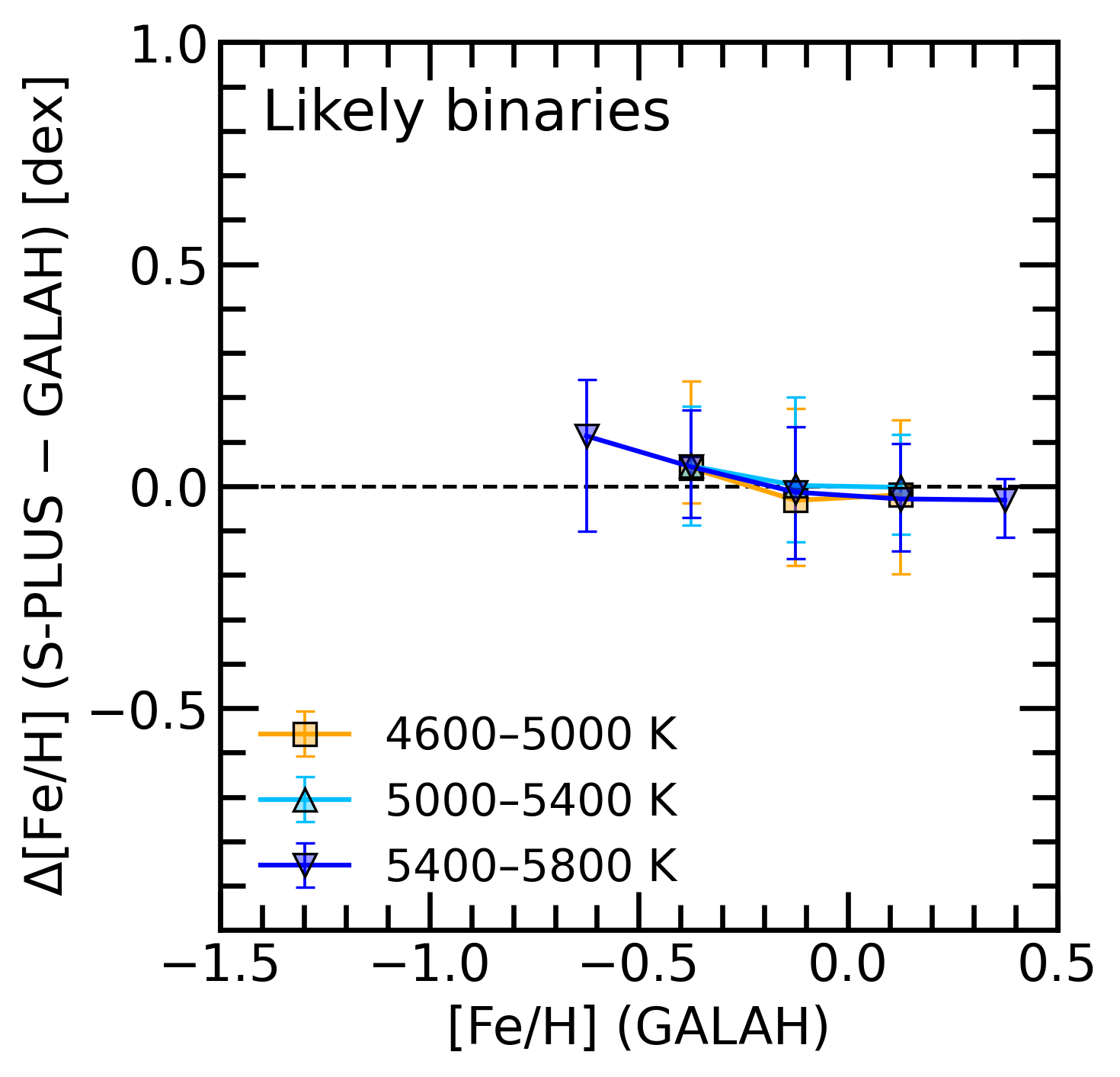}
    \caption{S-PLUS $\cap$ GALAH: Level~3a}
\end{subfigure}
\caption{Comparison of metallicities inferred from S-PLUS DR4 photometry with GALAH spectroscopic metallicities for stars with $4200 < \teff \leq 5800$~K, before (top row; Level~2) and after (bottom row; Level~3a) the survey-specific calibration. Left: inferred versus spectroscopic metallicities, with points colored by the mass ratio inferred at each calibration level. Middle and right: metallicity residuals, defined as the S-PLUS estimates minus the GALAH values, for likely single stars ($q<0.4$) and likely binaries ($q\geq0.4$), respectively. The $\teff$ intervals, metallicity binning, percentile bars, and minimum bin counts follow Figure~\ref{fig:lev2_valid_galah}. Diagonal dashed lines indicate equality, and horizontal dashed lines indicate zero residual. Both rows use the same parent reference sample, but selection and mass-ratio classification are applied separately at each calibration level.}
\label{fig:lev3a_valid_galah}
\end{figure*}

\begin{figure*}
\centering
\begin{subfigure}{\textwidth}
    \centering
    \includegraphics[height=5cm]{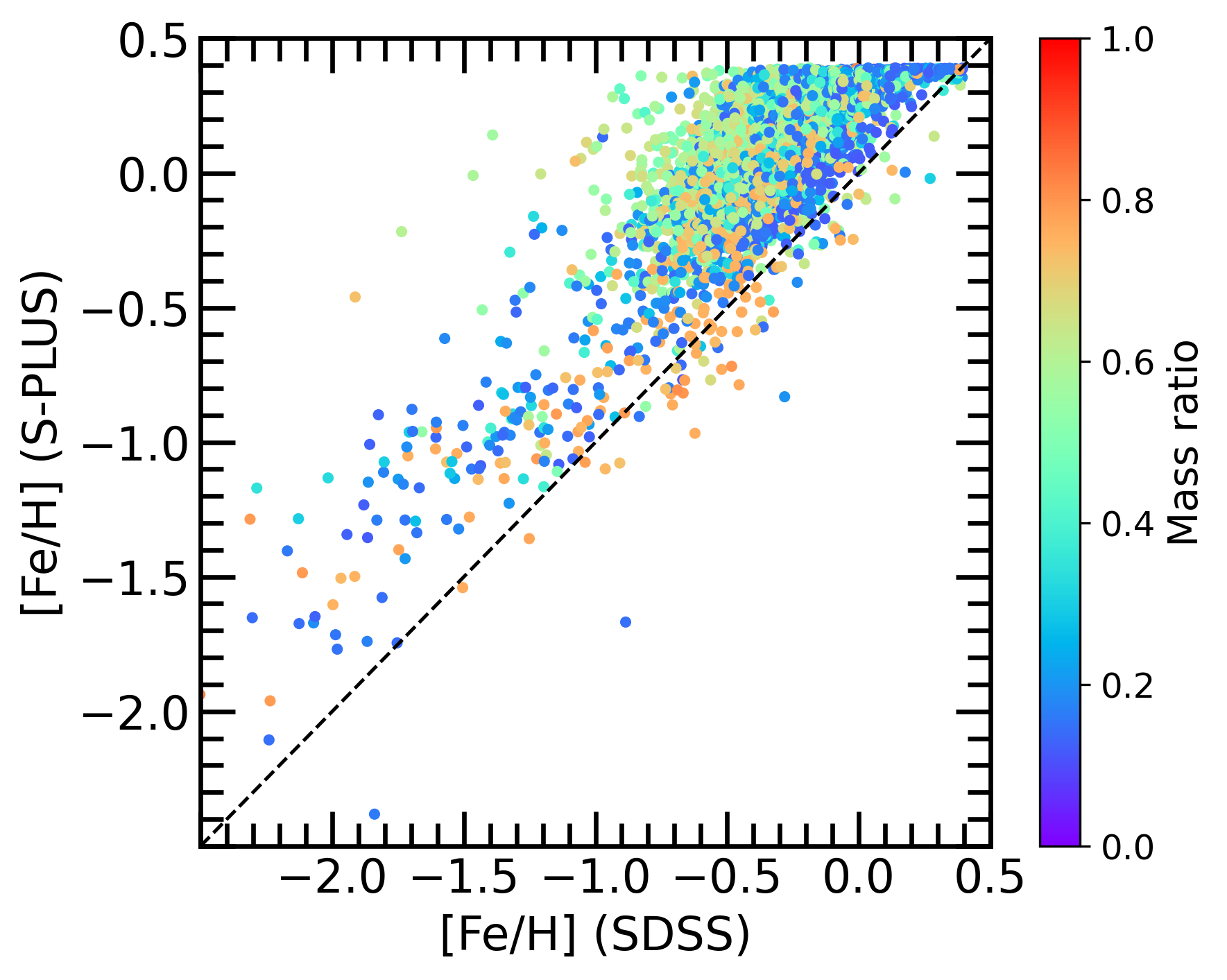}
    \includegraphics[height=5cm]{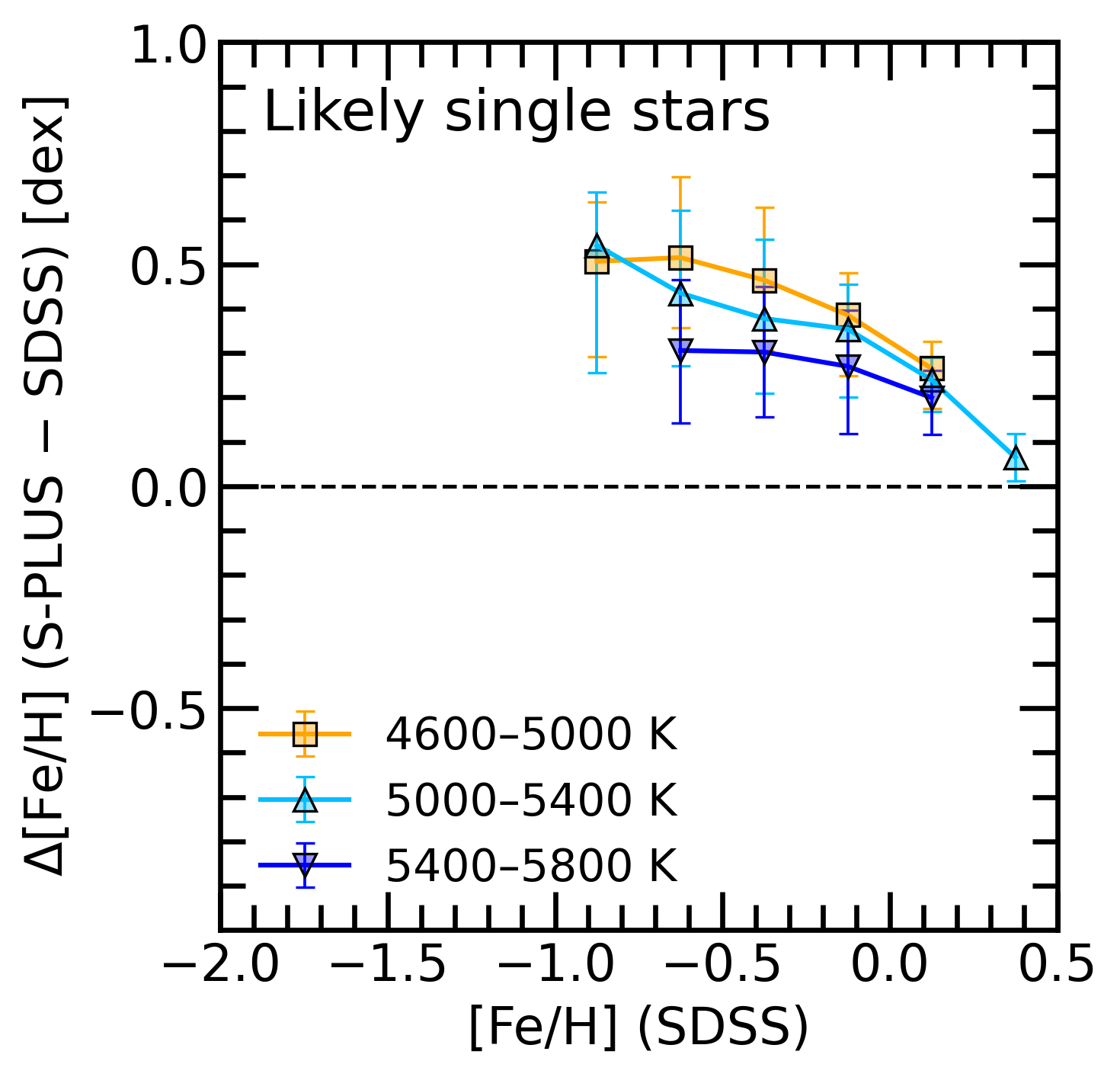}
    \includegraphics[height=5cm]{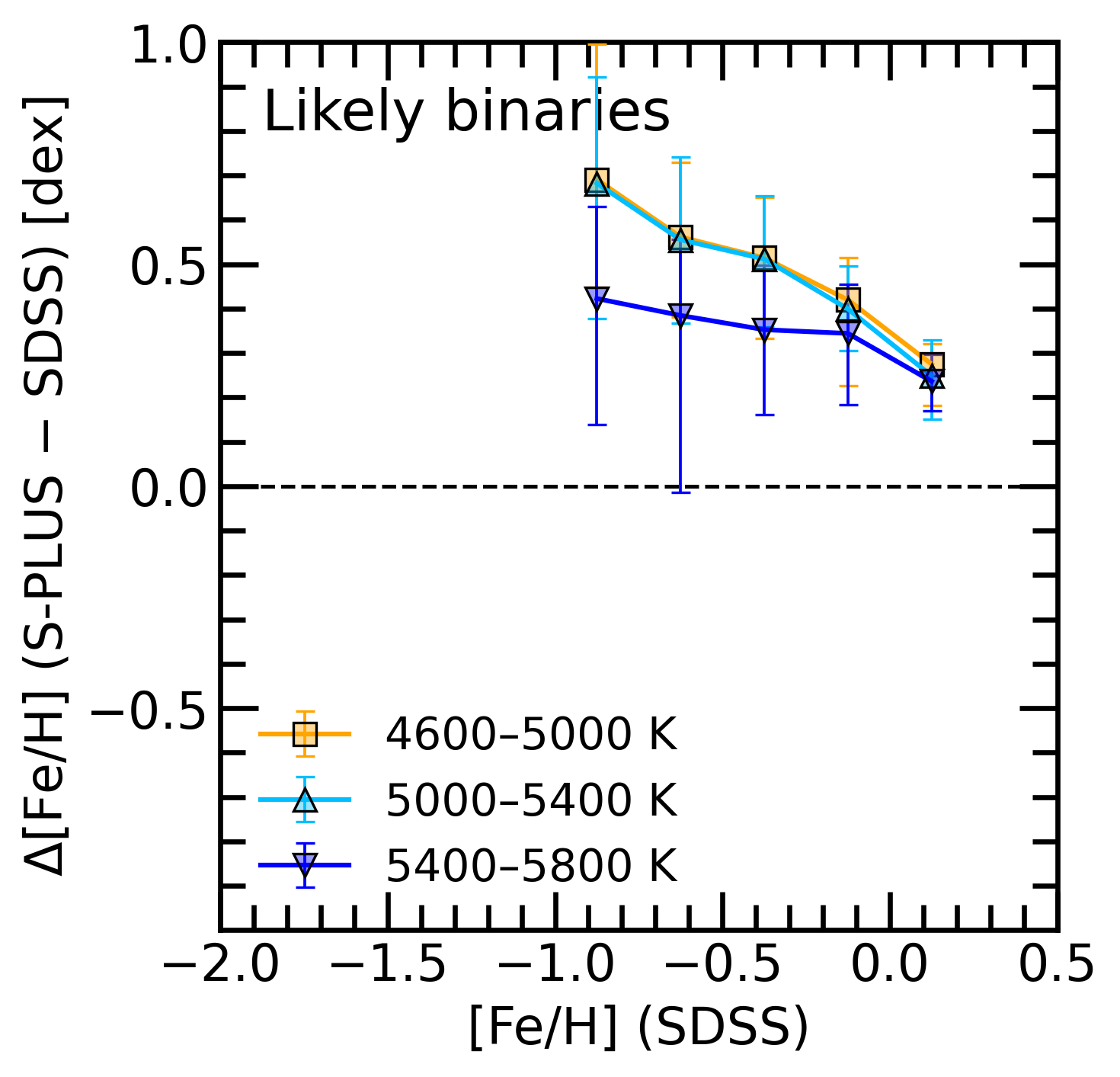}
    \caption{S-PLUS $\cap$ SDSS: Level~2}
\end{subfigure}
\vspace{1em}
\begin{subfigure}{\textwidth}
    \centering
    \includegraphics[height=5cm]{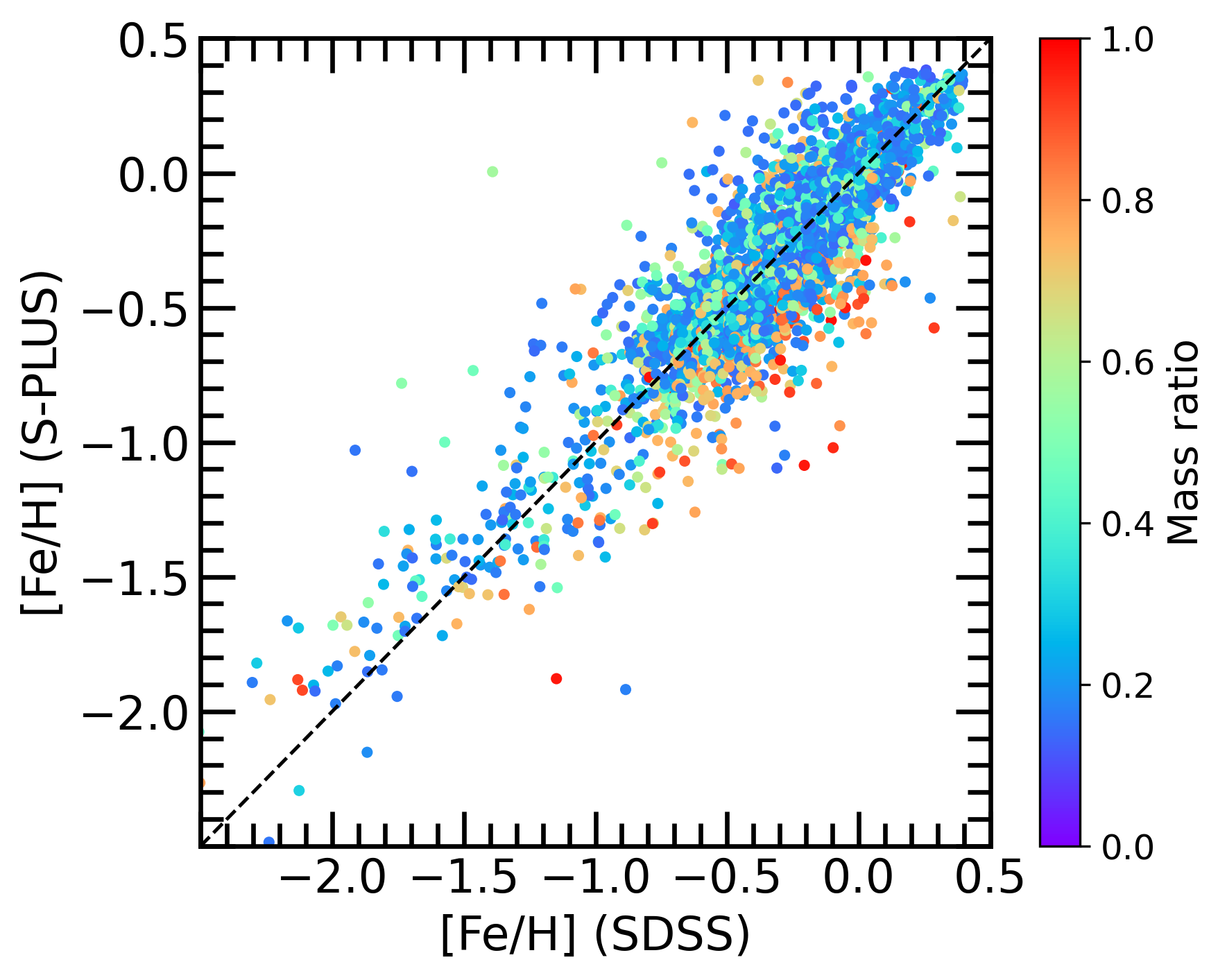}
    \includegraphics[height=5cm]{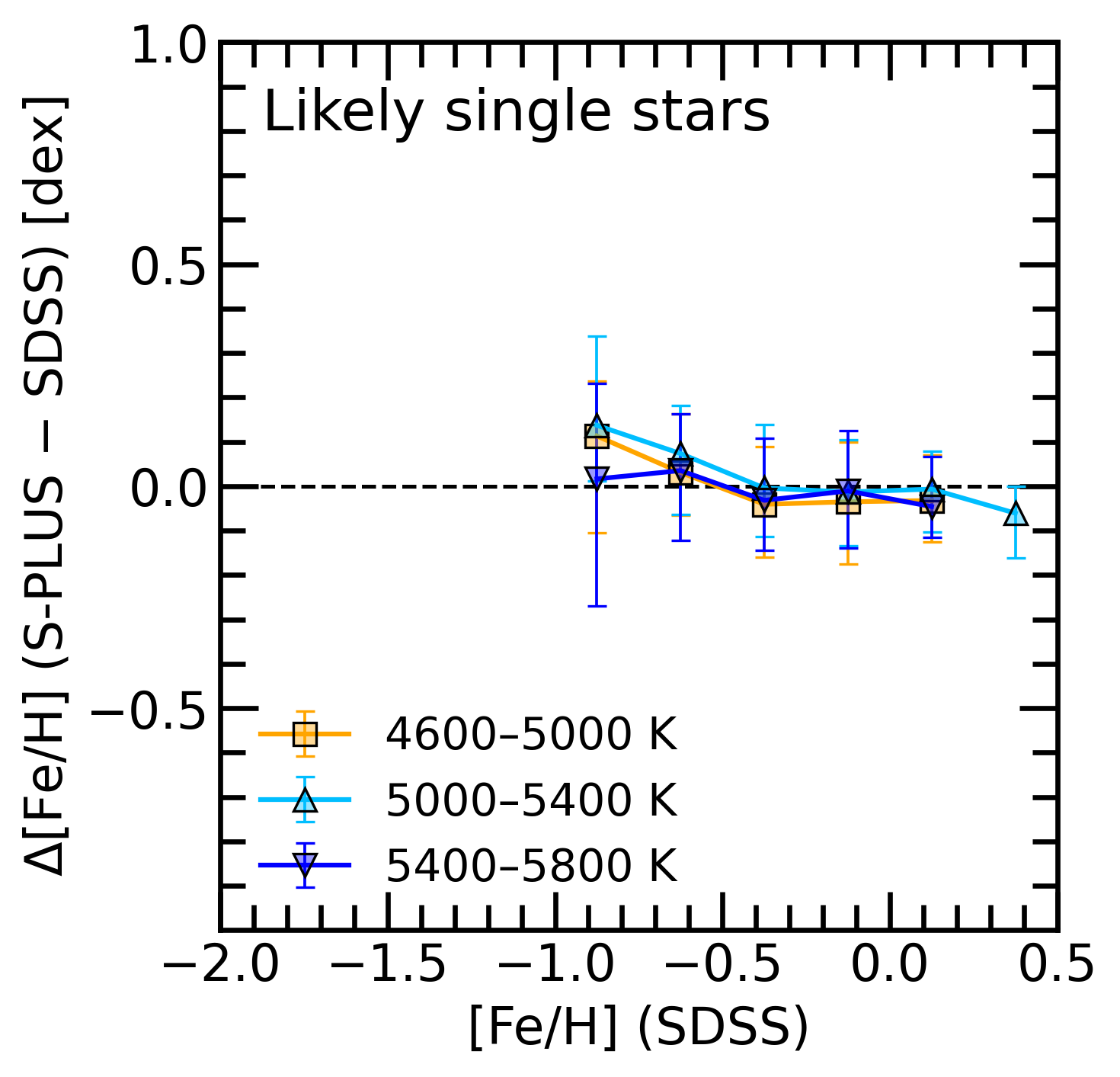}
    \includegraphics[height=5cm]{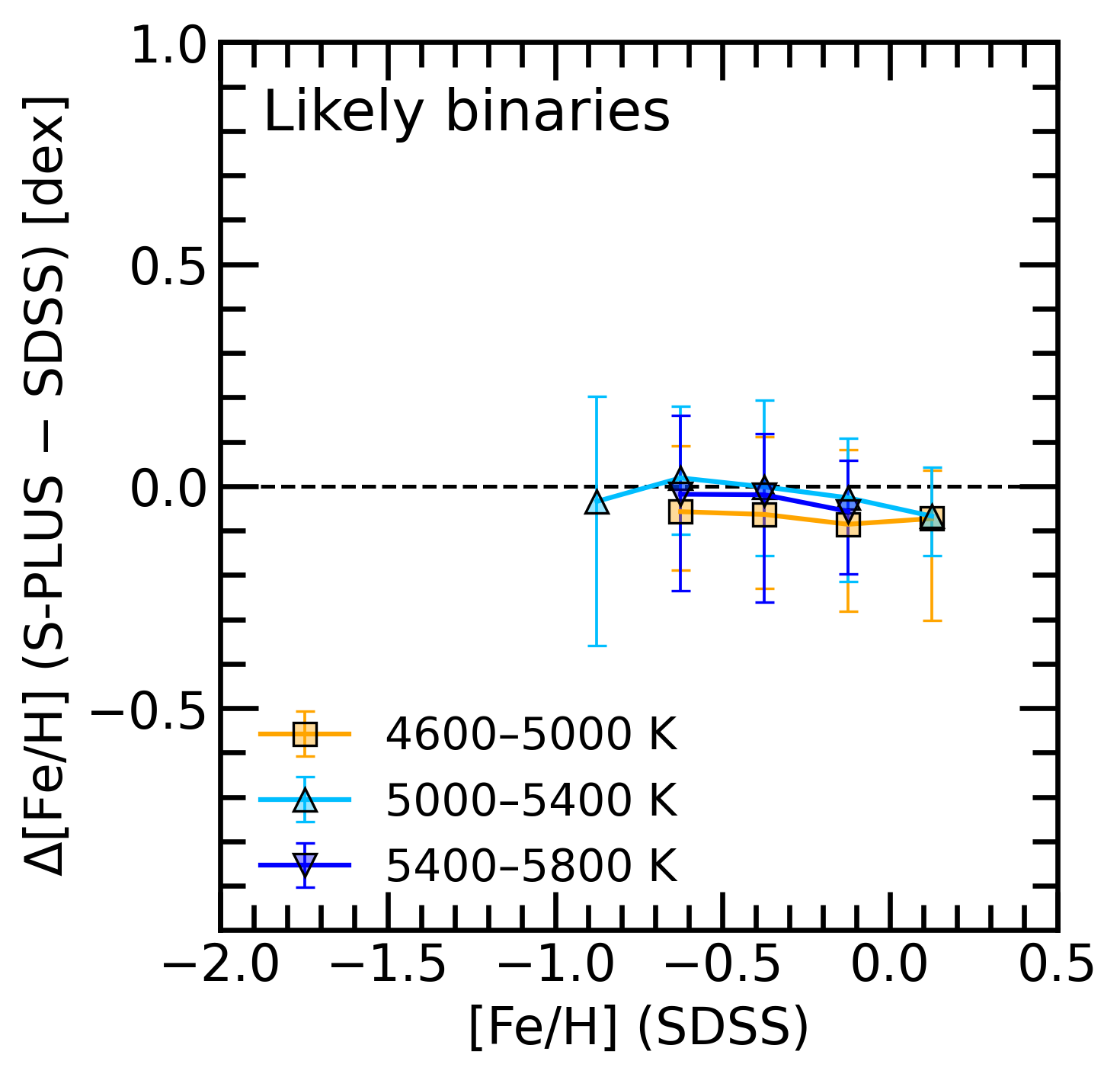}
    \caption{S-PLUS $\cap$ SDSS: Level~3a}
\end{subfigure}
\caption{Same as Figure~\ref{fig:lev3a_valid_galah}, but for the S-PLUS $\cap$ SDSS sample. Metallicities are compared with the SDSS spectroscopic values, and residuals are defined as the S-PLUS estimates minus the SDSS values.}
\label{fig:lev3a_valid_sdss}
\end{figure*}

\begin{deluxetable*}{lcccc}
\center
\tablecaption{Performance of the Level~3a Calibration\label{tab:level3a}}
\tablehead{
& \multicolumn{2}{c}{S-PLUS $\cap$ GALAH} &
\multicolumn{2}{c}{S-PLUS $\cap$ SDSS} \\
\cline{2-3}\cline{4-5}
\colhead{Statistic} &
\colhead{Level~2} &
\colhead{Level~3a} &
\colhead{Level~2} &
\colhead{Level~3a}
}
\startdata
$N_{\rm ref}$          & \multicolumn{2}{c}{4913} & \multicolumn{2}{c}{3997} \\
$N_{\rm success}$ & 4813 (98.0\%)   & 4820 (98.1\%) & 3727 (93.2\%)  & 3805 (95.2\%) \\
$N_{\rm single}$    & 4005 (81.5\%)    & 3299 (67.1\%) & 1849 (46.3\%)  & 2648 (66.2\%) \\
\hline
\multicolumn{5}{c}{Likely single stars ($q<0.4$)} \\
\hline
Median $\Delta \mathrm{[Fe/H]}$ (dex)  & 0.13  & -0.01  & 0.38  & 0.00 \\
nMAD ([Fe/H]) (dex)                                & 0.13  & 0.12  & 0.17  & 0.14 \\
Median $\Delta \teff$ (K)                         & 9       & -3      & 216   & 43 \\
nMAD ($\teff$) (K)                                   & 87     & 59     & 87      & 73 \\
\hline
\multicolumn{5}{c}{Likely binaries ($q\geq0.4$)} \\
\hline
Median $\Delta \mathrm{[Fe/H]}$ (dex)  & 0.31  & 0.03  & 0.44  & -0.03 \\
nMAD ([Fe/H]) (dex)                               & 0.19  & 0.16  & 0.18  & 0.18 \\
Median $\Delta \teff$ (K)                         & 177   & 85     & 263   & 99 \\
nMAD ($\teff$) (K)                                  & 123    & 96     & 90     & 90 \\
\hline
\multicolumn{5}{c}{All selected stars ($0\leq q\leq1$)} \\
\hline
Median $\Delta \mathrm{[Fe/H]}$ (dex)  & 0.15  & 0.00   & 0.41  & -0.01 \\
nMAD ([Fe/H]) (dex)                                & 0.15 & 0.13  & 0.18  & 0.15 \\
Median $\Delta \teff$ (K)                         & 31     & 19     & 242   & 58 \\
nMAD ($\teff$) (K)                                   & 113   & 76     & 91     & 80 \\
\enddata
\tablecomments{Definitions follow Table~\ref{tab:level2}, except that the fit-quality criterion is reduced $\chi^2<30$.}\end{deluxetable*}

The S-PLUS $\cap$ GALAH sample contains $4{,}935$ stars, substantially fewer than the XP $\cap$ GALAH sample examined above. The S-PLUS $\cap$ SDSS sample is also smaller than the XP $\cap$ SDSS sample, containing $4{,}025$ matched stars. We use the S-PLUS $\cap$ GALAH sample to derive the survey-specific corrections that define the Level~3a models for S-PLUS DR4, and the S-PLUS $\cap$ SDSS sample to validate them.

Figure~\ref{fig:lev3a_residual_teff} shows the differences between the observed S-PLUS photometry and the Level~2 predictions as a function of spectroscopic $\teff$ for stars in the S-PLUS $\cap$ GALAH sample. Colors are defined relative to the $r$ band, while the $r$-band panel separately shows the magnitude residual that constrains the overall photometric normalization. The most prominent discrepancy is in $u-r$: the observed colors are systematically redder than the model predictions, with an offset that increases toward lower temperatures. Over approximately $4500$--$5500$~K, the median $u-r$ residual is about $0.2$--$0.5$~mag. The $r$-band residual is substantially smaller over this interval and remains close to zero through much of the warmer part of the sample. The large $u-r$ discrepancy therefore primarily reflects a mismatch in the predicted $u$-band photometry rather than an error in the overall normalization. Several other blue passbands also exhibit temperature-dependent residuals, whereas the colors involving passbands redward of $r$ remain comparatively close to the Level~2 predictions.

The prominence of the S-PLUS $u-r$ residual is particularly informative in comparison with the LSST results presented in the following subsection. The same Level~2 spectral models yield substantially smaller $u-r$ residuals for LSST over much of the overlapping temperature range, especially toward the cooler end. This contrast suggests a survey-specific contribution to the S-PLUS discrepancy, potentially associated with its photometric calibration or the adopted passband response. Because the two comparisons involve different passbands and spectroscopic reference samples, they do not uniquely isolate the source of the discrepancy. Nevertheless, the contrast motivates an additional empirical correction for S-PLUS rather than a survey-independent adjustment to the near-UV portion of the Level~2 spectra.

Figure~\ref{fig:lev3a_residual_feh} shows the Level~2 residuals as a function of spectroscopic [Fe/H]. In several passbands, the two $\teff$ intervals show similar metallicity-dependent patterns over the range sampled by both groups. This residual structure could motivate corrections that depend on both $\teff$ and [Fe/H]. In this section, however, we test a survey-specific correction that depends on $\teff$, following the approach adopted for the Level~2 calibration, and assess whether it improves the recovery of spectroscopic metallicities. We use the spline fits in Figure~\ref{fig:lev3a_residual_teff} to correct the predicted S-PLUS colors and the $r$-band magnitude as functions of $\teff$. We then apply these adjustments to the S-PLUS predictions while retaining the underlying stellar models and the common Level~2 spectral calibration, and repeat the joint inference of stellar parameters and unresolved companion light.

Figures~\ref{fig:lev3a_valid_galah} and \ref{fig:lev3a_valid_sdss} compare the resulting metallicities with the spectroscopic estimates and show binned residuals separately for likely single stars and likely binaries. Table~\ref{tab:level3a} summarizes the fit counts and residual statistics for both subsets and their combined sample, using the definitions in Table~\ref{tab:level2} with the S-PLUS fit-quality criterion of reduced $\chi^2$.

For the GALAH likely-single subset, the median metallicity residual decreases from $+0.13$ to $-0.01$~dex after applying the Level~3a corrections, while the nMAD remains at $\sim0.12$~dex. The principal improvement in metallicity is therefore the reduction of the systematic offset. The median $\teff$ residual is close to zero at both levels, changing from $+9$ to $-2$~K, while its nMAD decreases from $87$ to $59$~K. These results show that temperature-dependent photometric corrections can improve agreement with the spectroscopic metallicity scale without including an explicit metallicity term in the corrections. Because GALAH supplies the calibration constraints, this comparison measures consistency with the adopted reference scale.

The SDSS sample provides an independent test and extends the comparison toward lower metallicities. Within its likely-single subset, the median metallicity residual decreases from $+0.38$ to $0.00$~dex, while the nMAD decreases from $0.17$ to $0.14$~dex. The median $\teff$ residual also decreases substantially, from $+216$ to $+43$~K, accompanied by a decrease in nMAD from $87$ to $73$~K. As in the GALAH comparison, the reductions in the systematic offsets are more pronounced than those in the dispersion. The improved agreement with an independent spectroscopic sample supports the applicability of the temperature-dependent corrections beyond the GALAH calibration sample, although it does not establish that all remaining metallicity-dependent structure has been removed.

For likely binaries, the median metallicity residual decreases from $+0.31$ to $+0.03$~dex for GALAH and from $+0.44$ to $-0.03$~dex for SDSS. The corresponding nMADs are $\sim0.16$~dex and $\sim0.18$~dex, respectively, with little change after correction. For GALAH likely binaries, the median $\teff$ residual decreases from $+177$ to $+85$~K, while its nMAD decreases from $123$ to $96$~K. For SDSS likely binaries, the median $\teff$ residual decreases from $+263$ to $+99$~K, while the nMAD remains nearly unchanged at $90$~K. The residual panels show that the positive metallicity offsets and much of the separation between temperature intervals are reduced in both mass-ratio subsets, although residual structure persists in some metallicity bins.

The calibration also affects the selection of likely single stars. The overall fit success rates change little, remaining at $98\%$ for GALAH and $\sim95\%$ for SDSS. In contrast, the fraction of reference stars satisfying the likely-single selection decreases from $82\%$ to $67\%$ for GALAH and increases from $46\%$ to $66\%$ for SDSS. These changes indicate that the photometric corrections affect the inferred companion contribution as well as the stellar parameters. Because the selection criteria are applied separately at each level, the residual statistics describe the selected sample at each level rather than a fixed set of stars. Their changes can therefore reflect both revised parameter estimates and changes in sample membership.

The Level~3a results follow the same empirical logic as the Level~2 calibration: correcting coherent temperature-dependent discrepancies in the observables improves agreement with spectroscopic metallicity scales, even when no explicit metallicity term is included in the corrections. For S-PLUS, the particularly large $u-r$ residual and the improvement in the independent SDSS comparison support the need for an additional survey-specific calibration applied on top of the common Level~2 spectral models.

\subsection{Level 3b: Survey-specific Calibration for LSST}\label{sec:lsst}

\begin{figure*}
\centering
\includegraphics[width=\textwidth]{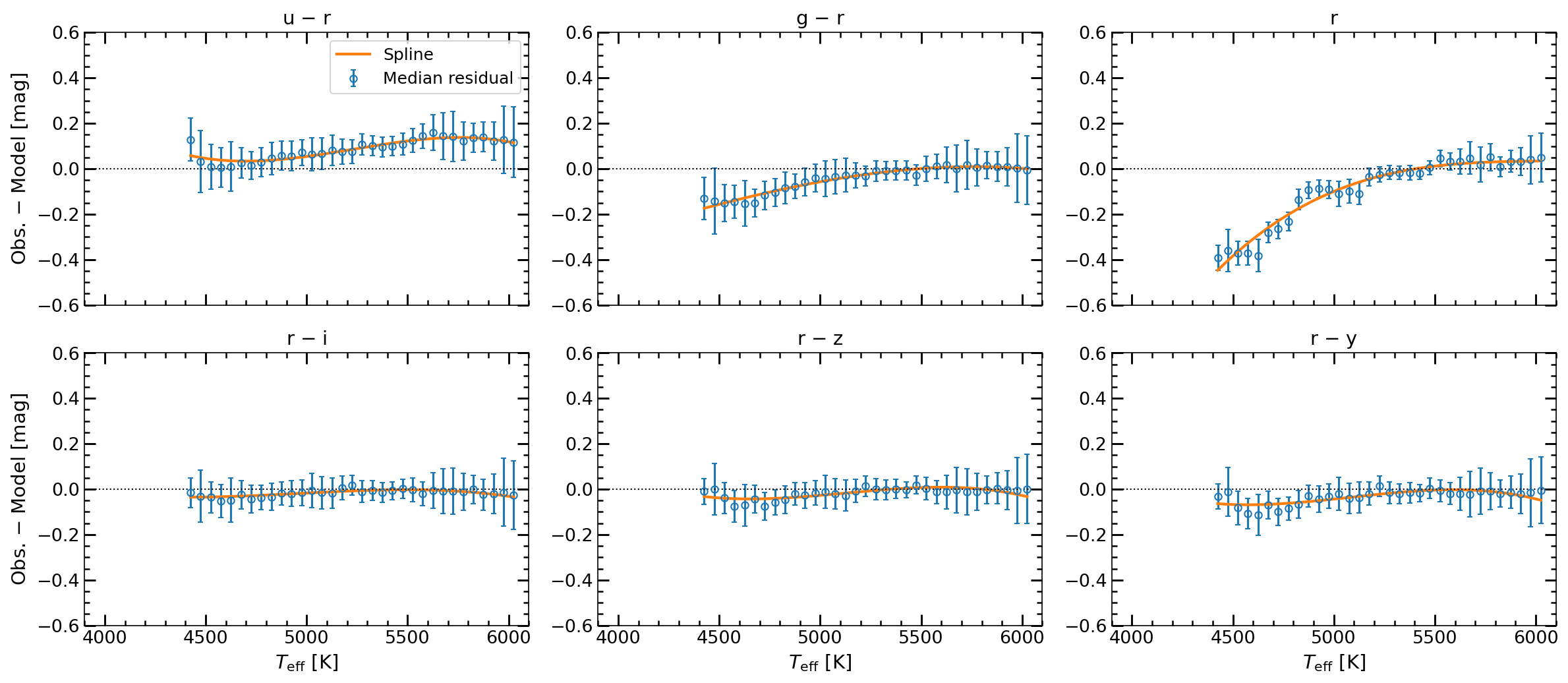}
\caption{Residuals between the observed LSST EDP2 photometry and the Level~2 model predictions as a function of spectroscopic $\teff$ for the SDSS calibration sample. The six panels show residuals in $u-r$, $g-r$, $r$, $r-i$, $r-z$, and $r-y$, respectively. The $r$-band panel shows the magnitude residual that constrains the overall photometric normalization, while the color residuals describe differences in the relative spectral shape. Circles indicate the median residuals in bins of $\teff$, and error bars indicate the nMAD. Orange curves show the spline fits used to derive the temperature-dependent Level~3b corrections.}
\label{fig:lev3b_residual_teff}
\end{figure*}

\begin{figure*}
\centering
\includegraphics[width=\textwidth]{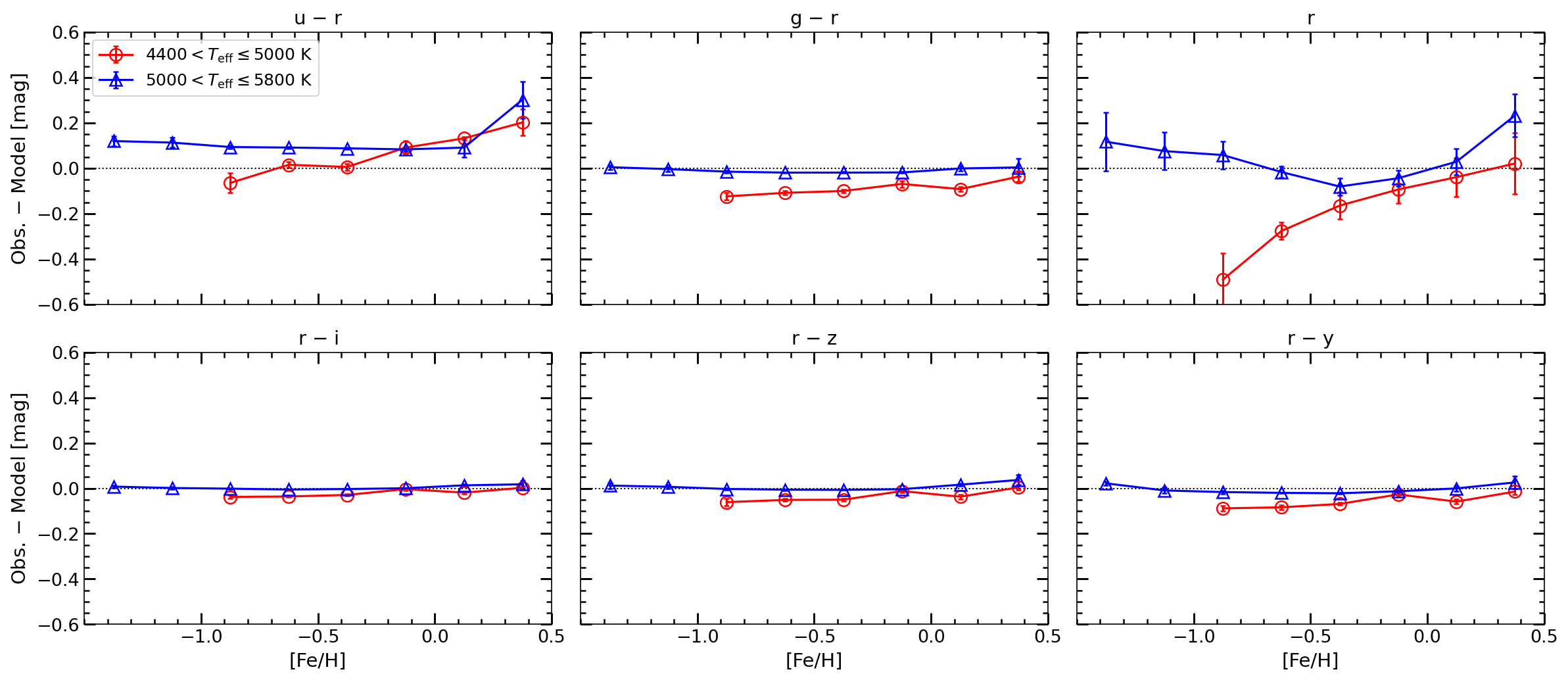}
\caption{Same as Figure~\ref{fig:lev3b_residual_teff}, but showing the uncorrected Level~2 residuals as a function of spectroscopic [Fe/H]. Red circles and blue triangles represent stars with $4400<\teff\leq5000$~K and $5000<\teff\leq5800$~K, respectively. Symbols indicate the median residuals in bins of [Fe/H], and error bars indicate the nMAD.}
\label{fig:lev3b_residual_feh}
\end{figure*}

\begin{figure*}
\centering
\begin{subfigure}{\textwidth}
    \centering
    \includegraphics[height=5cm]{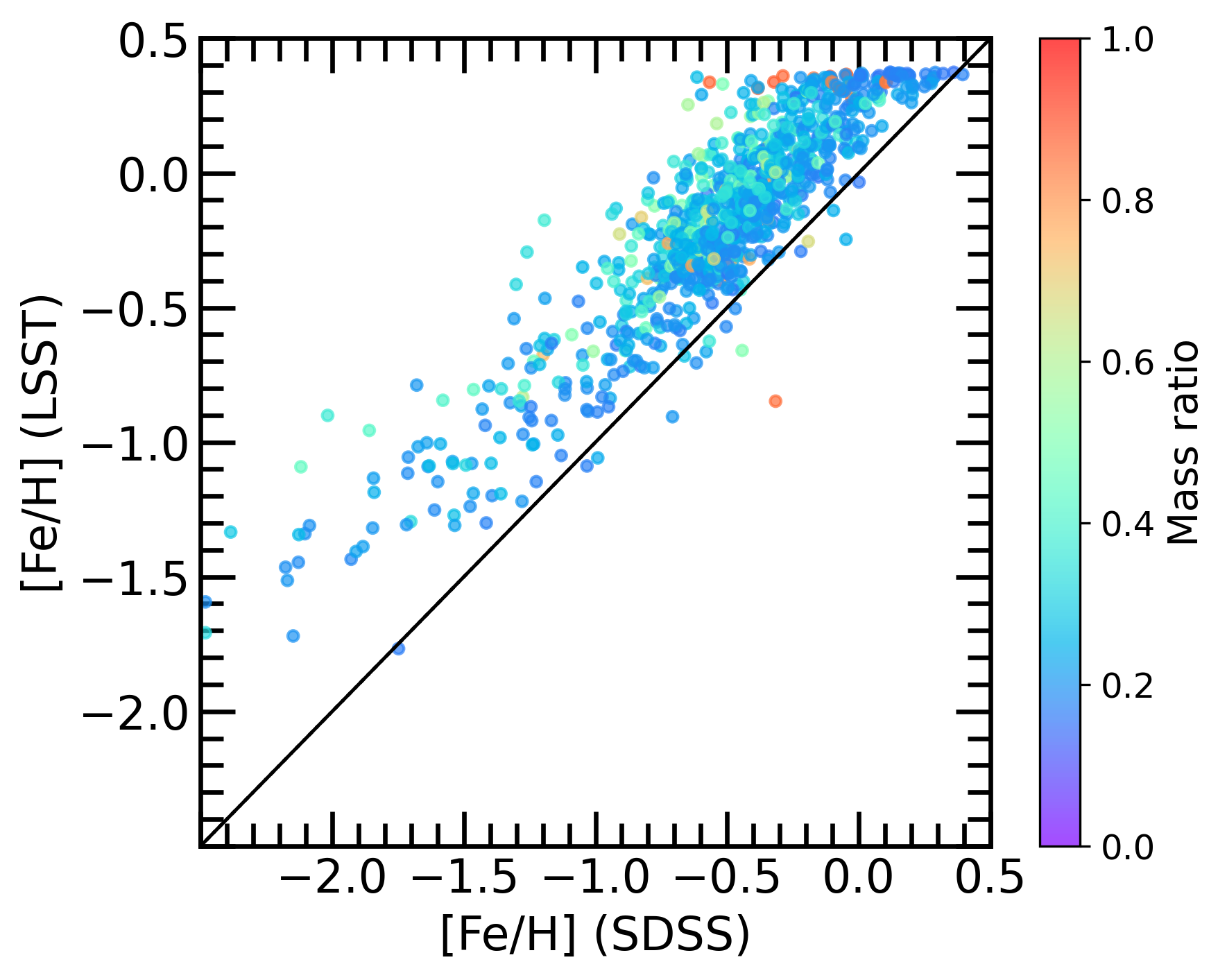}
    \includegraphics[height=5cm]{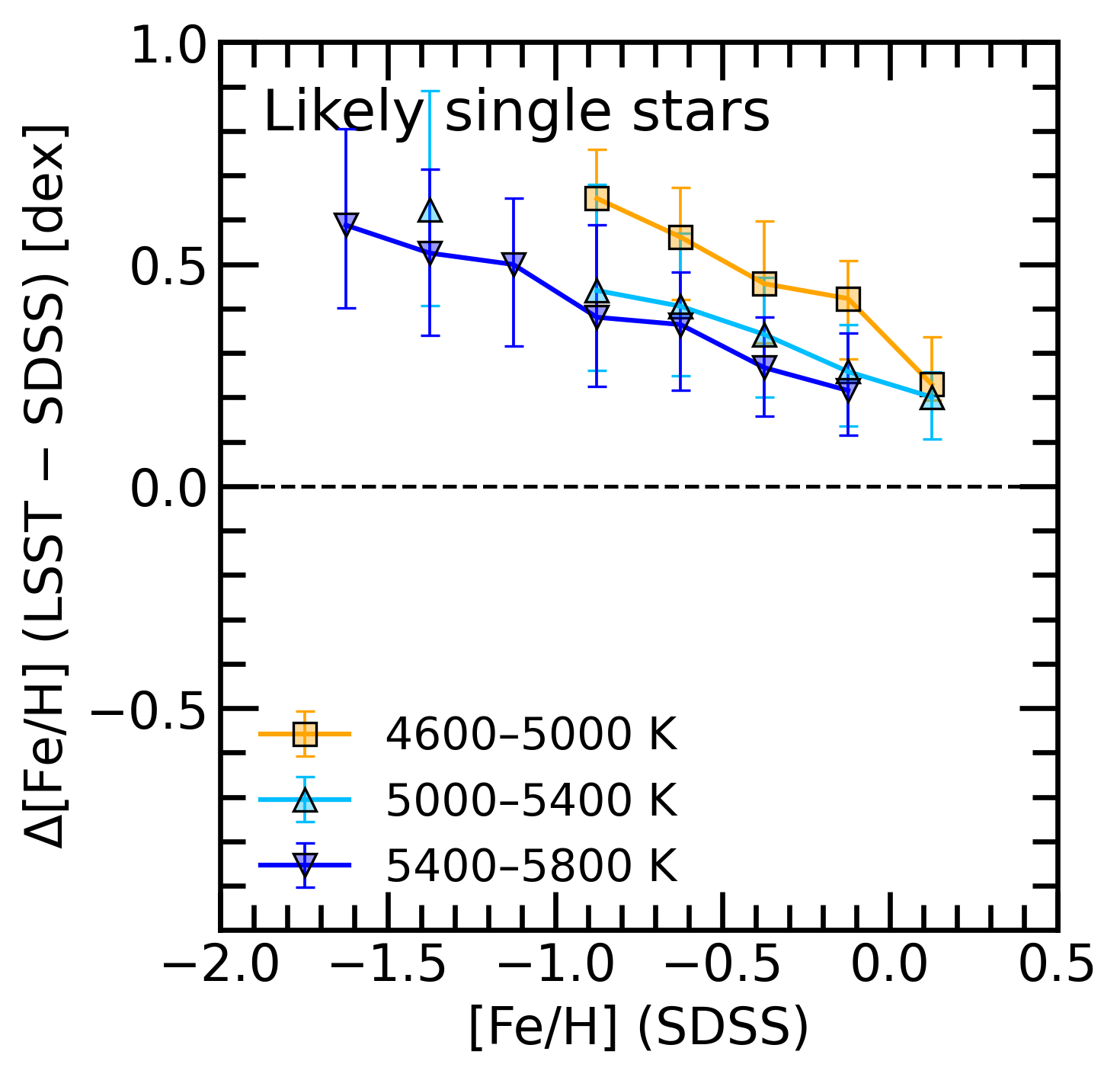}
    \includegraphics[height=5cm]{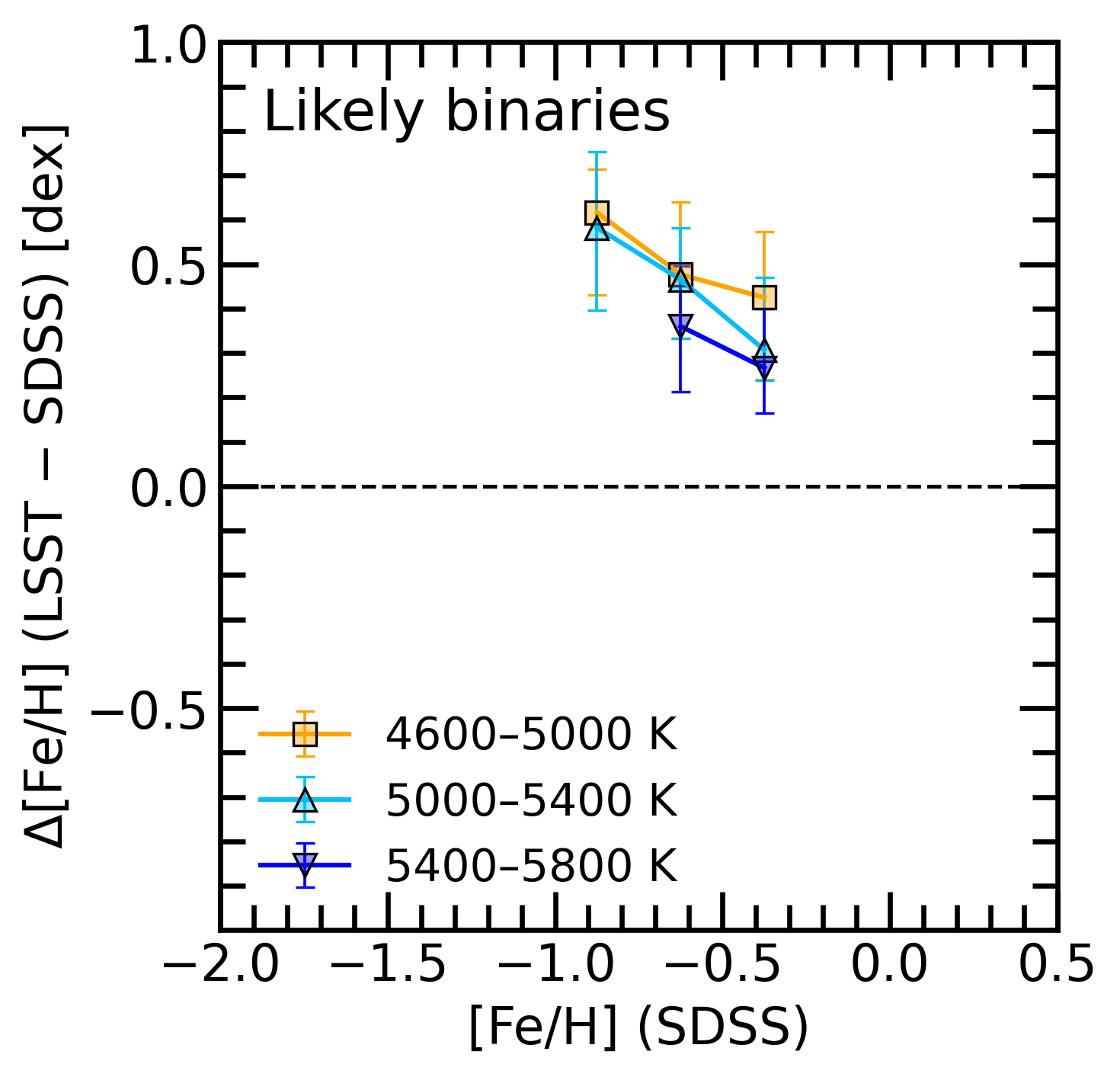}
    \caption{LSST $\cap$ SDSS: Level~2}
\end{subfigure}
\vspace{1em}
\begin{subfigure}{\textwidth}
    \centering
    \includegraphics[height=5cm]{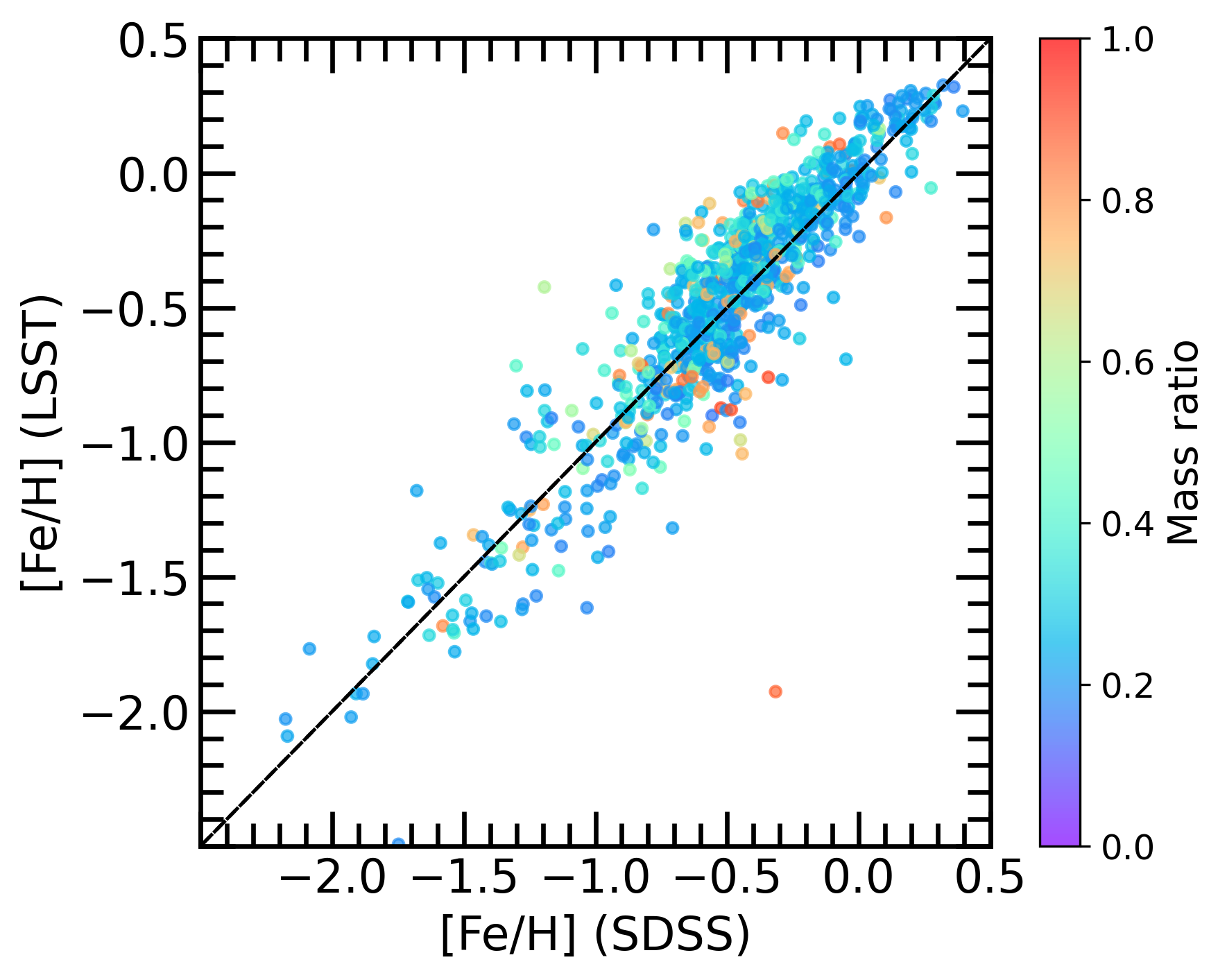}
    \includegraphics[height=5cm]{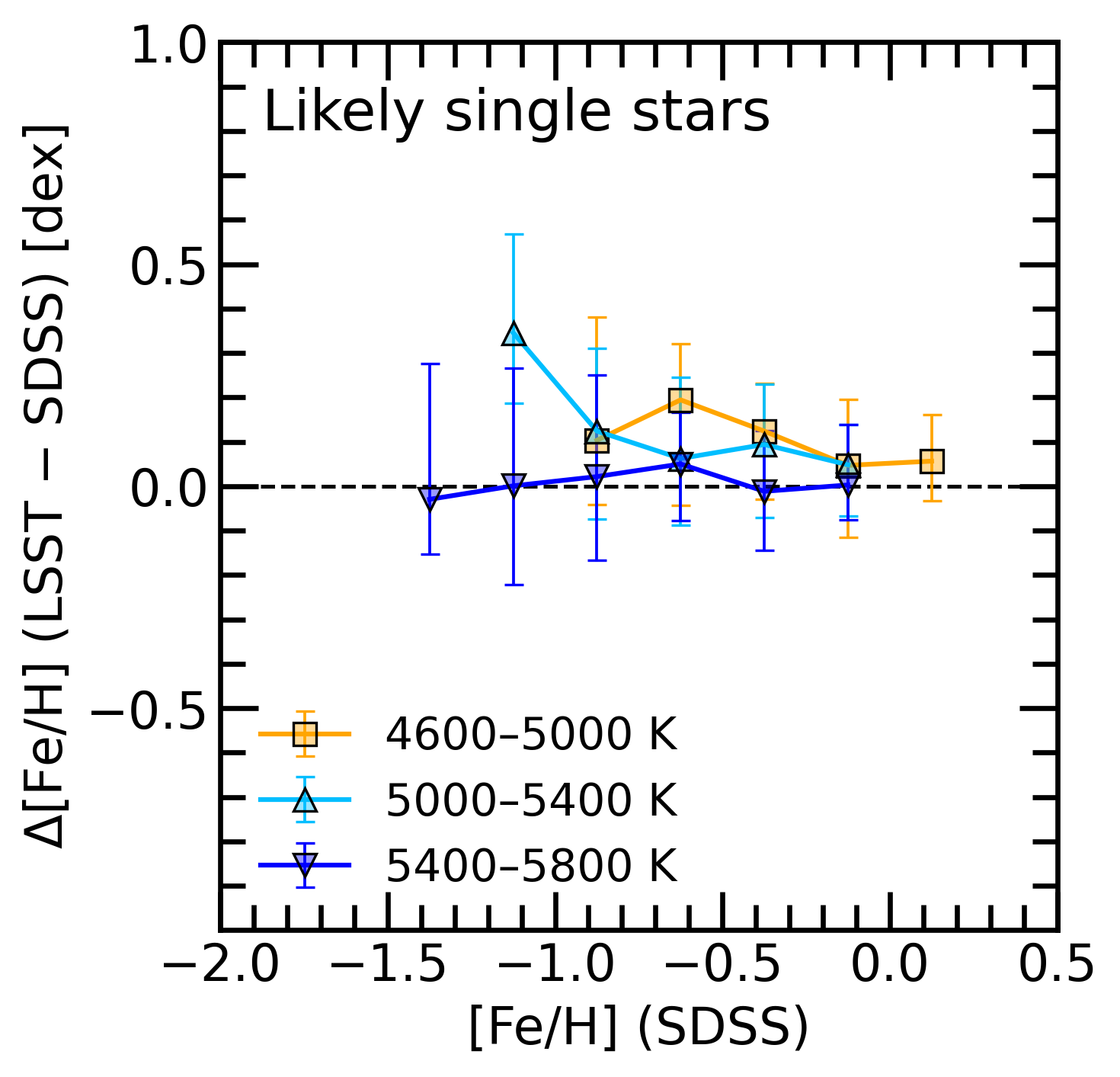}
    \includegraphics[height=5cm]{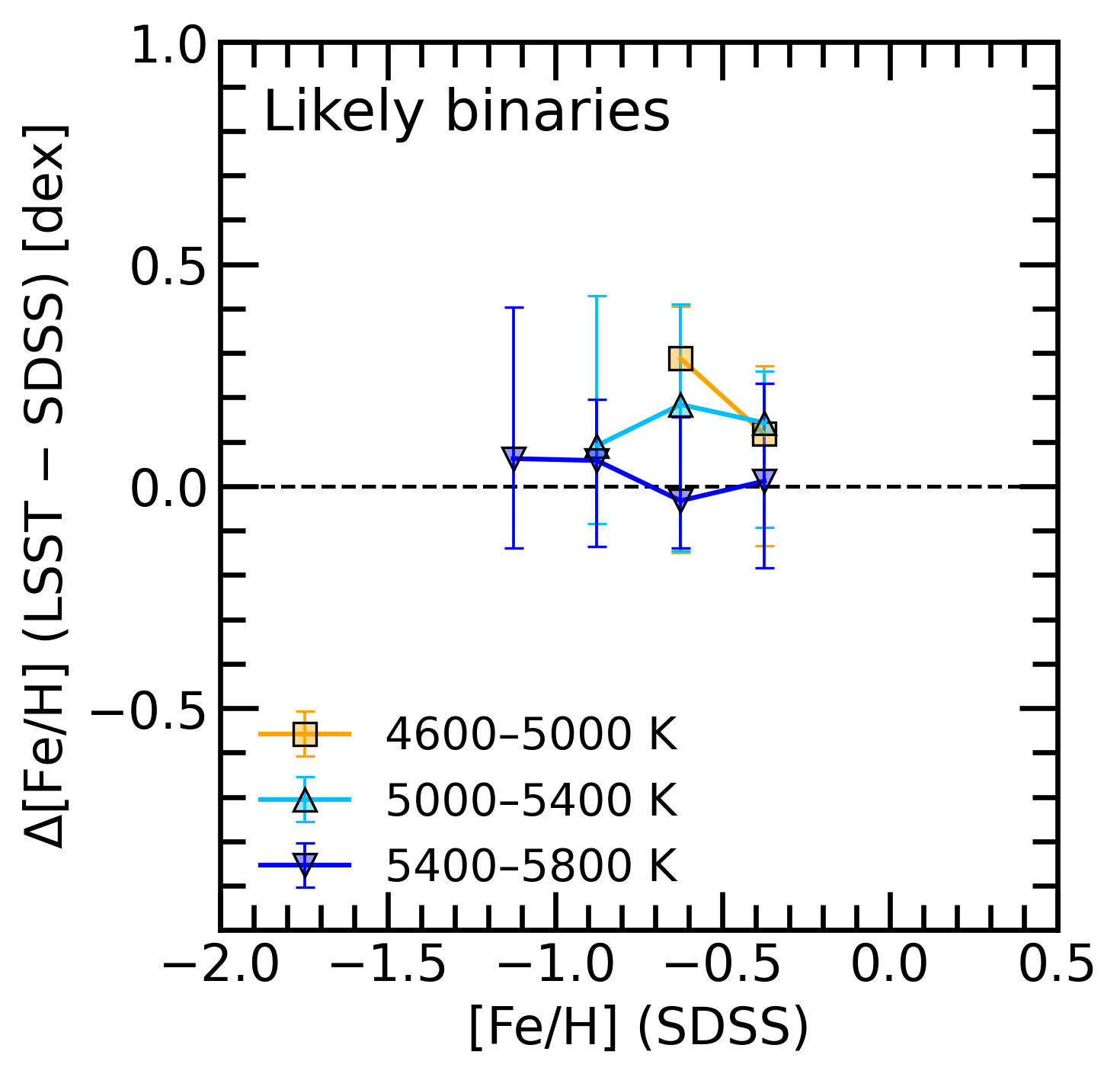}
    \caption{LSST $\cap$ SDSS: Level~3b}
\end{subfigure}
\caption{Comparison of metallicities inferred from LSST EDP2 photometry with SDSS spectroscopic estimates using the Level~2 models (top row) and the Level~3b models (bottom row). Left: inferred versus spectroscopic metallicities, with points color-coded by the mass ratio inferred at the corresponding calibration level. Middle and right: metallicity residuals, defined as the LSST estimates minus the SDSS values, for likely single stars ($q<0.4$) and likely binaries ($q\geq0.4$), respectively. The temperature selection, metallicity binning, percentile bars, and minimum bin counts follow Figure~\ref{fig:lev2_valid_galah}. Both rows use the same parent reference sample and axis ranges, with selection and mass-ratio classification applied separately at each calibration level.}
\label{fig:lev3b_valid}
\end{figure*}

\begin{deluxetable*}{lcc}
\tablecaption{Performance of the Level~3b Calibration\label{tab:level3b}}
\tablehead{
& \multicolumn{2}{c}{LSST $\cap$ SDSS} \\
\cline{2-3}
\colhead{Statistic} &
\colhead{Level~2} &
\colhead{Level~3b}
}
\startdata
$N_{\rm ref}$ & \multicolumn{2}{c}{3112} \\
$N_{\rm success}$ & 1663 (53.4\%) & 1530 (49.2\%) \\
$N_{\rm single}$     & 1463 (47.0\%) & 1233 (39.6\%) \\
\hline
\multicolumn{3}{c}{Likely single stars ($q<0.4$)} \\
\hline
Median $\Delta\mathrm{[Fe/H]}$ (dex) & 0.39  & 0.06 \\
nMAD ([Fe/H]) (dex)                              & 0.18 & 0.17 \\
Median $\Delta\teff$ (K)                        & 99    & 80 \\
nMAD ($\teff$) (K)                                 & 105  & 100 \\
\hline
\multicolumn{3}{c}{Likely binaries ($q\geq0.4$)} \\
\hline
Median $\Delta\mathrm{[Fe/H]}$ (dex) & 0.47 & 0.10 \\
nMAD ([Fe/H]) (dex)                             & 0.22 & 0.25 \\
Median $\Delta\teff$ (K)                        & 177 & 157 \\
nMAD ($\teff$) (K)                                 & 110 & 116 \\
\hline
\multicolumn{3}{c}{All selected stars ($0\leq q\leq1$)} \\
\hline
Median $\Delta\mathrm{[Fe/H]}$ (dex) & 0.41 & 0.07 \\
nMAD ([Fe/H]) (dex)                             & 0.19 & 0.18 \\
Median $\Delta\teff$ (K)                        & 115 & 94 \\
nMAD ($\teff$) (K)                                 & 110 & 111 \\
\enddata
\tablecomments{Definitions follow Table~\ref{tab:level2}, except that the fit-quality criterion is reduced $\chi^2<20$. SDSS supplies both the Level~3b calibration constraints and the spectroscopic comparison.}
\end{deluxetable*}

For LSST EDP2, we use the $3{,}155$ stars with SDSS spectroscopy both to derive the Level~3b corrections and to compare the resulting metallicities with the SDSS values. Because the same sample is used for calibration and comparison, this assessment tests consistency with the adopted SDSS metallicity scale rather than independent predictive accuracy. GALAH targets are too bright for the LSST EDP2 sample selected here, leaving insufficient overlap for a corresponding comparison. For the LSST-matched SDSS sample, we relax the fractional parallax-uncertainty cut to $\sigma_{\varpi}/\varpi<0.30$.

Figure~\ref{fig:lev3b_residual_teff} shows the residuals between the observed LSST photometry and the Level~2 predictions as a function of spectroscopic $\teff$. Colors are defined relative to the $r$ band, while the $r$-band magnitude residual separately constrains the overall photometric normalization. The strongest temperature-dependent structure appears in the $r$ band: the observed magnitudes are approximately $0.4$~mag brighter than the predictions near $\teff=4400$~K, with the discrepancy decreasing toward higher temperatures. Smaller trends occur in $g-r$ and $u-r$, whereas the redder colors remain comparatively close to the predictions. The residual pattern therefore indicates a substantial mismatch in the normalization, accompanied by smaller discrepancies in the relative spectral shape. In particular, LSST does not exhibit the large positive $u-r$ residual found for cooler stars in S-PLUS. This difference supports a survey-specific contribution to the S-PLUS discrepancy, although agreement in LSST $u-r$ does not imply agreement in the absolute $u$-band prediction because the $r$-band residual remains appreciable.

Figure~\ref{fig:lev3b_residual_feh} shows the uncorrected Level~2 residuals as a function of spectroscopic [Fe/H]. At a given metallicity, the cooler $\teff$ group generally has more negative $r$-band residuals than the warmer group, consistent with the temperature dependence seen in Figure~\ref{fig:lev3b_residual_teff}. The differences between the groups are comparatively small in the color indices. The stronger separation in the $r$ band suggests that temperature accounts for a substantial part of the residual structure. Within each group, however, trends such as the increase in $u-r$ toward higher metallicity may indicate additional metallicity dependence. Following the empirical approach used for Levels~2 and~3a, we test whether $\teff$-dependent corrections reduce the metallicity offsets without an explicit [Fe/H] term.

We derive the Level~3b corrections from spline fits to the median residuals in Figure~\ref{fig:lev3b_residual_teff}. These fits define $\teff$-dependent adjustments to the predicted LSST colors and the $r$-band magnitude. We apply these adjustments to the LSST predictions while retaining the underlying stellar models and the common Level~2 spectral calibration, and then repeat the joint inference of stellar parameters and unresolved companion light. Because the inference uses both the SED shape and luminosity information, the color corrections and normalization adjustment can both affect the Inferred metallicities.

Figure~\ref{fig:lev3b_valid} shows the resulting change in the inferred metallicities. With the Level~2 models, the estimates are systematically higher than the SDSS spectroscopic values, whereas the Level~3b sequence lies substantially closer to the one-to-one relation. Table~\ref{tab:level3b} quantifies this change for the selected likely single stars: the median metallicity residual decreases from $+0.39$ to $+0.06$~dex, while the nMAD stays near $0.17$~dex. The principal improvement is therefore the reduction of the systematic metallicity offset. The $\teff$ estimates improve more modestly: the median residual decreases from $+99$ to $+80$~K, while the nMAD is nearly unchanged at $\sim100$~K. For likely binaries, the median metallicity residual decreases from $+0.47$ to $+0.10$~dex, with the nMAD remaining near $0.25$~dex. For the combined selected sample, the median decreases from $+0.41$ to $+0.07$~dex, while the nMAD is nearly unchanged at $0.18$~dex.

The improved agreement with spectroscopy is not accompanied by a higher fit-acceptance rate. Of the 3112 reference stars, the number satisfying the convergence criteria and reduced $\chi^2 < 20$ decreases modestly from 1663 (53\%) with the Level~2 models to 1530 (49\%) with the Level~3b models. The number additionally satisfying $q<0.4$ also decreases, from 1463 (47\%) to 1233 (40\%). Thus, the corrections reduce the parameter offsets within the selected sample, although fewer stars satisfy the adopted fit-quality and likely-single criteria.

Taken together, the S-PLUS and LSST results show that survey-specific, $\teff$-dependent Level~3 corrections can reduce systematic metallicity offsets. The common Level~2 spectrophotometric calibration provides a shared model basis for heterogeneous photometric surveys, while the survey-specific Level~3 corrections account for residuals in each photometric system and are needed to place the resulting metallicity estimates on a common scale for joint analysis. These corrections do not, however, consistently reduce the metallicity scatter. The residual diagnostics also indicate that some metallicity residuals persist after Level~3 calibration. This persistence may reflect a limitation of the adopted correction scheme, which includes $\teff$ dependence but no explicit [Fe/H]-dependent term. Thus, for MDF analyses, a net residual offset could bias the inferred metallicity zero point, whereas residual trends with [Fe/H] or other stellar parameters could distort the MDF shape.

\section{Discussion}\label{sec:discussion}

\subsection{The Role of Hierarchical Calibration}

Stellar metallicity provides a key record of Galactic chemical enrichment, and its distribution can help distinguish populations with different formation histories. Mapping metallicity distributions across the Milky Way requires metallicity estimates for large samples over broad areas of sky, which photometric surveys make possible. However, combining these heterogeneous data sets requires placing metallicity estimates derived from different filter systems on a common scale. Synthetic spectra provide a useful basis for this task: integrating the model SED over each survey's passbands yields the corresponding predicted colors and magnitudes. Our hierarchical calibration builds on this basis by refining the underlying spectral library and, where needed, applying survey-specific corrections to the predicted photometry.

Level~1, which forms the base of our hierarchy, was constructed by applying empirical corrections directly to synthetic spectra, constrained by broadband photometry of stellar sequences measured in filters spanning the near-ultraviolet to the near-infrared \citep{An2023}. This spectral approach superseded our earlier band-specific corrections, which adjusted model color--$\teff$ relations separately in individual photometric bands \citep{Pinsonneault2004,An2007}. Although this approach makes the calibration applicable beyond individual bands, broadband photometry constrains only the integrated flux in each passband and therefore leaves the detailed wavelength dependence of the corrections underconstrained. Gaia XP spectrophotometry provides the finer-scale constraints incorporated into Level~2. In our comparisons, this refinement reduces systematic offsets in inferred metallicities relative to the adopted spectroscopic reference scales, even where the residual scatter decreases only modestly.

However, comparisons of the Level~2 predictions with S-PLUS and LSST photometry reveal systematic residuals with distinct patterns: S-PLUS shows a pronounced $u-r$ discrepancy for cooler stars, whereas LSST exhibits a substantial temperature-dependent residual in the $r$-band magnitude. A single constant zero-point adjustment in each band cannot remove these trends. Potential sources of these discrepancies include the calibrated models, the spectroscopic reference parameters, and the survey photometry. Because both surveys are compared with the same XP-refined spectral library, the distinct residual patterns make a common error in the XP-based corrections or underlying stellar models less likely to be the dominant explanation. Uncertainties in Gaia XP spectra below approximately $360$~nm limit the constraints on the blue end of the S-PLUS $u$ band. However, residuals also occur in passbands within the XP-constrained wavelength range, indicating that this short-wavelength uncertainty cannot explain all of the remaining trends. The spectroscopic reference scales may also contribute: they can differ systematically, and GALAH and SDSS cover different regions of stellar-parameter space. Yet the S-PLUS photometric residuals persist in comparisons using both reference catalogs, making an error specific to either catalog an unlikely explanation.

The contrasting S-PLUS and LSST residual patterns, together with the persistence of the S-PLUS residuals across both spectroscopic reference catalogs, point to survey-dependent contributions to the remaining model--data discrepancies. Previous studies illustrate several ways in which such differences can arise. For S-PLUS, \citet{AlmeidaFernandes2022} developed a photometric calibration method that uses synthetic stellar templates fitted to external photometry to determine photometric zero points. Subsequent comparisons of S-PLUS iDR4 photometry with external stellar references reveal residual spatial variations in photometric zero points \citep{Xiao2024}, illustrating that systematic differences can remain after survey calibration. Calibration can also depend on the stellar SED, as illustrated by the source-dependent corrections included in the Dark Energy Survey (DES) calibration framework \citep{Burke2018}. Similarly, \citet{GaiaCollaboration2023b} apply empirical standardization to synthetic photometry derived from calibrated Gaia XP spectra to improve its agreement with external photometric measurements. These studies suggest that the residuals found here may partly reflect systematic differences that remain after survey calibration, although our comparisons do not uniquely identify whether the discrepancies originate in the input spectra, adopted passband responses, or observed photometry.

Photometric surveys differ in their sky coverage and depth, making it necessary to combine their observations to build a more complete census of Milky Way stars. However, systematic offsets in metallicity estimates across surveys can shift an MDF and alter comparisons among Galactic populations, even when the star-by-star scatter is modest. Level 2 is designed to facilitate survey transfer by establishing a common spectral basis refined with Gaia XP. Our results show that this shared basis alone does not ensure consistent metallicity estimates across surveys. Survey-specific Level 3 corrections are therefore needed to establish a common metallicity scale. This need highlights a limitation of interpreting heterogeneous photometric observations through a shared model alone.

\subsection{Implications of Unresolved Binaries for MDF Studies}

Unresolved companion light can affect metallicity estimates and, in turn, the MDFs inferred from photometric surveys. The results presented here show why this effect should be considered in population analyses. Empirical calibration substantially reduces the median metallicity offsets of likely binaries, particularly in S-PLUS, but reductions in their residual dispersion are modest or absent. Even after calibration, likely binaries retain larger metallicity residuals than likely single stars. This excess dispersion may reflect degeneracies between metallicity and companion light, and limitations of the binary-flux prescription. Although these contributions cannot be uniquely separated, their combined effect can broaden an observed MDF and obscure differences between stellar populations.

The effect of unresolved binaries is also evident when all sources are fit as single stars. In the fits that include the Gaia parallax constraint, some systems assigned large $q$ in the reference solution appear as extreme metal-rich outliers (Figure~\ref{fig:test_galah}, top row). The median metallicity offset alone does not capture the resulting distortion of the metal-rich tail, which may exaggerate the apparent contribution of a metal-rich population. The upper boundary of our model grid at $\mathrm{[Fe/H]}=+0.4$ also limits how fully we can characterize this tail. These outliers become less prominent when the parallax prior is removed, although doing so reduces the precision of metallicity estimates for the full sample, including likely single stars. Thus, the inferred MDF can depend on both the treatment of companion light and the adopted distance constraints.

One strategy for accounting for unresolved binaries in MDF studies is to identify likely binaries when constructing the MDF. Our Bayesian framework supports this strategy by jointly estimating stellar metallicity and binary mass ratio, with the inferred $q$ values providing a model-based diagnostic of companion-light contributions. Gaia's RUWE is another commonly used criterion, but it probes a different signature of binarity. While our inference assesses a companion's contribution to the unresolved light, RUWE measures the consistency of astrometric observations with a single-source solution. Among stars with $\mathrm{RUWE}<1.4$, however, the contamination rate by likely binaries under our adopted criterion ($q\geq0.4$) is approximately $12\%$ in the selected GALAH sample and $25\%$ in the selected SDSS sample, indicating that a low-RUWE selection can retain systems with appreciable companion light. Our results therefore support using the Bayesian companion-light diagnostic alongside RUWE.

Companion-light information can be used to assess whether inferred MDF features depend on the inclusion of likely binaries. This can be tested by comparing MDFs with and without systems identified by the model, while accounting for metallicity uncertainties and the selection effects introduced by removing these systems. The posterior distributions of $q$ may also provide probabilistic information for future analyses of unresolved binaries, including the construction of training samples for machine-learning methods.

\subsection{Model Limitations and Future Extensions}

The present implementation is calibrated and evaluated primarily for main-sequence stars within the temperature and metallicity ranges examined here. Its application to cooler stars, the main-sequence turnoff, or evolved populations requires further validation. Age and $[\alpha/\mathrm{Fe}]$ are assigned through prescribed relations with metallicity rather than inferred independently. The recovered $[\mathrm{Fe/H}]$ values are therefore conditional on this adopted family of stellar models. Departures from these relations may contribute to the remaining residuals, particularly among warmer stars, whose predicted temperatures and luminosities are more sensitive to age. Extending the model coverage and allowing greater flexibility in age and abundance would help assess these limitations.

The binary prescription introduces a further approximation. A fiducial correction is applied across the stellar grid, and the contribution of low-mass companions is interpolated where secondary-star models are unavailable. Comparisons among alternative correction curves support the approximation where secondary-star models are available, but do not independently validate the interpolated regime. Improved secondary-star coverage would allow the dependence on primary mass and metallicity to be represented more directly. Independent binary measurements would also help establish the accuracy of the inferred mass ratios and the sensitivity of the companion-light diagnostic. Together, these refinements and tests would help determine whether a more complete binary prescription can reduce the metallicity dispersion of likely binaries sufficiently to support their inclusion in population analyses.

Our likelihood includes an empirical error floor but treats the Gaia XP wavelength samples as independent, although their measurement errors are correlated \citep{DeAngeli2023}. Uncertainties in the empirical corrections are likewise not propagated through a full calibration covariance model. The posterior uncertainties consequently describe inference under the adopted likelihood and calibration prescription, rather than the full uncertainty associated with the models and observations. The fixed extinction law and the adopted reddening prior introduce additional assumptions whose effects may become more important outside the relatively low-reddening samples considered here.

The applicability of the framework also depends on the available distance information. The alternative fits show that relaxing the Gaia parallax constraint changes both the inferred metallicities and the inferred companion contributions. The performance established for the parallax-constrained samples therefore cannot be assumed for fainter stars with weak or unavailable distance constraints. Extending the analysis to such populations will require validation of both metallicity recovery and companion-light selection under the relevant observational conditions.

All results presented here are based on Gaia DR3 XP spectra and astrometry. Although the numerical results may change with later Gaia data, the calibration and inference methodology developed here is not specific to DR3 and can be applied to future releases.

\section{Summary and Conclusions}\label{sec:summary}

We develop a hierarchical empirical calibration of stellar models and apply it within a Bayesian framework to infer stellar metallicities and unresolved companion contributions from Gaia DR3 XP, S-PLUS DR4, and LSST EDP2 observations. The framework combines a common spectral library with distance and reddening constraints, providing a consistent physical basis for interpreting heterogeneous stellar data. Our principal findings concern the calibration of the metallicity scale, the influence of unresolved binaries, and the observational constraints required for reliable population studies.

\begin{enumerate}

\item We refine our previously developed broadband calibration based on observed stellar sequences (Level~1) using the wavelength-dependent information in Gaia XP (Level~2). These empirically calibrated spectra provide a shared spectral basis for deriving stellar metallicities across photometric systems. However, applications to S-PLUS and LSST show that additional survey-specific corrections (Levels~3a and 3b) are needed to reduce residual metallicity offsets, although these corrections do not consistently reduce the scatter.

\item Unresolved companion light remains important for metallicity studies because neglecting it can distort inferred MDFs. Likely binaries retain greater dispersion in metallicity residuals than likely single stars, even when calibration substantially reduces their median offsets. The distance constraints adopted in the models can also alter the shape of an inferred MDF, sometimes exaggerating the apparent contribution of an extremely metal-rich population.

\item RUWE should be used alongside the $q$ estimates from our companion-light inference when identifying likely single stars for MDF analyses. A conventional cut of $\mathrm{RUWE}<1.4$ alone leaves approximately $12\%$--$25\%$ likely binaries in the selected samples under our adopted criterion.

\end{enumerate}

Together, these results establish a framework for stellar-population studies that accounts for survey-dependent metallicity offsets and unresolved companion light. The framework has been tested for the main-sequence stars and observational conditions examined here; its application to other evolutionary stages, higher reddening, or weaker distance constraints requires further validation. The calibrated spectral library supports comparisons across heterogeneous surveys, while the companion-light diagnostic allows researchers to assess whether inferred population features depend on the inclusion of likely binaries. Posterior distributions of companion-light contributions may also inform future analyses, including the construction of training samples for machine-learning methods; their utility in this context remains to be tested.

\begin{acknowledgments}

D.A.\ thanks Young Sun Lee for providing the SDSS stellar-parameter estimates used in this work and Sang-il Han for useful discussions on photometric calibration. D.A.\ acknowledges support provided by the National Research Foundation (NRF) of Korea grant funded by the Ministry of Science and ICT (RS-2026-25472673).

D.A.\ acknowledges the support of the Korean Rubin Science Collaboration (KRSC) run by the International Optical Observatory and the KASI LSST Science Initiative funded by the Korea Astronomy and Space Science Institute (KASI). The Rubin Observatory is supported in part by the National Science Foundation through Cooperative Agreements AST-1258333 and AST-2241526 and Cooperative Support Agreements AST-1202910 and 2211468 managed by the Association of Universities for Research in Astronomy (AURA), and the Department of Energy under Contract No. DE-AC02-76SF00515 with the SLAC National Accelerator Laboratory managed by Stanford University.

This work presents results from the European Space Agency (ESA) space mission Gaia. Gaia data are being processed by the Gaia Data Processing and Analysis Consortium (DPAC). Funding for the DPAC is provided by national institutions, in particular the institutions participating in the Gaia MultiLateral Agreement (MLA). The Gaia mission website is https://www.cosmos.esa.int/gaia. The Gaia archive website is https://archives.esac.esa.int/gaia.

This work made use of the Fourth Data Release of the GALAH Survey \citep{Buder2025}. The GALAH Survey is based on data acquired through the Australian Astronomical Observatory, under programs: A/2013B/13 (The GALAH pilot survey); A/2014A/25, A/2015A/19, A2017A/18 (The GALAH survey phase 1); A2018A/18 (Open clusters with HERMES); A2019A/1 (Hierarchical star formation in Ori OB1); A2019A/15, A/2020B/23, R/2022B/5, R/2023A/4, R2023B/5 (The GALAH survey phase 2); A/2015B/19, A/2016A/22, A/2016B/10, A/2017B/16, A/2018B/15 (The HERMES-TESS program); A/2015A/3, A/2015B/1, A/2015B/19, A/2016A/22, A/2016B/12, A/2017A/14, A/2020B/14 (The HERMES K2-follow-up program); R/2022B/02 and A/2023A/09 (Combining asteroseismology and spectroscopy in K2); A/2023A/8 (Resolving the chemical fingerprints of Milky Way mergers); and A/2023B/4 (s-process variations in southern globular clusters). We acknowledge the traditional owners of the land on which the AAT stands, the Gamilaraay people, and pay our respects to elders past and present. This paper includes data that has been provided by AAO Data Central (datacentral.org.au).

Funding for the Sloan Digital Sky Survey IV has been provided by the Alfred P. Sloan Foundation, the U.S. Department of Energy Office of Science, and the Participating Institutions. SDSS-IV acknowledges support and resources from the Center for High Performance Computing at the University of Utah. The SDSS website is www.sdss4.org. SDSS-IV is managed by the Astrophysical Research Consortium for the Participating Institutions of the SDSS Collaboration including the Brazilian Participation Group, the Carnegie Institution for Science, Carnegie Mellon University, Center for Astrophysics | Harvard \& Smithsonian, the Chilean Participation Group, the French Participation Group, Instituto de Astrof\'isica de Canarias, The Johns Hopkins University, Kavli Institute for the Physics and Mathematics of the Universe (IPMU) / University of Tokyo, the Korean Participation Group, Lawrence Berkeley National Laboratory, Leibniz Institut f\"ur Astrophysik Potsdam (AIP), Max-Planck-Institut f\"ur Astronomie (MPIA Heidelberg), Max-Planck-Institut f\"ur Astrophysik (MPA Garching), Max-Planck-Institut f\"ur Extraterrestrische Physik (MPE), National Astronomical Observatories of China, New Mexico State University, New York University, University of Notre Dame, Observat\'orio Nacional / MCTI, The Ohio State University, Pennsylvania State University, Shanghai Astronomical Observatory, United Kingdom Participation Group, Universidad Nacional Aut\'onoma de M\'exico, University of Arizona, University of Colorado Boulder, University of Oxford, University of Portsmouth, University of Utah, University of Virginia, University of Washington, University of Wisconsin, Vanderbilt University, and Yale University.

This work makes use of data from the Southern Photometric Local Universe Survey (S-PLUS).

\end{acknowledgments}

\facilities{Gaia, AAT (HERMES; GALAH), Sloan (SDSS), T80-South (S-PLUS), Rubin:Simonyi (LSSTCam)}

\software{
Astropy \citep{AstropyCollaboration2013, AstropyCollaboration2018, AstropyCollaboration2022},
GaiaXPy (\url{https://github.com/gaia-dpci/GaiaXPy}),
PyMC \citep{AbrilPla2023},
PyTensor (\url{https://github.com/pymc-devs/pytensor})
}

\bibliographystyle{aasjournal}
\bibliography{references}

\end{document}